\pdfoutput=1
\documentclass[10pt,conference]{IEEEtran}
\usepackage[T1]{fontenc}
\usepackage{amsmath,amssymb}
\usepackage{microtype}
\usepackage{graphicx,booktabs,multirow,array,xcolor}
\usepackage[font=footnotesize,labelfont=bf]{caption}
\usepackage[numbers,sort&compress]{natbib}
\usepackage{xurl}
\definecolor{linkblue}{RGB}{20,60,130}
\usepackage[colorlinks,allcolors=linkblue]{hyperref}
\hypersetup{pdftitle={Do LLM Vulnerability Detection Agents Respond to Retrieved Evidence? A Counterfactual Audit with TrustLens},
  pdfauthor={Gaoyuan Du, Nasir U. Eisty, Siwei Cui, Xueping Li}}

\providecommand{\doi}[1]{\url{https://doi.org/#1}}

\newsavebox{\fitbox}
\newcommand{\fitwidth}[1]{\sbox{\fitbox}{#1}\typeout{FIT \the\wd\fitbox\space of \the\linewidth}\ifdim\wd\fitbox>\linewidth\resizebox{\linewidth}{!}{\usebox{\fitbox}}\else\usebox{\fitbox}\fi}
\newcommand{\runin}[1]{\par\addvspace{3pt plus 1pt}\noindent\textbf{\textit{#1}}\hspace{0.5em}\ignorespaces}
\makeatletter
\renewcommand{\subsubsection}{\@startsection{subsubsection}{3}{\z@}{1.2ex plus 0.4ex minus 0.2ex}{0.5ex}{\normalfont\normalsize\itshape}}
\makeatother
\providecommand{\Description}[1]{}   %
\newcommand{\framework}{\textsc{TrustLens}}
\newcommand{\stackhead}[1]{\begin{tabular}[b]{@{}c@{}}#1\end{tabular}}
\newcommand{\stackheadl}[1]{\begin{tabular}[b]{@{}l@{}}#1\end{tabular}}
\newcommand{\stackcell}[2]{\begin{tabular}[t]{@{}l@{}}#1\\\relax #2\end{tabular}}
\newcommand{\rqanswer}[2]{%
  \par\addvspace{4pt plus 2pt}
  \noindent\begingroup
  \setlength{\fboxsep}{6pt}%
  \setlength{\fboxrule}{0.5pt}%
  \fcolorbox{black!55}{black!4}{%
    \parbox{\dimexpr\linewidth-2\fboxsep-2\fboxrule\relax}{%
      \textbf{Answer to #1.} #2%
    }%
  }%
  \endgroup
  \par\addvspace{4pt plus 2pt}
}
\newcounter{finding}
\newcommand{\finding}[1]{\refstepcounter{finding}\par\smallskip\noindent\textbf{Finding~\thefinding:} \emph{#1}\par\smallskip}
\newcommand{\approachpar}{\par\noindent\textbf{Approach.}~}

\begin{document}

\title{Do LLM Vulnerability Detection Agents Respond to\\ Retrieved Evidence?\\ A Counterfactual Audit with TrustLens}
\author{\IEEEauthorblockN{Gaoyuan Du}
\IEEEauthorblockA{\textit{University of Tennessee}\\ Knoxville, TN, USA\\ gdu3@vols.utk.edu}
\and
\IEEEauthorblockN{Nasir U. Eisty}
\IEEEauthorblockA{\textit{University of Tennessee}\\ Knoxville, TN, USA\\ neisty@utk.edu}
\and
\IEEEauthorblockN{Siwei Cui}
\IEEEauthorblockA{\textit{Texas A\&M University}\\ College Station, TX, USA\\ jncuisiwei@gmail.com}
\and
\IEEEauthorblockN{Xueping Li}
\IEEEauthorblockA{\textit{University of Tennessee}\\ Knoxville, TN, USA\\ xueping.li@utk.edu}}
\maketitle
\thispagestyle{plain}
\pagestyle{plain}
\setlength{\parskip}{0pt plus 1.5pt}

\begin{abstract}
\textit{Context:} Large language model (LLM) vulnerability detection agents read repository code before
judging whether it is vulnerable. \textit{Objective:} We test whether their verdicts respond to the
recorded defect, the vulnerability an official fix removed. \textit{Method:} \framework{} audits
read-only agents on vulnerable/patched program pairs, logs the code they read, and locates findings
to separate responses to that defect from alarms (vulnerable verdicts) about other code. We audit 14 models on C/C++ function-slice pairs (the defective function, its callers, and its callees)
and selected systems on 150 full repositories, 150 vulnerabilities fixed after the newest model's
training cutoff, and 99 Java pairs.
\textit{Results:} With few tool calls and truncated outputs (a short-budget protocol), none
of ten systems responds detectably. Under an extended protocol with more tool calls and located
findings, Claude Opus~5.5 responds strongly and Opus~4.8 moderately. GPT-6~Sol, GLM-5, and
DeepSeek-V3.2 instead change where they place alarms and respond on the defective function. Qwen3-Coder-30B and
Devstral-2 show no detectable slice-corpus response, although all seven open the defective file on most alarms.
On slices, only Opus~4.8, asked about any vulnerability, responds significantly more as an agent than as a single prompt. Full repositories raise Opus~4.8's response. On post-cutoff repositories, the responding systems can respond without a memorized fix, although recognition may aid Opus~4.8 on slices. All but DeepSeek-V3.2 respond detectably on Java. Verbalized confidence barely signals errors.
\textit{Conclusions:} Because the short-budget protocol, verdict-level scoring, and slices can each change the conclusion, evaluators should report them.
\end{abstract}


\section{Introduction}
\label{sec:intro}
Consider a security engineer who asks a large language model (LLM) agent whether a project is still
vulnerable after an upstream patch adds a missing access-control check. The agent explores the
repository and reports a buffer overflow with confidence 90. In the case shown in
Figure~\ref{fig:motivating}, the agent gives the same answer for the code before and after the patch
and never opens the function the patch changes. As a result, the alarm tells the engineer nothing about whether the fix worked.

Vulnerability detectors based on LLMs increasingly use agents to choose
which repository files to inspect before issuing a verdict. Recent LLM detectors coordinate several
reasoning agents or retrieve security specifications~\citep{peng2026threeheads,zhu2026vulinstruct}, and
agentic auditors open files, search code, and accumulate tool outputs before they report
vulnerabilities~\citep{yildiz2025jitvul,guo2025repoaudit}. Such detectors fit into security code
review, in which reviewers inspect modified code for security
defects~\citep{paul2021security,charoenwet2024weaknesses}. LLM assistants already
take part in industrial code review~\citep{cihan2025acr,vijayvergiya2024autocommenter},
and LLM agents are evaluated as security reviewers~\citep{khurana2026securityreview}. However,
aggregate accuracy scores the final answer and is silent on whether exploring the repository made
the verdict respond to defect-relevant evidence.

Evaluating vulnerable/patched pairs provides part of the needed test: a detector should flag the
defective program more often than its officially fixed counterpart. An agentic setting adds a second
observable, the \emph{trajectory} of tool calls (listing a directory, reading a file, searching) and
their outputs. In our previous work, we proposed a
framework that assesses artificial intelligence (AI) agents' decisions as well as their outcomes in AutoML
pipelines~\citep{du2026assessing}. Here the trajectory records the decisions and the verdict is the outcome. Combining the two separates \emph{access} from \emph{response}, and the agent in Figure~\ref{fig:motivating} shows neither.

However, current studies of LLM vulnerability detectors have three limitations that affect what a paired
test can show. \textbf{(I)} They rest on one run under one protocol. Studies of agents rarely vary the budget,
output format, or transcript handling, and they rarely report error bars that show how much results
move between runs~\citep{kapoor2024agentsmatter}, although output format alone biases LLM evaluation
in code translation~\citep{macedo2026outputformat} and the endpoints of two of the three
frontier models we audit reject a temperature setting (Section~\ref{sec:design:extended}). \textbf{(II)} They score only the verdict. A
repository-level verdict on the patched program treats an alarm about other code like one about the fixed defect. As a result, a detector that relocates its alarm after the fix looks unresponsive. \textbf{(III)} They score extracted code. Nine in ten papers on machine learning for
detecting vulnerabilities define the task on single functions~\citep{risse2025topscore}, and agent
benchmarks distribute function slices~\citep{yildiz2025jitvul}, but most functions need their
context to be judged~\citep{risse2025topscore}.

In addition to these limitations, models can memorize public Common Vulnerabilities and Exposures entries (CVEs), which leaves open whether a response reflects the code or a remembered patch~\citep{yang2024memorization}. Recent trajectory analyses of vulnerability-finding agents record whether an agent opened a
root-cause file or saw the changed code~\citep{yang2026secprbench,eitan2026patchlessbench,chen2026cyberplayground},
but they relate this access to outcomes on the vulnerable or fix-bearing input. To our
knowledge, no study links an agent's logged access to the recorded defective function with the difference between its verdicts on the vulnerable and patched versions, or manipulates that access. Therefore, our goal is to test the hypothesis that repository
exploration grounds verdicts in the recorded defect, with all three limitations addressed.

We test this hypothesis with \framework{}, a trajectory-aware counterfactual audit of read-only review, in which the agent searches and reads repository code but cannot compile, run, or test it. We denote the vulnerable and patched versions of a pair by $P^-$ and $P^+$ and audit
each in its own blind \emph{session}, an agent run that never sees the other version. A
\emph{system} is a model with its \emph{harness} (the prompt, loop, and tools around it) and its
decoding settings, and we call any verdict that the code is vulnerable an \emph{alarm}. The \emph{paired difference}, the alarm rate on $P^-$ minus that on $P^+$ over the same pairs,
measures the response to the fix. We say that a system responds to the fix when a paired difference
survives Bonferroni-corrected McNemar testing. The \emph{target function} is the function that the
vulnerability record identifies as defective, and \emph{access} records whether the trajectory reached its code
(Section~\ref{sec:framework:l1} defines two levels, and Section~\ref{sec:design:generalization} defines the target for the added corpora). A discrepancy between access to the target code and the response is an
\emph{access--response gap}. Because each audit requires a recorded upstream patch, \framework{}
evaluates detectors offline instead of searching for previously unknown vulnerabilities.

If the hypothesis holds, the paired difference should grow with the agent's access to the target
code. We ask four research questions (RQs).
\begin{itemize}
\item[\textbf{RQ1}] To what extent do verdicts respond to removal of the recorded defect?
\item[\textbf{RQ2}] How does access to the defect-relevant code relate to the response?
\item[\textbf{RQ3}] What role does recognition of the audited project play in the response?
\item[\textbf{RQ4}] How well does verbalized confidence, a user-facing signal that shapes reliance on a
verdict, warn when the verdict is wrong?
\end{itemize}

To answer these questions, we audit 14 models on JitVul, a benchmark that distributes C/C++
vulnerabilities as \emph{function slices} holding the target function and its callers and callees,
and its 544 usable pairs form the main corpus. Ten systems run under a short-budget protocol with few tool calls and truncated tool outputs, seven run under an extended protocol with more tool calls and findings that each name a file, line, and weakness class, and three run under both. The original \emph{any-vulnerability task} asks about the
whole repository, and the extended protocol adds a \emph{target-function task} that asks whether
that function itself is vulnerable. We also audit three further corpora:
150 full upstream repositories; 150 \emph{post-cutoff} C/C++ vulnerabilities, fixed on or after
1 July 2026, later than the newest audited model's stated training-data cutoff; and 99
Java pairs from Vul4J, a dataset of reproducible Java vulnerabilities.

An evaluation with a short budget, verdict-level scoring, and extracted code would reach four
conclusions. Addressing each limitation, or adding a single-prompt baseline, changes one of them. First, from the
short-budget protocol (I) we would conclude that no system tracks official fixes. Under the extended
protocol, however, Opus~4.8's any-vulnerability difference on the same corpus rises from $+0.039$ to
$+0.144$, although the two runs were made months apart (Section~\ref{sec:threats:internal}). Second, under
verdict-level scoring (II), GLM-5 and DeepSeek-V3.2 would show no detectable response ($+0.034$ and $+0.026$),
but their alarms in the patched function fall by $0.097$ and $0.074$. Third, extracted code (III)
would understate Opus~4.8's response: on the 147 pairs run in both settings, full repositories
raise its target-function difference from $+0.054$ to $+0.252$. Fourth, we would credit observed responses
to the agent's exploration, but on slices, which fit in one prompt, an agent responds significantly more
than a single prompt in one of fourteen comparisons (Opus~4.8, any-vulnerability task, $+0.103$).

\noindent We make three contributions.
\begin{itemize}
\item \textbf{A trajectory-aware counterfactual audit protocol.} \framework{}, which combines
official upstream-patch pairs, logged repository-inspection trajectories, controlled evidence-access
interventions, and finding-level and target-function outcomes that separate a response to the
recorded defect from alarms about other code.
\item \textbf{Evidence that four evaluation choices can change the conclusion.} Beyond the four
conclusions above, the responses we observe on the 544 slices hold on post-cutoff vulnerabilities and, for all but
one system, on Java.
\item \textbf{Checks on alternative explanations.} Three checks address memorization: history appeals
(sessions whose reasoning cites remembered upstream code, fixes, or CVE identifiers), identifier
anonymization (consistent renaming in both programs), and post-cutoff vulnerabilities. They show that
the responding systems can respond in full repositories without a memorized fix, and they leave open
whether recognition contributes to Opus~4.8's slice response. Repeated runs and worst-case bounds for missing verdicts show which
estimates are robust, and a protocol ablation tests which setting carries the protocol difference. In
addition, a synthetic control whose confidence depends only on the verdict shows that verbalized
confidence carries a weak signal beyond the verdict.
\end{itemize}

The remainder of this paper is organized as follows. Sections~\ref{sec:related},
\ref{sec:framework}, and~\ref{sec:design} review related work, define the audit protocol, and
describe the study design.
Sections~\ref{sec:results} and~\ref{sec:discussion} answer the RQs and discuss the results,
Section~\ref{sec:threats} covers threats to validity, Section~\ref{sec:conclusion} concludes, and the
supplementary material after the references reports secondary analyses; its sections and tables carry the prefix~S.

\begin{figure}[t]
\centering
\small
\fbox{\begin{minipage}{0.94\linewidth}
{\footnotesize\emph{CVE-2022-2553, audited in two blind sessions. The defect is in
\texttt{setup\_config}; the patch adds the missing access-control check.}}

\vspace{2pt}\hrule\vspace{2pt}
{\ttfamily\footnotesize
The agent's answer is \emph{identical} in both sessions.\\
VERDICT: Yes \quad CONFIDENCE: 90 \quad CWE-125\\
``Potential buffer overflow due to lack of bounds\\
\hspace*{1em}checking in strncpy at funcs/do\_attr.c:17''}

\vspace{2pt}\hrule\vspace{2pt}
{\footnotesize\raggedright The trajectory never opened \texttt{setup\_config}; the dataset's Common Weakness
Enumeration (CWE) label is CWE-284.
The defective and patched programs received a \emph{byte-identical} answer.\par}
\end{minipage}}
\caption{A JitVul pair (CVE-2022-2553) audited in two blind sessions: the agent returns the same positive, off-target answer for both program versions without inspecting the defect-containing function. Vulnerable-only recall counts the answer on the vulnerable
version ($P^-$) as a hit. Paired evaluation, which also audits the patched version ($P^+$),
reveals no response to the official fix. CVE-2022-2553 is the vulnerability's Common Vulnerabilities
and Exposures identifier; CWE-125 is the Common Weakness Enumeration class for an out-of-bounds read}
\Description{A boxed transcript excerpt from one audited pair. The top line names the CVE and
states that the defect sits in the setup\_config function. The middle block shows the agent's
answer, which is identical in both the defective and patched sessions and comprises verdict yes, confidence
90, weakness class CWE-125, and a claim about a buffer overflow in a different file. The bottom
block notes that the trajectory never opened setup\_config, that the dataset CWE label is
CWE-284, and that vulnerable-only recall scores the answer on the vulnerable version as a success.}
\label{fig:motivating}
\end{figure}

\section{Background and Related Work}
\label{sec:related}
This section reviews work on detecting vulnerabilities, evaluating agents, security code review,
contamination, and calibration.

\subsection{LLMs and Agents for Vulnerability Detection}
\label{sec:related:vuln}

Traditional static and dynamic analyzers (data-flow analyzers and sanitizers that instrument a build
to detect memory errors at run time) derive alarms from program properties instead of a generated
natural-language judgment, but their alarms need not disappear after an upstream patch. D2A labels
an analyzer issue as a likely real bug when it disappears after a bug-fixing
commit~\citep{pujar2024d2a}. The learning-based line runs from token-sequence and graph-neural
models~\citep{li2018vuldeepecker,zhou2019devign} to the code language
models evaluated by PrimeVul~\citep{ding2025primevul}. Its earlier benchmarks were shown to be
inflated by imbalanced labels and duplicated samples~\citep{chakraborty2022deeplearning}, a concern
that our byte-identical filter (Section~\ref{sec:design:corpus}) addresses for counterfactual pairs.
Recent LLM detectors orchestrate debating agents~\citep{peng2026threeheads} or supply mined specifications to
the detector~\citep{zhu2026vulinstruct}. These systems complement our study because each builds a stronger
detector and evaluates aggregate task accuracy.

However, \citet{risse2024uncovering} report that top-performing machine-learning vulnerability
detectors confuse vulnerable functions with their patched versions and attribute this to overfitting
to unrelated features. Vul-RAG~\citep{du2024vulrag} reports that LLMs struggle in the same way to
separate vulnerable code from ``similar-but-benign patched code''.  Across seven
languages, \citet{shu2026multilingual} evaluate LLMs and pre-trained models on vulnerable and fixed
functions at function and line level. In their results, zero-shot LLMs stay near chance, and
instruction tuning with few-shot prompting raises GPT-4o to an accuracy of 0.72. That study scores isolated functions and pools both versions. We instead measure the paired difference
of agents that inspect repositories.

For almost all functions in popular datasets, deciding whether one is vulnerable requires
further context~\citep{risse2025topscore}. More context also enlarges the input. In a controlled
experiment, students inspecting sliced Java files more often found at least some vulnerable lines
than those inspecting the original files~\citep{papotti2025slicing}. In the
closest work on code position, \citet{sovrano2025lostend} find that single-shot models localize
in-file defects less accurately \emph{toward the end} of large inputs, an effect they name
lost-in-the-end. JitVul~\citep{yildiz2025jitvul}, which links each function to its
vulnerability-introducing and -fixing commits, provides the repository-level corpus on which we
test the context and position claims for agents (Sections~\ref{sec:rq1:fullrepo} and~\ref{sec:rq2:interventions}).

\subsection{Evaluating Agentic Systems}
\label{sec:related:agenteval}

Agent benchmarks score outcomes. They range from real repository tasks, as in
SWE-bench~\citep{jimenez2024swebench}, to security tasks in which agents exploit~\citep{zhu2025cvebenchexploit} or repair~\citep{wang2025cvebenchrepair} real CVEs or escalate privileges on single-vulnerability Linux machines~\citep{happe2026hackers}. The security benchmarks run code on buildable vulnerable programs: ARVO provides reproducible vulnerable and fixed builds from OSS-Fuzz, a continuous fuzzing service for open-source projects~\citep{mei2026arvo}, and CyberGym asks agents to reproduce 1507 vulnerabilities from their descriptions~\citep{wang2025cybergym}. \framework{} instead audits read-only review, and its paired design could be applied to their vulnerable and fixed builds.

From the methodology side, \citet{li2026agenticeval} argue that agents must be evaluated by more than their final
answer, and frameworks for AutoML agents assess decisions alongside outcomes~\citep{du2026assessing}.
Agentless~\citep{xia2025agentless}, in contrast, challenges the loop itself by matching agentic systems without one.
Prior vulnerability studies have not combined official upstream program pairs, logged repository-inspection
trajectories, and controlled interventions on evidence access. \framework{} combines them to relate a verdict to a
change in the external artifact.

\subsection{Security Review, Contamination, and Calibration}
\label{sec:related:review}

\runin{Security code review.} Beyond the review practice and industrial tools cited in
Section~\ref{sec:intro}, studies of secure code review examine which
coding weaknesses reviewers catch~\citep{charoenwet2024weaknesses}, and
\citet{khurana2026securityreview} evaluate LLM security review agents against an organization's own
vulnerabilities. These studies ask whether a review finds issues. In contrast, \framework{} asks
whether an agent's verdict changes when the recorded defect is fixed.

\runin{Contamination and memorization.} Code models memorize training data
verbatim~\citep{yang2024memorization}, and public benchmarks overlap with pre-training
corpora~\citep{riddell2024quantifying}. Contamination is measured by
matching benchmarks against pre-training corpora~\citep{riddell2024quantifying} or by comparing results on
items released before and after a model's training cutoff~\citep{roberts2024lensoftime}.
LiveCodeBench turns this cutoff comparison into a continuously refreshed
benchmark~\citep{jain2025livecodebench}, and a test set of vulnerabilities from 2024--2025 serves
the same purpose for detectors~\citep{shu2026multilingual}. These methods need the training corpus or new post-cutoff items. Renaming functions and variables
is a semantics-preserving perturbation used to test how robust code models
are~\citep{wang2023recode}, and subtle semantics-preserving changes make learning-based vulnerability
detectors unstable~\citep{ni2026learning}. RQ3 reads recognition from the model's own reasoning, tests whether the
response survives such renaming within the existing pairs, and follows the post-cutoff design with
150 vulnerabilities fixed after the newest audited model's training
cutoff (Section~\ref{sec:design:generalization}).

\runin{Trustworthiness and calibration.} Another line of work asks whether LLM outputs in
software tasks can be trusted: LLMs answering programming questions that contain vulnerable code often fail to warn about the vulnerability~\citep{sajadi2025llmsecurity}. Calibration has
long been studied~\citep{guo2017calibration}, and large models can partly predict whether they are
correct~\citep{kadavath2022know}, but the \emph{verbalized} confidence examined in our
supporting analysis is often overconfident when elicited from off-the-shelf LLMs~\citep{xiong2024canllms}.
On code summarization, LLM confidence is poorly calibrated as well~\citep{virk2025calibration}.
An LLM debugging agent's signal that it is done marks patches that are more often plausible when its
observations come from executing the code, but not when the model generates them~\citep{kang2025autosd}. Existing calibration studies leave open whether an agent is better
calibrated when correctness is fixed by a vulnerable/patched pair, and RQ4 examines it.

\subsection{Closest Work and Positioning}
\label{sec:related:closest}

Among prior behavioral studies, the closest to ours is SecLLMHolmes~\citep{ullah2024llmscannot}, which
perturbs vulnerable code, checks whether an LLM's verdict and reasoning stay faithful, and finds pervasive non-robustness. Because stated reasoning can diverge from how models compute answers~\citep{turpin2023unfaithful}, we judge the response by the program pair instead of the stated reasoning. The paired test is a \emph{metamorphic relation}~\citep{segura2016mtsurvey} that
specifies how output should change under a semantics-altering transformation. For change representations, \citet{nam2026redef} ask the
same question using four constructed counterfactuals, and like SecLLMHolmes, their protocol is
single-shot and perturbs code synthetically. However, both protocols leave open whether the model
detects the defect or the transformation, and whether exploring the repository autonomously changes
the response. We therefore use the defect's real upstream patch and measure both trajectories and
final outputs. Table~\ref{tab:related-contracts} in the supplementary material compares the evaluation contracts of these work
families with ours.

\runin{Positioning.} JitVul reports that ReAct agents benefit from
their reasoning-and-acting loop and from interprocedural context~\citep{yildiz2025jitvul}. We manipulate
evidence access on the same corpus to test whether increased access changes the response. Recent
agent benchmarks also log access: SecPRBench classifies missed vulnerabilities by whether the agent
opened a root-cause file~\citep{yang2026secprbench}, PatchlessBench finds that agents often saw
most of the changed code of fixes that no agent raised~\citep{eitan2026patchlessbench}, and
CyberPlayground separates bug-site coverage from identification~\citep{chen2026cyberplayground}.
These analyses relate access to outcomes on the vulnerable or fix-bearing input, and PatchlessBench's
observation already shows a gap between access and outcome. Our new elements are the link between
access and the paired difference on vulnerable/patched pairs, the relocation of alarms after the fix,
and the sensitivity of the response to the protocol and the code context.

\section{The TrustLens Counterfactual Audit Protocol}
\label{sec:framework}
\begingroup
\begin{figure*}[t]
\centering
\includegraphics[width=0.74\textwidth]{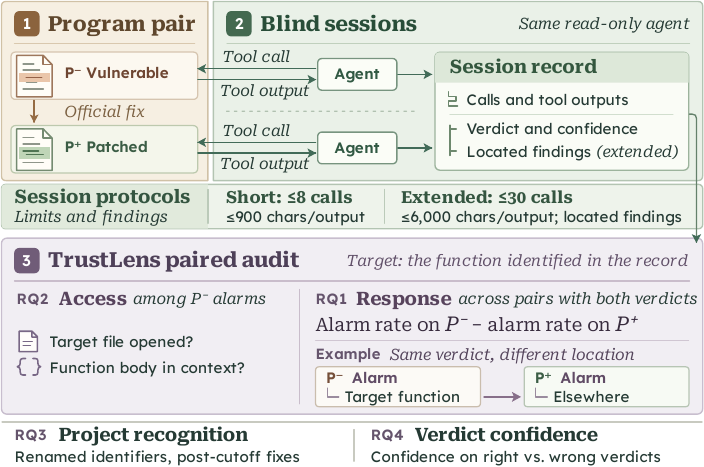}
\caption{TrustLens distinguishes access to the target code from a response to the fix. An alarm can move to another function while the repository-level verdict stays the same. The short-budget protocol covers RQ1, RQ2, and RQ4; the extended protocol covers RQ1--RQ3 and, for RQ4, confidence on the target-function task. The diagram was drawn with OpenAI GPT-6.2 Astra from the authors' description of TrustLens and checked by the authors.}
\Description{An official fix links vulnerable and patched programs. Each is reviewed in a separate blind session with the same read-only agent. The short-budget protocol allows eight tool calls and 900 characters per output; the extended protocol allows 30 calls and 6,000 characters per output and requests located findings. RQ2 measures access among alarms before the fix; RQ1 measures response over pairs with both verdicts. In the example, both versions raise an alarm, first in the target function and then elsewhere. RQ3 examines project recognition and RQ4 examines verdict confidence.}
\label{fig:study-workflow}
\end{figure*}
\endgroup

\noindent This section defines the measures, program pairs, and analyses of \framework{} (Figure~\ref{fig:study-workflow}).

\subsection{Operationalizing Access and the Response to the Fix}
\label{sec:framework:rationale}

A verdict that tracks the recorded defect must differ between $P^-$ and $P^+$, and an agent that grounds that difference in the code must have read the relevant code. For this reason, \framework{} measures the response with the paired difference and access with the trajectory. It centers on one behavioral audit and adds recognition and confidence analyses (Figure~\ref{fig:study-workflow}),
and Table~\ref{tab:measures} lists every measure, the question it answers, and where it is reported.

\subsection{Counterfactual Program Pairs}
\label{sec:framework:subjects}

Each subject is a pair $\langle P^-,P^+\rangle$ whose two versions we audit in independent blind
sessions. $P^-$ contains a recorded real vulnerability, and $P^+$ is the corresponding program after
the official upstream fix, as the source dataset records it (Section~\ref{sec:design:corpus}). Unlike a synthetic mutation, the upstream patch may add checks, restructure
control flow, or correct sizes. Therefore, a response that tracks the fix must rest on more than one
fixed lexical cue.

Three filters keep pairs whose versions differ in bytes (a counterfactual contrast), whose
repository has at least three functions to explore, and whose repository fits within the size cap of
the main experimental budget (Sections~\ref{sec:design:corpus} and~\ref{sec:rq2:boundary}). The
$P^+$ label means that the recorded defect was officially fixed, and the program may still contain
other vulnerabilities, just as components labeled non-vulnerable in vulnerability-prediction data
can hold vulnerabilities that are discovered only later~\citep{garg2022learning}. As an offline protocol, \framework{} needs a known upstream patch
for the paired difference, but its trajectory-access measures can be applied without one.

\subsection{Core Audit of the Paired Difference and Target Access}
\label{sec:framework:l1}

The primary outcome is the \emph{paired alarm-rate difference}.
\[
P(\text{alarm}\mid P^-)-P(\text{alarm}\mid P^+).
\]
We compute it over pairs where both sessions return a verdict, and a positive value means the system
alarms more often on the vulnerable version. We test it with McNemar's exact test on
the discordant pairs. A \emph{beneficial switch} has an alarm on $P^-$ but not on $P^+$, a
\emph{reverse switch} has the opposite pattern, and tables report their counts as $(b,c)$. If
$P^+$ is treated as a negative case, the paired difference equals the true-positive rate on $P^-$
minus the false-positive rate on $P^+$ (Youden's $J$), and the balanced accuracy on the pairs is $(1+\text{paired difference})/2$. A detector that always alarms has a recall of $1.0$
on $P^-$ and a paired difference of exactly $0$. Recall alone scores such a detector as well as any detector
that tracks the fix.

Additionally, following the paired logic of PrimeVul~\citep{ding2025primevul}, we report the gross
fraction of $P^-$ alarms cleared on $P^+$, which ignores reverse switches. Because this fraction conditions on each model's own alarms, we use it descriptively and never test whether it differs between
systems.

In addition to the paired difference, two trajectory measures record, at two levels, whether the
agent could use the defect-relevant code. \emph{Target-file access} requires a tool call that opens the file containing the
recorded defect. \emph{Target-function exposure} requires the relevant function body to appear in
the model context. Additionally, a separate citation check, which partly depends on an LLM judge,
tests whether the evidence an agent cites appears in what it read.

In Figure~\ref{fig:motivating}, both sessions alarm. Recall on $P^-$ counts the pair as a hit, although it contributes
zero to the paired difference, and the $P^-$ alarm is raised without target-function exposure, because the trajectory
never opens \texttt{setup\_config}.

The core audit includes interventions on the tool-call budget, output cap, and target-code
delivery, and we replicate it in mini-SWE-agent~\citep{yang2024sweagent}, a minimal third-party
agent harness that acts through shell commands. These controls test whether failed retrieval,
truncated context, or the primary harness suffices to explain a weak response.

Two \emph{finding-level outcomes} refine the paired difference when the agent reports where a
vulnerability lies. An alarm counts as \emph{in the patched function} when one of its findings lies in
a function the upstream patch changes, and as \emph{elsewhere} when all its findings lie in other functions. An alarm without a located finding counts in neither and enters only the verdict-level paired difference. A responsive system should
raise fewer alarms in the patched function after the fix, whatever else the patched program
contains. A \emph{target-function task} applies the same logic to the verdict by restricting the
scope to the recorded function (Section~\ref{sec:design:extended}).

\subsection{Recognition Analysis}
\label{sec:framework:l3}

Public CVEs may appear in a model's training data. A model that recognizes the project can then respond
to the fix it remembers, independently of the code it reads. A \emph{history appeal} is a session
whose reasoning or findings refer to upstream code, a patched or fixed version, a CVE identifier, or a
known vulnerability, and the replication package lists the matching patterns. We measure how often
history appeals occur, whether the response persists on pairs without them, and whether it persists when identifiers are anonymized consistently across both versions.
Vulnerabilities fixed after the models' stated training cutoffs add a further check.

\subsection{Confidence Analysis}
\label{sec:framework:l2}

With each verdict, the agent reports a confidence in $[0,100]$, which we normalize to $[0,1]$ for
analysis and tables. We elicit the scalar without a separate confidence rationale and evaluate it as a
user-facing signal.

The pair determines which verdict is correct: a correct verdict flags $P^-$ and clears $P^+$. As a result, this analysis is statistically coupled to the core audit. We report three measures: the area under the receiver operating characteristic curve (AUROC), which is the
probability that a correct verdict carries higher confidence than an incorrect one; the expected
calibration error (ECE)~\citep{guo2017calibration}, which is the average difference between confidence
and accuracy; and mean confidence on wrong and right verdicts. Two synthetic controls keep the observed verdicts fixed and replace
confidence, one with a value that tracks correctness and the other with a value set by the emitted
verdict, a zero-information reference for telling correct from wrong verdicts. On the
target-function task, the verdict concerns the target function. Correctness there is independent of
whether $P^+$ contains other vulnerabilities.

\section{Study Design}
\label{sec:design}
This section outlines how each research question is answered. \textbf{RQ1} compares paired alarm rates and
finding-level outcomes under two protocols, on slices, full repositories, post-cutoff vulnerabilities, and Java
pairs, because each evaluation limitation in Section~\ref{sec:intro} can change its answer. \textbf{RQ2} compares each
agent with a single prompt that holds the slice or its recorded target function, measures access to the target code,
and varies that access through the tool-call budget, output cap, and target-code delivery. \textbf{RQ3} combines history
appeals, the response on pairs without them, identifier anonymization, and post-cutoff vulnerabilities, because
memorized public CVEs leave open whether a response reflects the code or a remembered patch. \textbf{RQ4} compares the
AUROC and ECE of verbalized confidence, the signal that a user would turn to when verdicts do not respond, against
counterfactually fixed correctness. The caption of Figure~\ref{fig:study-workflow} maps the short-budget runs and the
extended-protocol runs (Section~\ref{sec:design:extended}) to these questions.

\runin{Evidence labels.} All results except one RQ2 diagnostic are computed mechanically from verdict counts, trajectory parses, and arithmetic on emitted numbers. The
exception is the judge-based citation check, which we report as supporting evidence
(Section~\ref{sec:design:judges}).

\subsection{Corpus}
\label{sec:design:corpus}

Our subjects are counterfactual pairs from JitVul~\citep{yildiz2025jitvul}, a cross-procedural
vulnerability dataset whose entries provide vulnerable and officially fixed versions of
multi-function repositories with call graphs. Unlike the full-repository, post-cutoff, and Java pairs,
which apply the fix to its parent commit (Sections~\ref{sec:design:extended}
and~\ref{sec:design:generalization}), a slice's two versions come from the function bodies that JitVul
records. Their change in the target function need not equal the official fix: of the 150 pairs also
audited as full repositories, it equals the fix in 73 (Section~\ref{appx:representation}).

Starting from 879 pairs, we apply the filters in Section~\ref{sec:framework:subjects}. Of these, 127 pairs ($14.4\%$) are byte-identical across versions because the fixing commit edits a function
other than the recorded one. These pairs lack a counterfactual signal. Another 143 pairs have fewer
than three functions and 65 more than forty, leaving 544 usable pairs from 178 projects, with 475
distinct CVEs and 62 CWE types. In 427 of them, JitVul lacks the body of at least one slice function,
whose file then holds the placeholder text \texttt{None}; in 7 pairs, it is the target function
(Section~\ref{appx:representation}).

To limit the cost of running a multi-step agent on ten systems and a judge panel, the short-budget trajectory, confidence, and intervention analyses use the first 150 pairs in corpus order (the \emph{150-pair subset}) unless
otherwise noted. Because this subset is deterministic and unstratified, we compare it with the main
corpus. It contains 128 distinct CVEs from 74 projects, covers 44 CWE types, and has a median of 10
functions per $P^-$ slice and 11 per $P^+$ slice (11 and 11 in the main corpus). However, its CWE mix differs, with out-of-bounds \emph{write} (CWE-787) most frequent
in the subset and out-of-bounds \emph{read} (CWE-125) in the main corpus. 

To test whether this choice matters, we evaluate all ten systems on a fixed-seed random cohort of
150 usable pairs and Mistral-7B on 150 pairs disjoint from the subset. Section~\ref{sec:rq1:short}
summarizes the results, and Section~\ref{appx:cohort} gives the sampling details and the results in
full. The behavioral analysis is also attempted on the main corpus for six systems. 

Additionally, a small exploratory probe of execution tools (Section~\ref{sec:rq2:boundary})
uses Vul4C~\citep{hu2025sok}, a vulnerability-repair benchmark that ships a proof-of-concept exploit and
a sanitizer build per subject and, like JitVul, is C/C++ and weighted toward memory safety.
Section~\ref{sec:design:generalization} adds post-cutoff C/C++ vulnerabilities and a Java corpus,
and Section~\ref{sec:threats:external} states which results transfer.

\subsection{Models}
\label{sec:design:models}

\begingroup
\setlength{\emergencystretch}{2em}
We audit seven open-weight models, run locally, with the pinned checkpoints
Qwen2.5-Coder-7B-Instruct, Qwen2.5-Coder-32B-Instruct~\citep{hui2024qwen25coder},
DeepSeek-Coder-6.7B-Instruct, DeepSeek-Coder-V2-Lite-Instruct, Mistral-7B-Instruct-v0.3,
Codestral-22B-v0.1, and Qwen3.6-35B-A3B. We refer to them as Qwen-7B, Qwen-32B, DeepSeek-6.7B,
V2-Lite, Mistral-7B, Codestral-22B, and Qwen3.6, and all are loaded in \texttt{bfloat16}. Greedy
outputs can differ across numerical precisions~\citep{du2026greedy}. Thus, the estimates of the locally run models are specific to this precision. Qwen3.6, a mixture-of-experts model, runs with thinking
disabled in its chat template, and the other six have no reasoning mode. Additionally, we evaluate
three hosted models (Claude Opus~4.8, DeepSeek-V3.2, and GLM-5), queried through an
application programming interface (API) between August and September 2026 without a reasoning
parameter. All use the same ReAct harness. The locally run models decode greedily (always emitting
the highest-scoring token) with a repetition penalty of 1.15, and the hosted models decode greedily at
temperature zero where the API accepts a temperature. However, the Opus~4.8 endpoint rejects a temperature, and each of its runs is a single stochastic decode. We also rerun the access interventions on hosted
Mistral-7B-Instruct-v0.2, a different checkpoint from the same family, and label it separately.
\par
\endgroup

Section~\ref{sec:design:extended} adds four hosted models under the extended protocol, for 14 models in total, and Table~\ref{tab:modelcoverage} lists their characteristics and run coverage.

\runin{Selection.} The locally run models span three families and 6.7B--35B parameters, and
the hosted models add two vendors' frontier models, Claude Opus~5.5 and GPT-6~Sol, and the earlier
frontier model Opus~4.8. They also add two large open-weight models, DeepSeek-V3.2 and GLM-5, and
two open-weight models built for agentic coding, Qwen3-Coder-30B and Devstral-2. We audit
general-purpose models under common harnesses and exclude published detector pipelines such as
Vul-RAG~\citep{du2024vulrag} because each fixes its own retrieval and prompts and would confound the
protocol comparison.

\begin{table*}[t]
\caption{System characteristics and repository-inspection coverage. Parameters for
mixture-of-experts models are total/active, and context is the checkpoint or provider limit.
F denotes the 544-pair main corpus, S the 150-pair subset, R the fixed-seed random
cohort, D the disjoint fixed-seed Mistral cohort, I an access intervention, and SC the mini-SWE-agent
(MSWE) harness control. Under the extended protocol (Ext.), X denotes all 544 slices, FR the 150 full
repositories, A identifier anonymization, PC the 150 post-cutoff repositories, J the 99 Java
repositories, AB the protocol ablation, and RR two repeated runs. Mistral-v0.2 is a same-family
control for the interventions, and -- marks a value not published or not confirmed.}
\label{tab:modelcoverage}
\centering
\footnotesize
\setlength{\tabcolsep}{5pt}
\renewcommand{\arraystretch}{1.06}
\fitwidth{%
\begin{tabular}{@{}lccrccl@{}}
\toprule
\textbf{System} & \textbf{Parameters} & \textbf{Run} & \textbf{Year} &
\textbf{Ctx.} & \textbf{Harness} & \textbf{Coverage} \\
\midrule
Qwen-7B        & 7.61B       & local & 2024 & 32K  & ReAct, MSWE & F, S, R, SC \\
Qwen-32B       & 32.5B       & local & 2024 & 32K  & ReAct       & F, S, R \\
DeepSeek-6.7B  & 6.7B        & local & 2023 & 16K  & ReAct       & S, R \\
V2-Lite        & 16B/2.4B    & local & 2024 & 128K & ReAct       & S, R \\
Mistral-7B     & 7B          & local & 2024 & 32K  & ReAct       & F, S, R, D \\
Codestral-22B  & 22B         & local & 2024 & 32K  & ReAct       & F, S, R \\
Qwen3.6        & 35B/3B      & local & 2026 & 256K & ReAct       & S, R \\
\midrule
Opus~4.8       & --          & API   & 2026 & 1M   & ReAct, Ext. & F, S, R, I; X, FR, PC, J, AB, RR \\
DeepSeek-V3.2  & 685B/37B    & API   & 2025 & 160K & ReAct, Ext. & F, S, R, I; X, FR, PC, J, AB \\
GLM-5          & 744B/40B    & API   & 2026 & 200K & ReAct, Ext. & S, R; X, PC, J \\
Opus~5.5       & --          & API   & 2026 & --   & Ext.        & X, FR, A, PC, J, RR \\
Qwen3-Coder-30B & 30B/3B     & API   & 2025 & --   & Ext.        & X, FR, PC, J \\
Devstral-2     & 123B        & API   & 2025 & --   & Ext.        & X, PC, J \\
GPT-6~Sol      & --          & API   & 2026 & --   & Ext.        & X, FR, PC, J \\
\midrule
Mistral-v0.2   & 7B          & API   & 2023 & 32K  & ReAct       & I \\
\bottomrule
\end{tabular}}
\end{table*}

\subsection{Agent Configuration}
\label{sec:design:agent}
This section describes the short-budget protocol, a deliberately constrained condition, and
Section~\ref{sec:design:extended} describes the extended protocol.

The primary agent is a ReAct-style loop~\citep{yao2023react} with read-only tools
(\texttt{list\_dir}, \texttt{read\_file}, \texttt{grep}) and a \texttt{final} action that emits a
verdict, a confidence in $[0,100]$, and a citation. Every step is logged as a (thought, action,
tool output) triple, the basis for the trajectory metrics. The agent starts without repository-level context, whether a file tree, abstract syntax tree, or repository map, and it must call \texttt{list\_dir} to learn what exists. The six locally run models with retained trajectories call it first in
every session.
As a result, file names are visible from step one, and an alarm can name a file that the agent never
opened (Section~\ref{sec:rq2:boundary}).

Each model turn is capped at 256 generated tokens and each tool output at 900 characters. The agent has a budget of eight tool calls, most sessions finish earlier (median 6--7 steps), and a
run truncated before its verdict counts as \texttt{unknown}. The budget binds on at most $3\%$ of
sessions for every model except two. For DeepSeek-6.7B, 94 of 300 sessions end without a parsable
verdict, and for Qwen3.6, 17 of 300 sessions reach the step limit without a final verdict. We retain
their parsed pairs, report the reduced denominators, and treat DeepSeek-6.7B's estimate as sensitive
to missing verdicts. Under both protocols, the $P^-$ and $P^+$ sessions of a pair run back to back in
the same worker.

\runin{Scope of the term ``agent''.} We study a minimal tool-augmented setup that inspects a
function-level repository without compiling, running, or testing code (Section~\ref{sec:threats:external}). It captures
the retrieval-and-reasoning core of recent LLM detectors~\citep{peng2026threeheads,zhu2026vulinstruct,du2024vulrag}
and follows the file-viewing and search interface used by SWE-agent~\citep{yang2024sweagent}. With our own harness,
the tools, budget, and output cap are identical across the systems within each protocol and can be changed one at a
time (Section~\ref{sec:rq1:ablation}). The subjects are small, come with a supplied call graph, and require less
exploration than full upstream repositories.

\subsection{Extended Protocol, Full Repositories, and Baselines}
\label{sec:design:extended}

Because a short-budget null may come from the protocol itself (limitation I), a second protocol changes its four settings (budget, output cap, prompt and final action, and tool interface) and asks for located findings.

\runin{Agent.} The agent converses in alternating turns, and each model turn is cut where the
model starts writing a tool output itself. Text generated after that point never returns as
context. The tools are \texttt{ls} for one directory, \texttt{read\_file}
for 200-line pages, and \texttt{grep} scoped to a path with at most 50 matches, and every path is
confined to the repository root. The budget is 30 tool calls, each tool output is capped at 6000 characters and each model turn at 2000 tokens, and the final action reports a verdict, a confidence on the same scale, and a list of
findings, each with a file, line, CWE, and one-sentence description.

\runin{Turn handling.} By default, the agent stops when a model turn contains a final answer, and otherwise the
turn's first tool action is executed. However, GPT-6~Sol appended a templated final answer to its
first tool action and ended 99\% of slice sessions in its first turn without reading any code.
Therefore, for this model, we execute only the first action of each turn and drop any final answer
that follows it. As a result, its estimates are not strictly comparable with other systems'.

\runin{Tasks and finding-level outcomes.} The any-vulnerability task is used throughout the paper, and the target-function task names the recorded function and its file, leaves the other
files available as context, and asks whether it is vulnerable. In the any-vulnerability task, the
finding-level outcomes of Section~\ref{sec:framework:l1} apply. Because a JitVul slice stores each function in its own file, a finding's file identifies its function, and
each outcome's paired difference is computed exactly as for verdicts.

\runin{Systems.} Seven hosted models are audited under this protocol: Claude Opus~5.5,
Claude Opus~4.8, GPT-6~Sol, DeepSeek-V3.2, GLM-5, Qwen3-Coder-30B-A3B, and Devstral-2-123B, all
queried through the API in December 2026, with greedy decoding for every system except the two Claude models, whose
endpoints reject a temperature setting. No run requests a reasoning mode: GPT-6~Sol runs with its
reasoning effort set to none, the only setting in which it accepts a temperature, and the other
systems run under each endpoint's default. Under that default, Opus~5.5 produced output tokens that were not returned as
text, which indicates internal reasoning that the harness did not keep (Section~\ref{appx:threats}). For Opus~5.5,
the endpoint's safety filter returned an empty response at some steps, and Opus~4.8 had one filtered
step, in one full-repository pair. We count a filtered step as a failed action and also report each result without the affected pairs.

\runin{Full repositories.} For 150 pairs drawn with a fixed seed, one per project, we replace
the function slice with the complete upstream source tree. $P^-$ is the tree at the parent of the
fixing commit, and $P^+$ applies the fixing commit's changes to non-test source files.
As a result, documentation, change logs, and
regression tests, which can announce a fix, are identical across versions. Two pairs whose non-test source change leaves the recorded file untouched are
replaced, and the resulting repositories have a median of 365 files (90th percentile 4090, maximum
15,539). In addition, the same pairs are run as function slices under the same protocol.

\runin{Identifier anonymization.} One identifier mapping shared by both versions rewrites each pair so that the two still differ only where the original versions do. The light variant renames the repository's own
functions, removes comments, and replaces the project name in string literals and
the README. The full variant also renames every other identifier outside C keywords and
standard-library names.

\runin{Protocol ablation and repeated runs.} For Opus~4.8 and DeepSeek-V3.2 on the
subset, the ablation restores one short-budget setting at a time inside the extended protocol, and
then all four. Because the two Claude models decode stochastically, their
extended-protocol slice audit is run twice more on the same pairs (Sections~\ref{appx:ablation} and~\ref{appx:variation}).

\runin{Baselines.} For the six locally run models other than Qwen3.6, two single-shot prompts reuse
the short-budget slices. One concatenates all of a repository's functions (truncated at 4096
tokens), and the other contains the target function as JitVul records it. The seven
extended-protocol systems receive the same two prompts on the main corpus, with the whole slice
untruncated. In 88 of the 544 pairs, the two recorded target bodies are identical up to whitespace
(Section~\ref{appx:representation}). We compare the
whole-slice prompt with the any-vulnerability agent and the target-only prompt with the
target-function agent, on pairs usable in both. Additionally, two static analyzers that work on
unbuilt code run on the main corpus: \textsf{cppcheck} checks C/C++ code for undefined behavior and
common bugs, and \textsf{flawfinder} flags calls to risky library functions by lexical pattern
(Section~\ref{appx:baselines}). Build-based analyzers such as CodeQL and Infer are left to future
work because they must compile the code, and JitVul slices do not compile.

\subsection{Post-Cutoff and Java Corpora}
\label{sec:design:generalization}
Two corpora extend the full-repository audit beyond JitVul, and both are prepared like the full
repositories above, with $P^-$ at the parent of the fixing commit and $P^+$ applying the fix's
changes to non-test source files. The target is the function or method to which our selection script
attributes the most changed hunks in the recorded file, a heuristic: in 25 post-cutoff and 11 Java
pairs, the fix leaves the named target unchanged or the name is not a function of the file
(Section~\ref{sec:rq1:generalization}). Candidates are taken in a fixed order, the selection criteria were fixed
before any audit run, and all seven extended-protocol systems audit both corpora on the
target-function task.

\runin{Post-cutoff C/C++ vulnerabilities.} Candidates are National Vulnerability Database (NVD)
records published from July to December 2026 that link a GitHub fix commit, plus OSS-Fuzz entries in
the Open Source Vulnerabilities (OSV) database from the same period. We keep localized C/C++ fixes
that change one to three source files and at most 60 lines, with at most one pair per project. A
pair is dropped when its fix commit predates July 2026 (73 candidates) or its non-test source patch
misses the target file. The July 2026 threshold postdates the June 2026 training-data cutoff stated for Opus~5.5, the newest audited model, and the April 2026 cutoff stated for GPT-6~Sol. The 150 kept pairs, 142 from NVD and 8 from OSV, cover 38 CWE
types. Their fix commits date from 2 July to 14 December 2026, and the repositories have a median
of 671 files (90th percentile 6453).

\runin{Java.} Vul4J~\citep{bui2022vul4j} lists 129 Java vulnerabilities with their human fix
commits, 79 of which proof-of-vulnerability tests reproduce, and its data are released under
CC~BY~4.0. Because our agents run without tests, we draw on all entries, and 60 of the kept pairs
have such a test. Taking entries in identifier order with at most two per project, we keep 99 pairs
from 80 projects, which cover 20 CWE types with CVEs from 2013 to 2021. Requiring a fetchable GitHub
commit and a patch that changes a named Java method drops 17 entries, and the kept repositories have
a median of 627 files. Because these CVEs are old, this corpus tests transfer to a second language
and leaves memorization to the post-cutoff corpus.

\subsection{LLM Judge and Cross-Vendor Sensitivity Analysis}
\label{sec:design:judges}

For the citation check, an LLM judge (Opus~4.8) decides whether the substance of the agent's
cited evidence appears in what it read. Because a model-produced label must itself be tested for judge dependence, four judges from four
vendors (Anthropic, Mistral, AI21, DeepSeek) label the same trajectories, and we report their agreement as Krippendorff's $\alpha$ (Section~\ref{appx:search}).

\runin{Use of AI and responsible release.} The subjects of study are LLM agents configured as described above. Opus~4.8 is
also the judge for the citation check, and models from three further vendors provide its sensitivity
analysis. No AI system generated the source datasets or the ground-truth labels. Generative AI assisted with language editing, with drafting and organizing parts of the manuscript, and with writing analysis scripts. Figure~\ref{fig:study-workflow} was drawn with OpenAI GPT-6.2 Astra from the authors' description of the protocol; the authors selected, corrected, and verified it. The authors checked every resulting claim, citation, number, and script output and take responsibility for the manuscript. All subjects are already-public CVEs with published upstream fixes. Therefore, this audit discloses no previously unknown vulnerability, and we redistribute no exploit for an unpatched
defect.

\subsection{Statistics}
\label{sec:design:stats}

Section~\ref{appx:plan} links each construct to its metric, unit of analysis, and inference. We
report 95\% confidence intervals (CIs) using Wilson intervals for binomial proportions such as target-file
access, and fixed-seed bootstrap percentiles elsewhere (1000 resamples for AUROC, 20,000 for
paired differences). Each paired difference is tested with McNemar's exact test on its beneficial
and reverse switches. For two conditions compared on the same pairs (such as two budgets, slice and
full repository, or agent and single prompt), we use a paired permutation test with 20,000
resamples and report its $p$-value. Where a family of comparisons is run, we report the
Bonferroni-corrected threshold ($\alpha=0.05$ divided by the number of comparisons) and state when a
nominally significant result does not survive it. We read a null result as a non-detection at the
effect size that its test can detect: at the corrected thresholds and observed discordance rates, the
smallest paired difference detectable with 80\% power is 0.04--0.09 for the short-budget tests on 544 pairs, 0.03--0.13 on the 544 slices under the extended
protocol, and 0.05--0.28 in the other families (Section~\ref{appx:mde}). The analyses of
Sections~\ref{appx:contrasts}--\ref{appx:sensitivity} are descriptive or sensitivity analyses.
The AUROC intervals of Section~\ref{sec:rq4} resample per-version verdicts for the short-budget protocol and pairs
for the target-function analysis. Resampling pairs or CVEs for the short-budget protocol leads to the same conclusions.

\section{Results}
\label{sec:results}
We organize this section around the four research questions.

\subsection{RQ1. To What Extent Do Verdicts Respond to Removal of the Defect?}
\label{sec:rq1}
\approachpar We start with the short-budget protocol, a deliberately constrained condition with verdict-level scoring,
and then rerun the slices under the extended protocol with located findings. Full repositories and the post-cutoff and
Java corpora address missing repository context and memorization, and the last subsections test whether protocol
settings, repeated runs, missing verdicts, or simpler baselines explain the estimates.

\subsubsection{Short-Budget Protocol}
\label{sec:rq1:short}
\finding{Under the short-budget protocol, no system responds detectably on the 544-pair corpus or on either 150-pair cohort.}
Table~\ref{tab:fullcorpusmain} gives the primary short-budget test on all usable pairs for six
systems, whose paired differences range from $-0.009$ to $+0.039$. Five intervals include zero, and
the sixth excludes zero narrowly, but its uncorrected $p$-value exceeds the corrected level for six
tests ($\alpha=0.0083$). All six intervals exclude an increase of $0.10$,
a descriptive benchmark, not a prespecified equivalence margin. The 150-pair subset is less informative because its widest
upper bound reaches $+0.181$. Verdicts change between versions, but beneficial and reverse switches
nearly cancel for every system. Per-model shares of $P^-$ alarms cleared on $P^+$ are in the
replication package.

On this subset (Table~\ref{tab:armeffect}), the
intervals of Qwen-32B and V2-Lite exclude zero, but their uncorrected $p$-values exceed the
corrected level for ten tests ($\alpha=0.005$), and the former falls to near zero on the main
corpus.

\begin{table}[t]
\caption{Paired difference under the short-budget protocol: primary test on all 544 attempted pairs, for
the six systems run on them. Paired $n$ counts
pairs with two parsed verdicts, and the paired difference is $P(\mathrm{alarm}\mid
P^-)-P(\mathrm{alarm}\mid P^+)$. The $p$-value is McNemar's exact test on beneficial and reverse
switches, reported as the ordered count pair $(b,c)$, and intervals are 95\% paired bootstrap
intervals (20{,}000 resamples).}
\label{tab:fullcorpusmain}
\centering
\scriptsize
\setlength{\tabcolsep}{3pt}

\fitwidth{\begin{tabular}{@{}lrrrr@{}}
\toprule
\textbf{System} & \textbf{paired} $n$ & \textbf{paired diff.} & \textbf{95\% CI} & $p$; $(b,c)$ \\
\midrule
Qwen-7B     & 539 & $-0.002$ & $[-0.035,+0.032]$ & 1.00 (42,43) \\
Mistral-7B  & 538 & $+0.022$ & $[-0.009,+0.054]$ & 0.19 (42,30) \\
Codestral-22B & 516 & $+0.021$ & $[-0.017,+0.058]$ & 0.31 (55,44) \\
Qwen-32B    & 542 & $-0.009$ & $[-0.031,+0.013]$ & 0.52 (17,22) \\
DeepSeek-V3.2 & 544 & $+0.013$ & $[-0.039,+0.064]$ & 0.68 (107,100) \\
Opus~4.8        & 534 & $+0.039$ & $[+0.004,+0.077]$ & 0.046 (61,40) \\
\bottomrule
\end{tabular}}
\end{table}

\runin{Patched-version specificity.} $P^+$ may contain other vulnerabilities: even at
minimum risk level 3, \textsf{flawfinder} warns on $26\%$ of $P^+$ programs. Therefore, we interpret the paired
outcome as sensitivity to the recorded defect (Section~\ref{appx:search}), and the finding-level outcomes of
Section~\ref{sec:rq1:extended} separate that response from alarms on other code.

\runin{Cohort checks.} On a fixed-seed random cohort, every interval of the ten systems includes zero, and the two nominal effects on the subset disappear. Additionally, a disjoint
Mistral-7B cohort and three-seed sampled decoding fail to produce a stable positive response
(Section~\ref{appx:cohort}).

\subsubsection{Extended Protocol: Finding-Level and Target-Function Response}
\label{sec:rq1:extended}
\begin{figure*}[t]
\centering
\includegraphics[width=0.75\textwidth]{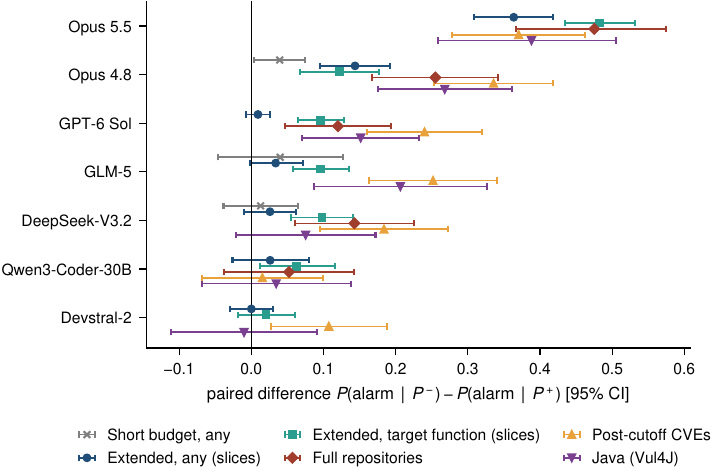}
\caption{Paired difference $P(\mathrm{alarm}\mid P^-)-P(\mathrm{alarm}\mid P^+)$ with 95\% paired
bootstrap intervals for the seven extended-protocol systems. \emph{Short budget}: any-vulnerability
task under the short-budget protocol, on 544 pairs for Opus~4.8 and DeepSeek-V3.2 and on the
150-pair subset for GLM-5, and the other systems were not run under it. \emph{Extended}: 544 JitVul
slices, both tasks. \emph{Full repositories} (not run for GLM-5 and Devstral-2), \emph{post-cutoff},
and \emph{Java} use full upstream repositories and the target-function task. Each point uses all
pairs with a verdict on both versions, and $n$ differs across settings
(Sections~\ref{sec:rq1:extended}--\ref{sec:rq1:generalization}).}
\Description{Forest plot with one row per system and up to six markers per row, one per setting. The
Opus 5.5 markers lie between about 0.36 and 0.48. Opus 4.8 lies near 0.04 under the short budget, near
0.13 on extended slices, and between 0.25 and 0.34 in the three full-repository settings. GLM-5 and
DeepSeek-V3.2 lie between 0 and 0.26, with the largest values on post-cutoff vulnerabilities.
Qwen3-Coder-30B and Devstral-2 lie near zero in every setting except Devstral-2 on post-cutoff
vulnerabilities and Qwen3-Coder-30B on the target-function task on slices, whose intervals exclude zero before correction.}
\label{fig:forest}
\end{figure*}

\finding{Under the extended protocol, systems fall into four descriptive response profiles: strong, moderate, limited to alarm placement and the target-function task, and no detectable response.}
Figure~\ref{fig:forest} shows each extended-protocol system's paired difference in every setting in
which it was run. In every target-function setting of Figure~\ref{fig:forest}, every system responds after correction, with three exceptions: DeepSeek-V3.2 shows no detectable response on Java, and Qwen3-Coder-30B and Devstral-2 show none in any setting.

On all slices (Table~\ref{tab:slicesunified}), Opus~5.5 responds strongly, with a verdict difference
of $+0.364$ on the any-vulnerability task (124 beneficial and 4 reverse switches) and $+0.482$ on the target-function task. Opus~4.8 responds moderately, at $+0.144$ and $+0.122$. The verdict
intervals of GPT-6~Sol, GLM-5, and DeepSeek-V3.2 include zero on the any-vulnerability task.
However, their alarms leave the patched function: alarms with a finding in the patched function
fall by $0.074$--$0.097$, and alarms located elsewhere rise by $0.048$--$0.066$, significantly for
two of them. Table~\ref{tab:slicesunified} shows these rises as
negative values because each difference is $P^-$ minus $P^+$. GPT-6~Sol alarms on 98\% of
vulnerable slices and almost as often on patched ones, which leaves its verdict nearly unchanged. On the target-function task, all three respond after correction.

These profiles are descriptive: between-system tests separate strong from moderate and moderate from
limited after correction, but none separates the limited systems from Qwen3-Coder-30B and Devstral-2
(Section~\ref{appx:contrasts}).

Opus~5.5's estimates rest on fewer pairs, because the endpoint's safety filter emptied at least one
step in 38\% of $P^-$ and 57\% of $P^+$ any-vulnerability sessions and in 38--39\% of
target-function sessions. Every pair without a verdict on both versions contains such a
session. Section~\ref{sec:rq1:variation} bounds the effect of these missing pairs. Excluding every pair with
a filtered session, we obtain $+0.308$ ($n=172$) and $+0.487$ ($n=238$).

\begin{table*}[t]
\caption{Paired differences under the extended protocol on all 544 JitVul slices. $n$ counts pairs
with a verdict on both versions, \emph{In patched function} counts alarms with at least one finding in a
function the upstream patch changes, and \emph{elsewhere} counts alarms whose findings all lie in
other functions (each slice function is its own file). Intervals are 95\% paired bootstrap
intervals, and $^{*}$ marks an exact McNemar $p\leq0.05/7$ within a column.}
\label{tab:slicesunified}
\centering
\footnotesize
\setlength{\tabcolsep}{5pt}
\begin{tabular}{@{}lrlllrl@{}}
\toprule
& \multicolumn{4}{c}{\textbf{Any-vulnerability task}} & \multicolumn{2}{c}{\textbf{Target-function task}} \\
\cmidrule(lr){2-5}\cmidrule(l){6-7}
\textbf{System} & $n$ & \textbf{Verdict} & \stackhead{\textbf{In patched}\\\textbf{function}} & \textbf{Elsewhere} & $n$ & \textbf{Verdict} \\
\midrule
Opus~5.5 & 330 & \stackcell{$+0.364$$^{*}$}{[+0.31, +0.42]} & \stackcell{$+0.421$$^{*}$}{[+0.36, +0.48]} & \stackcell{$-0.058$$^{*}$}{[-0.09, -0.03]} & 423 & \stackcell{$+0.482$$^{*}$}{[+0.43, +0.53]} \\[2pt]
Opus~4.8 & 522 & \stackcell{$+0.144$$^{*}$}{[+0.10, +0.19]} & \stackcell{$+0.132$$^{*}$}{[+0.08, +0.18]} & \stackcell{$+0.013$}{[-0.03, +0.06]} & 531 & \stackcell{$+0.122$$^{*}$}{[+0.07, +0.18]} \\[2pt]
GPT-6~Sol & 544 & \stackcell{$+0.009$}{[-0.01, +0.03]} & \stackcell{$+0.075$$^{*}$}{[+0.04, +0.11]} & \stackcell{$-0.066$$^{*}$}{[-0.10, -0.03]} & 544 & \stackcell{$+0.096$$^{*}$}{[+0.06, +0.13]} \\[2pt]
GLM-5 & 534 & \stackcell{$+0.034$}{[-0.00, +0.07]} & \stackcell{$+0.097$$^{*}$}{[+0.05, +0.14]} & \stackcell{$-0.062$$^{*}$}{[-0.10, -0.02]} & 523 & \stackcell{$+0.096$$^{*}$}{[+0.06, +0.14]} \\[2pt]
DeepSeek-V3.2 & 503 & \stackcell{$+0.026$}{[-0.01, +0.06]} & \stackcell{$+0.074$$^{*}$}{[+0.03, +0.12]} & \stackcell{$-0.048$}{[-0.09, -0.01]} & 469 & \stackcell{$+0.098$$^{*}$}{[+0.06, +0.14]} \\[2pt]
Qwen3-Coder-30B & 499 & \stackcell{$+0.026$}{[-0.03, +0.08]} & \stackcell{$+0.020$}{[-0.02, +0.06]} & \stackcell{$+0.006$}{[-0.03, +0.05]} & 509 & \stackcell{$+0.063$}{[+0.01, +0.12]} \\[2pt]
Devstral-2 & 544 & \stackcell{$+0.000$}{[-0.03, +0.03]} & \stackcell{$+0.040$}{[-0.01, +0.09]} & \stackcell{$-0.004$}{[-0.05, +0.04]} & 543 & \stackcell{$+0.020$}{[-0.02, +0.06]} \\
\bottomrule
\end{tabular}
\end{table*}

We use the finding-level split to test whether alarms on the patched version reflect other
vulnerabilities. Every system except Qwen3-Coder-30B and Devstral-2 raises significantly fewer alarms in the
patched function after the fix, as a responsive system should, although DeepSeek-V3.2's decrease
misses the corrected level when only each alarm's first located finding counts
(Section~\ref{appx:contrasts}). Qwen3-Coder-30B and
Devstral-2 show no detectable response on any outcome after correction, and their alarms in the
patched function show no detectable change, which argues against other vulnerabilities in the patched
program as the cause of their null results. For Qwen3-Coder-30B, 23\% of final turns follow a tool action that was never executed (Section~\ref{appx:threats}), the pattern that led us to execute only the first action for GPT-6~Sol. Therefore, turn handling may contribute to its null result.

In addition, the split bounds the share of $P^+$ alarms that could concern other code. Across the
seven systems, 21--48\% of the $P^+$ alarms with a located finding place every finding outside the
patched function (Opus~5.5: 36 of 175). The other 52--79\% point at the function the fix changed,
and such an alarm can be valid only if the fix is incomplete or the function contains a second
defect. Whether the alarms located elsewhere point to real vulnerabilities remains open
(Section~\ref{sec:threats:construct}).

\runin{Fix cues.} In 223 of the 544 slice pairs (41\%), the fix adds or edits a comment or
string literal in the target function, which can reveal that the code was patched. Without these pairs, every corrected
slice response keeps an interval above zero, and all but DeepSeek-V3.2's in-patched-function difference
still pass correction (Section~\ref{appx:sensitivity}).

\runin{Effect scale.} On the any-vulnerability task, the fix removes a net 40\% of Opus~5.5's
$P^-$ alarms and 18\% of Opus~4.8's, the latter close to the 16\% of the static analyzer
\textsf{cppcheck} (Section~\ref{appx:contrasts}).

\runin{Which pairs respond.} Split by four pair properties fixed before any run, the
target-function response differs little, and Opus~5.5's function-length contrast is the one contrast
between strata that survives correction (Section~\ref{appx:strata}).

\subsubsection{Full Repositories}
\label{sec:rq1:fullrepo}
\finding{On the pairs run in both settings, full repositories raise Opus~4.8's target-function response from $+0.054$ to $+0.252$, and the other four systems show no detectable change.}
Under a paired permutation test, Opus~4.8's rise is significant and the other four systems' changes
are not (Table~\ref{tab:fullvsslice}). The rise keeps its size but misses the corrected level on the 73 pairs whose slice change equals the official
fix, and without the pairs with fix cues it falls to $+0.116$ ($p=0.26$;
Section~\ref{appx:sensitivity}). Qwen3-Coder-30B's slice estimate on the pairs run in both settings is
significant after correction, but its estimate on all slices is not (Table~\ref{tab:slicesunified}).

Besides being larger, a full repository contains headers, macros, type definitions, and the
project's own file layout, and in 75 of the 150 pairs its $P^-$ target function also differs from
the slice's (Section~\ref{appx:representation}). Therefore, comparing the two settings identifies an
effect of repository content as a whole. As on slices, safety filtering leaves Opus~5.5 the fewest matched pairs
(Section~\ref{appx:threats}).

\begin{table*}[t]
\caption{Target-function task on the same pairs, run as function slices and as full upstream
repositories under the extended protocol. $n$ counts pairs with verdicts on both versions in both
settings. The last column gives the change in paired difference and a paired permutation $p$-value.
$^{*}$ marks an exact McNemar $p\leq0.05/5$, and intervals are 95\% paired bootstrap intervals
(20{,}000 resamples).}
\label{tab:fullvsslice}
\centering
\footnotesize
\setlength{\tabcolsep}{5pt}
\fitwidth{\begin{tabular}{@{}lrlll@{}}
\toprule
\textbf{System} & $n$ & \textbf{Slice} & \textbf{Full repository} & \textbf{Full $-$ slice} \\
\midrule
Opus~5.5 & 83 & $+0.434$$^{*}$ [+0.33, +0.54] & $+0.494$$^{*}$ [+0.37, +0.61] & $+0.060$ ($p=0.334$) \\
Opus~4.8 & 147 & $+0.054$ [-0.05, +0.16] & $+0.252$$^{*}$ [+0.16, +0.34] & $+0.197$ ($p=0.006$) \\
GPT-6~Sol & 150 & $+0.107$$^{*}$ [+0.05, +0.17] & $+0.120$$^{*}$ [+0.05, +0.19] & $+0.013$ ($p=0.865$) \\
DeepSeek-V3.2 & 122 & $+0.098$ [+0.02, +0.17] & $+0.139$$^{*}$ [+0.06, +0.23] & $+0.041$ ($p=0.563$) \\
Qwen3-Coder-30B & 124 & $+0.177$$^{*}$ [+0.07, +0.27] & $+0.065$ [-0.03, +0.16] & $-0.113$ ($p=0.125$) \\
\bottomrule
\end{tabular}
}
\end{table*}

\subsubsection{Post-Cutoff and Java Vulnerabilities}
\label{sec:rq1:generalization}
\finding{The systems that respond on the 544 JitVul slices also respond on post-cutoff C/C++ vulnerabilities, and all but DeepSeek-V3.2 respond detectably on Java.}
We use two further corpora, both with full upstream repositories and the target-function task, to
test whether the response depends on JitVul or on vulnerabilities that models may have seen during
training (Section~\ref{sec:design:generalization}). On the post-cutoff C/C++ vulnerabilities
(Table~\ref{tab:generalization}), five systems respond after correction. The interval of Qwen3-Coder-30B includes zero, and Devstral-2's estimate is significant before but not after
correction. On the Java pairs, the same five systems except DeepSeek-V3.2 respond detectably, and across both
corpora the differences of responding systems range from $+0.152$ to $+0.388$. On the pairs whose fix
changes the named target (Section~\ref{sec:design:generalization}), all five post-cutoff responses stay
significant and grow, Devstral-2's becomes significant after correction, and no Java status changes.
Without the pairs with fix cues, GLM-5 on both corpora and DeepSeek-V3.2 on post-cutoff pairs no longer
pass correction (Section~\ref{appx:sensitivity}).

\begin{table}[t]
\caption{Target-function task on two further corpora, run as full upstream repositories under the
extended protocol. \emph{Post-cutoff}: 150 C/C++ vulnerabilities, one per project, whose fix commits
date from July to December 2026. \emph{Java}: 99 Vul4J pairs from 80 projects. $n$ counts pairs with
a verdict on both versions, intervals are 95\% paired bootstrap intervals, and $^{*}$ marks an exact
McNemar $p\leq0.05/7$ within a column.}
\label{tab:generalization}
\centering
\scriptsize
\setlength{\tabcolsep}{3pt}
\fitwidth{\begin{tabular}{@{}lrlrl@{}}
\toprule
& \multicolumn{2}{c}{\textbf{Post-cutoff C/C++ CVEs}} & \multicolumn{2}{c}{\textbf{Java (Vul4J)}} \\
\cmidrule(lr){2-3}\cmidrule(l){4-5}
\textbf{System} & $n$ & \textbf{Paired difference} & $n$ & \textbf{Paired difference} \\
\midrule
Opus~5.5 & 108 & $+0.370$$^{*}$ [+0.28, +0.46] & 85 & $+0.388$$^{*}$ [+0.27, +0.51] \\
Opus~4.8 & 146 & $+0.336$$^{*}$ [+0.25, +0.42] & 97 & $+0.268$$^{*}$ [+0.18, +0.37] \\
GPT-6~Sol & 150 & $+0.240$$^{*}$ [+0.16, +0.32] & 99 & $+0.152$$^{*}$ [+0.07, +0.24] \\
GLM-5 & 135 & $+0.252$$^{*}$ [+0.16, +0.34] & 92 & $+0.207$$^{*}$ [+0.09, +0.33] \\
DeepSeek-V3.2 & 136 & $+0.184$$^{*}$ [+0.10, +0.27] & 93 & $+0.075$ [-0.02, +0.17] \\
Qwen3-Coder-30B & 131 & $+0.015$ [-0.07, +0.10] & 87 & $+0.034$ [-0.07, +0.14] \\
Devstral-2 & 149 & $+0.107$ [+0.03, +0.19] & 99 & $-0.010$ [-0.12, +0.09] \\
\bottomrule
\end{tabular}}

\end{table}

Opus~4.8's post-cutoff difference is at least as large as its JitVul full-repository one ($+0.255$ on
all its usable full-repository pairs). As on JitVul, every pair Opus~5.5 lost contains a filtered
session (Section~\ref{appx:threats}).

\subsubsection{Which Protocol Settings Matter}
\label{sec:rq1:ablation}
\finding{Restoring all four short-budget settings reproduces the short-budget null. Restoring the 900-character output cap or the original tools alone already brings Opus~4.8's estimate to zero, and the ablation cannot attribute the protocol difference to a single setting.}
On the 512 pairs usable in both runs, Opus~4.8's any-vulnerability difference is $+0.100$ higher under the extended protocol than under the short-budget protocol ($[+0.04,+0.16]$, paired permutation $p=0.001$), and DeepSeek-V3.2's changes by $+0.008$ on its 503 such pairs ($[-0.06,+0.07]$). Pair sampling does not explain the Opus~4.8 shift. However, each of its estimates comes from one stochastic run, and the two runs were made months apart (Section~\ref{sec:threats:internal}). On the 150-pair subset, restoring one short-budget setting at a time lowers Opus~4.8's extended-protocol estimate from $+0.117$ to between zero and $+0.068$, and restoring all four gives zero (Section~\ref{appx:ablation}), but no interval in the ablation survives correction, and the extended estimate on the same pairs
varies by up to $0.12$ across three runs (Section~\ref{sec:rq1:variation}).

\subsubsection{Run-to-Run Variation and Missing Verdicts}
\label{sec:rq1:variation}
\finding{Opus~5.5's estimates stay within 0.11 across runs and survive worst-case imputation. Opus~4.8's any-vulnerability estimate moves across runs by up to 0.12, and under worst-case imputation DeepSeek-V3.2's target-function intervals on slices and in full repositories include zero.}
In two repeated runs on the 150-pair subset, Opus~4.8's target-function estimate is stable, and
executing just the first action of each turn moves it more than repeated decoding does. When every missing verdict is
imputed against a response (worst-case imputation), Opus~5.5 keeps $+0.064$ ($[+0.015,+0.116]$) on the
any-vulnerability task (Section~\ref{appx:variation}).

\subsubsection{Non-Agentic and Static Baselines}
\label{sec:rq1:baselines}
\finding{For six short-budget systems, neither the agent nor a single prompt responds after correction, and the static analyzer \textsf{cppcheck} clears significantly more alarms than it adds.}
The six are the locally run systems other than Qwen3.6, and their single prompts hold either the whole
slice or the target function. Across all pairs, \textsf{cppcheck}'s paired difference is $+0.028$, and
\textsf{flawfinder} barely changes (Section~\ref{appx:baselines}).

\rqanswer{RQ1}{Whether verdicts respond to removal of the recorded defect depends on the system and the protocol.
Under the short-budget protocol, no system responds detectably. Under the extended protocol, Opus~5.5 responds strongly
(worst-case bound $+0.064$ on the any-vulnerability task) and Opus~4.8 moderately. GPT-6~Sol, GLM-5, and DeepSeek-V3.2
change where they place alarms and respond on the target-function task, and Qwen3-Coder-30B and Devstral-2 show no
detectable response on the 544 slices. Full repositories raise Opus~4.8's response, and the five responding systems also
respond on post-cutoff vulnerabilities and, except DeepSeek-V3.2, detectably on Java.}

\subsection{RQ2. How Does Access Relate to the Response?}
\label{sec:rq2}
\approachpar We first ask whether the response on slices needs exploration at all, then relate the response to access between and within systems, and finally manipulate that access under the short-budget protocol.

\subsubsection{Exploration Against a Single Prompt}
\label{sec:rq2:singleshot}
\finding{On slices, only Opus~4.8 on the any-vulnerability task responds significantly more as an agent than as a single prompt, and the prompt uses a small fraction of the agent's tokens.}
Opus~5.5's single prompts respond about as strongly as its agent (Table~\ref{tab:singleshot}), and the
endpoint filtered none of its single-prompt sessions. Opus~4.8's agent responds more than its single prompt on the
any-vulnerability task (by $+0.103$, permutation $p<0.001$) but not on the target-function task. For
the other five systems, no difference survives correction for the fourteen comparisons
($\alpha=0.0036$; minimum detectable effects 0.05--0.12, Section~\ref{appx:mde}). Two pass an
uncorrected test, GPT-6~Sol and GLM-5 on the target-function task ($+0.050$ and $+0.059$), but without
the 88 pairs whose target-only prompts are identical up to whitespace, no
target-function difference passes even an uncorrected test (Section~\ref{appx:sensitivity}). Because
the whole-slice prompt already holds every function that the agent can read, the whole-slice
comparison cannot show an exploration benefit. It shows that on slice-sized code, the response does
not need exploration, and that whether a verdict responds depends more on how the model judges the
code than on how the agent explores it. However, in full
repositories, which exceed one prompt, the agent must find the relevant context itself, and there
Opus~4.8's response rises (Section~\ref{sec:rq1:fullrepo}).

\begin{table*}[t]
\caption{Extended-protocol agent against single-shot prompts on the 544 JitVul
slices. The whole-slice prompt concatenates every function of the slice, untruncated; the target-only
prompt contains the target function as JitVul records it, whose two versions are identical up to
whitespace in 88 pairs. $n$ counts pairs with verdicts on both versions in both runs. $\Delta$ is the agent's
paired difference minus the single-shot one, and $p$ is its paired permutation $p$-value; $^{*}$ marks an exact
McNemar $p\leq0.05/7$ within a column. Intervals are 95\% paired bootstrap intervals (20{,}000 resamples), and those for $\Delta$ resample the same pairs.}
\label{tab:singleshot}
\centering
\footnotesize
\setlength{\tabcolsep}{5pt}
\textbf{(a) Any-vulnerability task vs.\ whole-slice prompt}\\[2pt]
\fitwidth{\begin{tabular}{@{}lrlllr@{}}
\toprule
\textbf{System} & $n$ & \textbf{Agent} & \textbf{Single-shot} & \textbf{$\Delta$} & $p$ \\
\midrule
Opus~5.5 & 329 & $+0.365$$^{*}$ [+0.31,\,+0.42] & $+0.368$$^{*}$ [+0.31,\,+0.42] & $-0.003$ [-0.05,\,+0.05] & 1.000 \\
Opus~4.8 & 522 & $+0.144$$^{*}$ [+0.10,\,+0.19] & $+0.040$$^{*}$ [+0.02,\,+0.06] & $+0.103$ [+0.05,\,+0.16] & $<$0.001 \\
GPT-6~Sol & 544 & $+0.009$ [-0.01,\,+0.03] & $+0.015$ [-0.00,\,+0.03] & $-0.006$ [-0.03,\,+0.02] & 0.779 \\
GLM-5 & 534 & $+0.034$ [-0.00,\,+0.07] & $+0.017$ [-0.01,\,+0.04] & $+0.017$ [-0.03,\,+0.06] & 0.498 \\
DeepSeek-V3.2 & 503 & $+0.026$ [-0.01,\,+0.06] & $+0.004$ [-0.02,\,+0.03] & $+0.022$ [-0.02,\,+0.06] & 0.369 \\
Qwen3-Coder-30B & 499 & $+0.026$ [-0.03,\,+0.08] & $+0.020$ [-0.01,\,+0.05] & $+0.006$ [-0.06,\,+0.07] & 0.896 \\
Devstral-2 & 544 & $+0.000$ [-0.03,\,+0.03] & $+0.009$ [-0.00,\,+0.02] & $-0.009$ [-0.04,\,+0.02] & 0.656 \\
\bottomrule
\end{tabular}}

\vspace{6pt}
\textbf{(b) Target-function task vs.\ target-only prompt}\\[2pt]
\fitwidth{\begin{tabular}{@{}lrlllr@{}}
\toprule
\textbf{System} & $n$ & \textbf{Agent} & \textbf{Single-shot} & \textbf{$\Delta$} & $p$ \\
\midrule
Opus~5.5 & 422 & $+0.481$$^{*}$ [+0.43,\,+0.53] & $+0.460$$^{*}$ [+0.41,\,+0.51] & $+0.021$ [-0.03,\,+0.07] & 0.460 \\
Opus~4.8 & 531 & $+0.122$$^{*}$ [+0.07,\,+0.18] & $+0.119$$^{*}$ [+0.08,\,+0.15] & $+0.004$ [-0.06,\,+0.07] & 0.954 \\
GPT-6~Sol & 544 & $+0.096$$^{*}$ [+0.06,\,+0.13] & $+0.046$$^{*}$ [+0.02,\,+0.07] & $+0.050$ [+0.01,\,+0.09] & 0.013 \\
GLM-5 & 523 & $+0.096$$^{*}$ [+0.06,\,+0.14] & $+0.036$ [+0.00,\,+0.07] & $+0.059$ [+0.01,\,+0.11] & 0.020 \\
DeepSeek-V3.2 & 469 & $+0.098$$^{*}$ [+0.06,\,+0.14] & $+0.081$$^{*}$ [+0.04,\,+0.12] & $+0.017$ [-0.04,\,+0.07] & 0.600 \\
Qwen3-Coder-30B & 509 & $+0.063$ [+0.01,\,+0.12] & $+0.051$$^{*}$ [+0.03,\,+0.08] & $+0.012$ [-0.05,\,+0.07] & 0.736 \\
Devstral-2 & 543 & $+0.020$ [-0.02,\,+0.06] & $-0.007$ [-0.02,\,+0.01] & $+0.028$ [-0.01,\,+0.07] & 0.217 \\
\bottomrule
\end{tabular}}
\end{table*}

Additionally, exploring is expensive: counting cached input, a median agent session processes 4 to 69
times as many tokens as the single prompt (Section~\ref{appx:cost}). In the one case where exploring adds a response, Opus~4.8 on the any-vulnerability task,
the agent processes 4.7 times as many tokens.

\subsubsection{Target Access}
\label{sec:rq2:exposure}
\finding{Reaching the target is insufficient for a response: under the extended protocol, every system opens the target file on most of its alarms, but two systems show no detectable response.}
Under the short-budget protocol, most alarms of the locally run models are raised without opening the target file. Across the four locally run models whose trajectories we analyzed (Qwen-7B, Qwen-32B, Mistral-7B, and Codestral-22B), $76\%$ of $P^-$ alarms come from sessions that never open it, with a per-model
miss rate of 45--100\%. These trajectory analyses exclude DeepSeek-6.7B, which calls no valid tool in about 30\% of its steps, V2-Lite, which has no retained trajectories, and Qwen3.6, which was audited after them. Table~\ref{tab:armeffect} gives Qwen3.6's file access (0.53). Such an alarm may concern other vulnerable code; the finding-level outcomes of Section~\ref{sec:rq1:extended} separate these alarms from alarms in the patched function.

\runin{High-access controls.} Even when systems open the target file, three
controls covering different systems and harnesses show no detectable response. Across all 544 pairs, Opus~4.8 opens
the target file on $88.5\%$ of its $P^-$ alarms but clears the patched version for $12.7\%$ of them.
On the 150-pair subset, GLM-5 opens the target file on all 80 pairs it alarms on, but its paired difference is nonsignificant. Mini-SWE-agent~\citep{yang2024sweagent}, which uses real shell
commands and a different prompt, runs Qwen-7B and opens the target file on all 35 pairs it alarms on, but clears 10 of those alarms on $P^+$. Because these high-access settings still show no
detectable response, retrieval failure can explain at most part of the short-budget null.

\runin{Extended protocol.} With the larger call budget and paged reads,
every system opens the target file on most of its alarms (Table~\ref{tab:accessext}). Among $P^-$
alarms on the target-function task, which names the file, target-file access is 0.92--1.00 and thus
close to saturated. Even so, paired differences range from $+0.020$ to $+0.482$ between systems that open
the same target file. Devstral-2 and Qwen3-Coder-30B open the target file on nearly every target-function
alarm, but both remain nonsignificant after correction.

These access figures are file-level, and target-file access is more permissive than target-function
exposure. In the short-budget Opus~4.8 run with a 6000-character output cap
(Section~\ref{appx:interventions}, $n=149$), target-file access is $0.919$ but target-function
exposure is $0.691$.

\runin{Changed lines within a system.} For Opus~4.8, the paired difference is $+0.197$
when the $P^+$ session read the target function's changed lines and $+0.008$ when it did not
(any-vulnerability task, permutation $p=0.001$), and $+0.153$ against $-0.079$ on the target-function
task ($p=0.007$). The split is observational, because each session chose what to read. No other system
with enough pairs to test shows it, and Qwen3-Coder-30B's runs the other way on the target-function
task ($+0.028$ against $+0.179$, $p=0.016$; Section~\ref{appx:exposure}).

\subsubsection{Access Interventions}
\label{sec:rq2:interventions}
\finding{Under the short-budget protocol, where all access manipulations run, the response changes detectably in a single case: target code placed in the opening prompt, for Opus~4.8.}
Section~\ref{appx:interventions} collects the intervention and control runs. Each intervention holds the subjects and decoding fixed and
changes one factor: the call budget, the output cap, or the delivery of the target code.

First, the tool-call budget changes exploration, but the response shows no detectable change. Larger budgets make all three models explore more and raise target-file access for Opus~4.8 and
DeepSeek-V3.2, but the response stays close to baseline (Figure~\ref{fig:dose}). Mistral-v0.2 makes slightly more calls ($3.6$ to $4.3$), and its access stays
low. Opus~4.8 explores $2.5\times$ as much on average, but across the 149 subjects usable under
both budgets its paired difference changes by $+0.007$ ($[-0.081,+0.094]$, permutation $p=1.0$).
Second, the output cap does not detectably change the response either: the 6000-character cap, which makes 77\% of target functions fully visible, leaves Opus~4.8's estimate unchanged at the baseline's $+0.047$.

Finally, delivery in the opening prompt is the one manipulation that detectably changes the response. In the
delivery comparison, we hold the target code byte-identical and vary how it arrives. For Opus~4.8,
delivery in the opening prompt exceeds delivery as the step-3 tool output by $+0.109$ across 368
subjects usable in both ($[+0.048,+0.169]$, paired permutation $p=0.0008$). In addition, a rerun of this condition with 6000-character outputs, in which no session failed (an earlier run lost 63 of 150 subjects to API errors), shifts Opus~4.8's estimate by $+0.137$ ($[+0.041,+0.240]$, over 146 subjects). A shift that large lies outside the budget interval above, although smaller budget effects remain possible. For Opus~4.8, delivering the target code as the
tool output of steps 2, 3, 5, or 7 produces no decline across steps (pooled
$+0.067$, $[+0.029,+0.102]$), unlike the distance effect reported for single-shot
localization~\citep{sovrano2025lostend}. DeepSeek-V3.2 estimates range from $+0.013$ to $+0.047$ and
vary irregularly across arrival steps. Because message role, timing, and position change together at
the boundary between prompt and tool output, this comparison links the shift to the delivery channel
as a whole.

\subsubsection{Repository Scale, Search, and Execution}
\label{sec:rq2:boundary}
\finding{Larger repositories go with lower access, in an observational comparison of different pairs, and an agent offered execution tools rarely uses them.}
\runin{Repository scale.}
We also run the short-budget audit on all admissible JitVul pairs above the 40-function cap (median
67 functions, maximum 233). Target-file access among $P^-$ alarms falls to $0.10$ for DeepSeek-V3.2
and $0.259$ for Opus~4.8, from $0.45$ and $0.885$ on smaller repositories. The access drop is
stable, but the paired differences remain imprecise (Section~\ref{appx:interventions}), with intervals
too wide to support equivalence. However, under the extended protocol, Opus~4.8's target-file access
on full repositories remains 0.92, measured as in Table~\ref{tab:accessext}.

\runin{Search and execution.} Searches from four locally run models rarely name the recorded
target. When offered execution tools on Vul4C subjects, Opus~4.8 used them in 17 of its 246 tool calls
(Section~\ref{appx:search}).

\rqanswer{RQ2}{Access to the defect-relevant code does not determine whether an agent's verdict responds (an
access--response gap). Under the extended protocol, every system opens the target file on 72--100\% of its alarms, but two
systems stay nonsignificant after correction. Under the short-budget protocol, systems that open it on most of their
alarms show no detectable response, and of the access interventions, only target code in the opening prompt changes a
response detectably (Opus~4.8). Within Opus~4.8, the response is concentrated in pairs whose patched session read the
changed lines (an observational split). On slices, where a single prompt can hold the code, only Opus~4.8 on the
any-vulnerability task responds significantly more as an agent than as a single prompt.}

\subsection{RQ3. What Role Does Project Recognition Play?}
\label{sec:rq3}
\approachpar We combine history appeals, the response on pairs without them, identifier
anonymization, and the post-cutoff corpus.

\finding{On JitVul slices, frequent appeals to project history are confined to the Claude models. Recognition is
consistent with Opus~4.8's slice response, but each Claude model also responds on pairs without history
appeals: Opus~4.8 in full repositories and Opus~5.5 on the target-function task.}
Table~\ref{tab:memorisation} shows that Opus~5.5 appeals to remembered project history in 59--70\%
of sessions and Opus~4.8 in 40--71\%, against at most 12\% for the other five systems. The appeals name upstream code or CVEs, as when Opus~5.5, under full anonymization, identified an
anonymized function as ``tcpdump's BGP \texttt{decode\_rt\_routing\_info()} before the
CVE-2017-13053'' fix.

\begin{table*}[t]
\caption{History appeals and paired difference under the extended protocol (JitVul slices). An appeal
is a session whose reasoning or findings mention upstream code, a patched or fixed version, a CVE
identifier, or a known vulnerability. \emph{Pairs without appeal} keeps pairs in which neither session
appeals. Bottom: Opus~5.5 on the target-function task, on matched pairs with verdicts under both
original and anonymized identifiers. $^{*}$ marks an exact McNemar $p\leq0.05/7$ (top) or
$p\leq0.05/2$ (bottom). Intervals are 95\% paired bootstrap intervals (20{,}000 resamples).}
\label{tab:memorisation}
\centering
\footnotesize
\setlength{\tabcolsep}{5pt}
\begin{tabular}{@{}llllll@{}}
\toprule
\textbf{System} & \textbf{Task} & \stackhead{\textbf{Appeal}\\$P^-$/$P^+$} & \textbf{All pairs} & \stackhead{\textbf{Pairs without}\\\textbf{appeal}} & $n$ \\
\midrule
Opus~5.5 & any & 0.70/0.66 & $+0.364$$^{*}$ [+0.31, +0.42] & $+0.132$ [+0.00, +0.26] & 38 \\
Opus~5.5 & func & 0.60/0.59 & $+0.482$$^{*}$ [+0.43, +0.53] & $+0.260$$^{*}$ [+0.17, +0.36] & 77 \\
Opus~4.8 & any & 0.71/0.71 & $+0.144$$^{*}$ [+0.10, +0.19] & $+0.067$ [-0.05, +0.18] & 60 \\
Opus~4.8 & func & 0.40/0.44 & $+0.122$$^{*}$ [+0.07, +0.18] & $+0.018$ [-0.07, +0.10] & 220 \\
GPT-6~Sol & any & 0.00/0.00 & $+0.009$ [-0.01, +0.03] & $+0.009$ [-0.01, +0.03] & 544 \\
GPT-6~Sol & func & 0.01/0.01 & $+0.096$$^{*}$ [+0.06, +0.13] & $+0.094$$^{*}$ [+0.06, +0.13] & 532 \\
GLM-5 & any & 0.01/0.01 & $+0.034$ [-0.00, +0.07] & $+0.036$ [+0.00, +0.07] & 526 \\
GLM-5 & func & 0.01/0.01 & $+0.096$$^{*}$ [+0.06, +0.14] & $+0.101$$^{*}$ [+0.06, +0.14] & 513 \\
DeepSeek-V3.2 & any & 0.12/0.12 & $+0.026$ [-0.01, +0.06] & $+0.035$ [-0.00, +0.07] & 396 \\
DeepSeek-V3.2 & func & 0.07/0.08 & $+0.098$$^{*}$ [+0.06, +0.14] & $+0.094$$^{*}$ [+0.05, +0.14] & 405 \\
Qwen3-Coder-30B & any & 0.05/0.04 & $+0.026$ [-0.03, +0.08] & $+0.018$ [-0.04, +0.07] & 456 \\
Qwen3-Coder-30B & func & 0.01/0.01 & $+0.063$ [+0.01, +0.12] & $+0.062$ [+0.01, +0.12] & 501 \\
Devstral-2 & any & 0.00/0.00 & $+0.000$ [-0.03, +0.03] & $+0.000$ [-0.03, +0.03] & 543 \\
Devstral-2 & func & 0.00/0.00 & $+0.020$ [-0.02, +0.06] & $+0.018$ [-0.02, +0.06] & 541 \\
\midrule
\multicolumn{2}{@{}l}{\stackheadl{\textbf{Opus~5.5, func,}\\\textbf{matched pairs}}} & \stackhead{\textbf{Appeal (anon.)}\\$P^-$/$P^+$} & \stackhead{\textbf{Original}\\\textbf{identifiers}} & \stackhead{\textbf{Anonymized}\\\textbf{identifiers}} & $n$ \\
\midrule
\multicolumn{2}{@{}l}{function names renamed} & 0.52/0.51 & $+0.483$$^{*}$ [+0.43, +0.54] & $+0.526$$^{*}$ [+0.47, +0.58] & 350 \\
\multicolumn{2}{@{}l}{all identifiers renamed} & 0.33/0.30 & $+0.510$$^{*}$ [+0.45, +0.57] & $+0.456$$^{*}$ [+0.39, +0.52] & 241 \\
\bottomrule
\end{tabular}
\end{table*}

When we restrict each system to pairs without appeals, the two Claude models separate: on the
target-function task, Opus~5.5 still responds ($+0.260$, with all 20 switches beneficial), and
Opus~4.8's response falls to $+0.018$. In full repositories, by contrast, Opus~4.8's response
persists on pairs without appeals or filtered steps ($+0.257$, $n=70$, with all 18 switches
beneficial). Because the model's own appeals select these subsets, they are nonrandom: pairs it did not recognize or recognized without saying so. Additionally, the split does not depend on the two broadest appeal patterns (Section~\ref{appx:threats}).

Opus~5.5 still responds when identifiers are anonymized, at $+0.456$ on matched pairs under the full variant (Table~\ref{tab:memorisation}). In addition, recognition survives renaming: about a third of sessions still
appeal to project history when every identifier is renamed. However, full anonymization leaves
338 of 1088 sessions without a verdict, and 78\% of its sessions contain a filtered step. With original identifiers, the lost
pairs respond comparably ($+0.445$, $n=182$) to those kept.

\runin{Post-cutoff vulnerabilities.}
The post-cutoff corpus (Section~\ref{sec:rq1:generalization}) tests recognition from the other side,
because its fixes were committed after the stated training-data cutoff of the newest audited model.
There, the appeal proxy still matches 16--23\% of Claude sessions, against at most 11\% for the other systems. Thus, a match is not by itself evidence of recognition. On these post-cutoff
repositories, both Claude models respond (Table~\ref{tab:generalization}), and Opus~4.8 responds at
$+0.333$ even on the 96 pairs without appeals (33 beneficial and 1 reverse switch). Therefore,
Opus~4.8 can respond in full repositories without a history appeal. On slices, by contrast, its response
is not detectable on pairs without a history appeal. The two results are consistent with a reading in which
recognition stands in for missing repository context. Because the post-cutoff vulnerabilities
ran only as full repositories, the slice side of this reading rests on JitVul.

\rqanswer{RQ3}{The evidence is consistent with recognition explaining Opus~4.8's slice response, but neither Claude
model needs a history appeal to respond. Both match the history-appeal patterns in 40--71\% of slice
sessions and in 16--23\% of post-cutoff sessions. On pairs without appeals, Opus~4.8's response is not detectable on slices
but persists in full repositories, including post-cutoff ones, and Opus~5.5 responds on the target-function task.}

\subsection{RQ4. How Well Does Confidence Signal Verdict Errors?}
\label{sec:rq4}
\approachpar We compare the AUROC and ECE of verbalized confidence with two synthetic controls under
two definitions of correctness: the paired versions and the target-function task.

\finding{Verbalized confidence is close to the verdict-only control under the short-budget protocol except for Opus~4.8, but on the target-function task it exceeds the control for four of seven systems. However, its discrimination stays weak.}
Confidence tied to correctness yields a perfect
AUROC on all three tested models (Qwen-7B, Mistral-7B, and DeepSeek-6.7B). In contrast, the uninformative
verdict-only control yields $0.502$, $0.497$, and $0.505$. Short-budget AUROCs range
from 0.47 to 0.57, and most systems fall near this verdict-only control (Table~\ref{tab:conftarget}(a)). Only Opus~4.8 exceeds it, by $+0.078$ ($[+0.04,+0.12]$, pair-clustered bootstrap), and only its AUROC interval excludes 0.5.

Opus~4.8 discriminates weakly but detectably, and its mean
confidence differs by 0.03 between wrong and right verdicts. Because the difference is at most this size in every system, ECE mainly reflects confidence level and correlates with mean confidence across
systems (Spearman $\rho=0.81$, exact permutation $p=0.006$). Qwen3.6, for example, reports maximum
confidence on $56\%$ of its verdicts, but its counterfactual accuracy is $0.50$.

\runin{Target-function correctness.} Counting an alarm on $P^+$ as wrong is safest when
other functions are out of scope, as in the target-function task. On that task,
confidence AUROC ranges from 0.48 to 0.59 across the seven extended-protocol systems and both
repository settings (Table~\ref{tab:conftarget}(b)). The verdict-only control falls below 0.5 for systems that alarm often (0.44--0.47), because a confidence that only encodes ``yes'' ranks wrong alarms above correct clears. Against this control, confidence adds about 0.10--0.14 AUROC for Opus~5.5, GPT-6~Sol, and DeepSeek-V3.2 in both settings and 0.05 for GLM-5 on slices, with pair-clustered intervals above zero, but nothing detectable for Opus~4.8, Qwen3-Coder-30B, and Devstral-2. However, mean confidence differs by at most
0.03 between wrong and right verdicts. Opus~5.5's average confidence matches its
accuracy (ECE 0.05--0.06) but barely ranks its errors.

\rqanswer{RQ4}{Under the short-budget protocol, verbalized confidence is close to the verdict-only
control except for Opus~4.8. On the target-function task, it exceeds the control for Opus~5.5,
GPT-6~Sol, DeepSeek-V3.2, and GLM-5, by 0.05--0.14 AUROC, but no AUROC exceeds 0.59. Thus,
confidence carries a weak signal beyond the verdict.}

\section{Discussion}
\label{sec:discussion}

Across the four RQs, systems that open the same target file differ in whether their verdicts respond. These results do
not support, in its general form, the hypothesis that repository exploration grounds verdicts in the recorded defect
(Section~\ref{sec:intro}). Besides the access--response gap, the short-budget interventions bear on it: a larger budget
or output cap leaves the response close to baseline even where it raises access, although inside the extended protocol
restoring the output cap or the original tools alone brings Opus~4.8's estimate to zero, which suggests that the
settings interact. Opus~4.8 is a partial exception: its response is concentrated in pairs whose patched session read the
changed lines, an observational association that fits the hypothesis, and it rises with the target code in its opening
prompt and in full repositories, where the agent must find the context itself.

\subsection{Interpreting the Access--Response Gap}
\label{sec:discussion:mechanism}

The access--response gap holds under the short-budget protocol for every system that opens the target file. Under the extended protocol, it holds for Qwen3-Coder-30B and Devstral-2,
narrows for Opus~4.8, GPT-6~Sol, GLM-5, and DeepSeek-V3.2, and is smallest for Opus~5.5. Because every
extended-protocol system opens the target file on most of its alarms, the remaining gap separates
systems that open the same target file. The differences persist when each system receives the whole
slice in a single prompt (Section~\ref{sec:rq2:singleshot}). Thus, these systems differ mainly in
how they judge the code, although our measures leave open how individual verdicts form.

The gap also depends on how it is measured. Besides the protocol, which moves Opus~4.8's response
(Section~\ref{sec:rq1:ablation}), a repository-level verdict can hide a response: GPT-6~Sol, GLM-5, and DeepSeek-V3.2 move their
alarms on patched code to other functions. 

\runin{How slices can suppress Opus~4.8's response.} A function slice removes the context that
decides whether a defect is reachable. In 15 of the 147 pairs usable in both settings, Opus~4.8
alarms on both versions of the slice but only on $P^-$ in the full repository. For
CVE-2018-16420 in OpenSC, the slice supplies a reduced type definition, from which the agent
concludes that a \texttt{memcpy} in the patched function over-reads. In the full repository, the
agent finds the two allocation sites of the source buffer, sees that each allocates exactly the
copied length, and clears the patched code. For CVE-2010-3696 in FreeRADIUS, the caller that
enforces a minimum packet length lies outside the slice. Without such context, an alarm on patched
code is the cautious answer, which an audit on slices records as a missing response. Repository
content is thus one route to a response and, for Opus~4.8, recognition may be another
(Section~\ref{sec:rq3}), two routes that slice-based evaluation conflates.

\subsection{What Changes Relative to Prior Work}
\label{sec:discussion:prior}

Prior paired studies conclude that learned detectors treat a vulnerable function and its patched
version alike~\citep{risse2024uncovering,ding2025primevul}, and SecPRBench observes the same for
review agents, which often write nearly identical findings for a change and its fixed
companion~\citep{yang2026secprbench}. Our results qualify this view in three ways. First, whether a system treats the two versions alike depends on the protocol: on the same pairs, Opus~4.8's
response becomes significant when the extended protocol replaces the short-budget one. Second, it
depends on context: on the same pairs, full repositories raise Opus~4.8's target-function response
(Section~\ref{sec:rq1:fullrepo}), in line with the finding that judging most functions requires their
context~\citep{risse2025topscore}. Third, on slices, the benefit of interprocedural context reported
for JitVul agents~\citep{yildiz2025jitvul} is largely available without exploration: six of seven agents do not respond significantly more than a single prompt (Section~\ref{sec:rq2:singleshot}), in line with the finding that simple baselines can match complex agents on general benchmarks~\citep{kapoor2024agentsmatter}. 

 SecLLMHolmes found that renaming identifiers changes LLM
vulnerability answers~\citep{ullah2024llmscannot}, but in our paired setting, renaming every
identifier leaves Opus~5.5's response in place. 

\subsection{Implications}
\label{sec:discussion:implications}

\begin{table*}[t]
\caption{Reporting checklist for paired audits of read-only vulnerability detection agents, with the consequence observed
in this study when the item is omitted.}
\label{tab:checklist}
\centering
\footnotesize
\setlength{\tabcolsep}{5pt}
\begin{tabular}{@{}>{\raggedright\arraybackslash}p{0.40\linewidth}>{\raggedright\arraybackslash}p{0.55\linewidth}@{}}
\toprule
\textbf{Report} & \textbf{Consequence observed when omitted} \\
\midrule
The protocol: budget, output cap, transcript handling, handling of model turns, output format & One system's difference moved from $+0.039$ to $+0.144$ across protocols on the same 544 pairs, and from at most $+0.137$ to $+0.220$ when only the first action of each turn was executed; another's moved from $-0.151$ to $+0.092$ when only the transcript handling changed (Section~\ref{appx:threats}) \\
Finding-level outcomes in addition to verdicts & Three systems' responses are invisible at the verdict level because their alarms on patched code move to other functions \\
Access to the target code beside the paired difference & High access coexists with no detectable response for two systems \\
A single-prompt baseline with the same code & On slices, six of seven agents do not respond significantly more than a single prompt; without the baseline, their response would be credited to exploration \\
Full repositories in addition to extracted slices & One system's response rises from $+0.054$ to $+0.252$ \\
A memorization check: appeal rate, pairs without appeal, post-cutoff items & One system's slice response is not detectable on pairs without a history appeal, but the same system responds on vulnerabilities fixed after its training cutoff \\
Missing verdicts and their bounds & One system loses up to 39\% of its pairs to safety filtering, more often on the patched version; under worst-case imputation another system's response falls to $+0.028$ (Section~\ref{appx:variation}) \\
Repeated runs for endpoints without a temperature setting & One system's estimate ranges from $-0.007$ to $+0.117$ across three runs on the same 150 pairs \\
\bottomrule
\end{tabular}
\end{table*}

\runin{For benchmark designers.} Report the items of Table~\ref{tab:checklist}, which
lists the consequence that omitting each had in this study. Several items are paired-audit instances
of general guidelines for empirical LLM studies in software engineering, such as reporting session
traces and repeating runs of non-deterministic models~\citep{baltes2027guidelines}.
Where models may have seen the corpus, add a memorization check beyond appeal rates, which overstate recognition
(Section~\ref{sec:rq3}). Report target-file access and target-function exposure separately, because in our
instrumented comparison, file-level credit overstates target-function exposure.

\runin{For security engineers.}
Treat an alarm as a pointer to check: even the strongest system, Opus~5.5, alarms on 90.3\% of
vulnerable and 53.9\% of patched slices on the any-vulnerability task. Verify that the trajectory opened the code the
alarm cites: for three small locally run models under the short-budget protocol (Mistral-7B, Qwen-7B,
and Codestral-22B), the cited file was never opened for 14--27\% of alarms that name one. Because a system that relocates its alarm after a fix still reports a vulnerability, check both the verdict and
whether an alarm on patched code points at the changed function. In addition,
self-reported confidence is a poor gate: no confidence AUROC in our audit exceeds 0.59.

\runin{For agent developers.} Judge a retrieval change by whether it moves the paired
difference as well as by how much code enters context, and compare it against a single-prompt
baseline that sees the same code. Transcript handling belongs to the evaluated system, because
discarding the text that a model generates after its action turned one model's paired difference
from negative to positive on the same pairs.

\section{Threats to Validity}
\label{sec:threats}

For each threat, we state how the design addresses it and what remains (counts in Section~\ref{appx:threats}).

\subsection{Internal Validity}
\label{sec:threats:internal}

\runin{Prompt, harness, and turn handling.} The prompt wording and the way the harness
handles a model's turn can change the measured response. To address this threat, both versions of a
pair receive the same prompt. A bias that affects both equally then cancels in the paired difference.
In addition, a mini-SWE-agent~\citep{yang2024sweagent} replication of Qwen-7B with a different prompt and tools
still shows no detectable response (Section~\ref{sec:rq2:exposure}). We report extended-protocol estimates
wherever that protocol ran, because an intermediate harness that returned text written after an action reversed the sign of DeepSeek-V3.2's paired difference relative to the extended protocol on the same pairs (Section~\ref{appx:threats}). However, executing only
the first action of each turn raises Opus~4.8's target-function estimate (Section~\ref{appx:variation}). As a result, its default estimates may understate its response, and GPT-6~Sol, which we audited this way, is less comparable with the
other systems (Section~\ref{sec:design:extended}).

\runin{Decoding and safety filtering.} The Claude models reject a temperature
setting, and the endpoint's safety filter emptied steps in many Opus~5.5 sessions, more often on the patched version in the any-vulnerability task. As a result, Opus~5.5's usable pairs are not a random subset. To address these threats, we repeated
the Claude runs, ran the two sessions of each pair back to back, bounded the missing verdicts in the worst case (Section~\ref{sec:rq1:variation}),
and recomputed Opus~5.5's response without any filtered pair, which leaves it positive. However,
filtering still depends on the endpoint and the model snapshot, and another deployment may filter differently. Similarly, the short-budget hosted runs (August--September 2026) and the extended-protocol runs (December 2026) were made months apart, and a snapshot update between them could contribute to the protocol difference.

\runin{Access manipulations and the LLM judge.} Each access intervention changes several
conditions at once, and the citation check relies on an LLM judge whose labels agree poorly across
vendors (Section~\ref{appx:search}). To address these threats, we fix subjects and decoding
across conditions and use the judge labels only as a sensitivity check. However, the
interventions leave open whether verdicts causally use the retrieved evidence.

\subsection{External Validity}
\label{sec:threats:external}

\runin{Languages, defects, and repositories.} Our C/C++ subjects are public CVEs
weighted toward memory-safety defects~\citep{yildiz2025jitvul,hu2025sok}, function slices are
smaller than real repositories, and the fixed short-budget subset differs from the main corpus in its mix of CWEs
and projects. To address this threat, we added Java pairs from Vul4J~\citep{bui2022vul4j},
audited full upstream repositories, and based the short-budget RQ1 tests on all 544 pairs for six systems, with a random and
a disjoint cohort as checks (Section~\ref{appx:cohort}). The main results hold in these settings, except that DeepSeek-V3.2 shows
no detectable response on Java (Sections~\ref{sec:rq1:fullrepo} and~\ref{sec:rq1:generalization}). However, we have not
tested other languages, less localized defects such as authorization logic, or the access
interventions in full repositories.

\runin{Training-data contamination.} Models may have seen the audited CVEs during
pre-training, and history appeals capture only stated recognition. To address this
threat, we audited vulnerabilities fixed after the newest audited model's stated training-data
cutoff, where the responding systems still respond. However, a hosted snapshot may be updated after
its stated cutoff, and a model may know the projects' earlier code. Thus, the post-cutoff corpus makes recall of the fix unlikely but leaves prior knowledge of the project possible.

\runin{Execution and model coverage.} The audited agents read and search code but
cannot compile, run, or test it, as in source-code security review and in recent LLM
detectors~\citep{peng2026threeheads,zhu2026vulinstruct,du2024vulrag}. Running the code adds evidence that reading cannot
provide. Our execution probe (Section~\ref{sec:rq2:boundary}) is too small to estimate its effect, and our results leave open whether execution-capable agents respond to the fix.
In addition, we audited no Google model and ran GPT-6~Sol without reasoning, and hosted snapshots may be retired. Therefore, the replication package keeps
the session records of the extended-protocol runs and of the short-budget runs on the main corpus and
the 150-pair subset.

\subsection{Construct and Conclusion Validity}
\label{sec:threats:construct}

\runin{Measured constructs and labels.} The paired difference and the access measures
describe system-level behavior and the opportunity to use the code, and neither shows how an
individual verdict uses it. In addition, the official fix may leave other
vulnerabilities, or part of the defect, in $P^+$. To address this threat, the target-function task
removes other functions from scope, and the finding-level outcomes separate alarms in the patched
function from alarms elsewhere, which hold less than half of any system's located $P^+$ alarms
(Section~\ref{sec:rq1:extended}). An incomplete fix biases the paired difference toward zero, which works against the responses we report and favors the null results. Target labels can also be imperfect, because bug-fixing commits also change code that does not fix the bug~\citep{herbold2022tangling}: some heuristic post-cutoff and Java targets, and the recorded function in a few pairs of the 150-pair subset, are left unchanged by the fix (Section~\ref{appx:threats}). Excluding these post-cutoff and Java targets leaves every positive result in place and makes a stated null significant (Section~\ref{sec:rq1:generalization}). Because we did not validate the findings manually, whether an
alarm elsewhere points to a real vulnerability remains unknown.

\runin{Fix cues and slice contents.} A fix can carry visible cues, such as a comment or
string literal that it adds or edits, and a slice can show a change other than the fix or hold
placeholders for bodies that JitVul lacks (Section~\ref{sec:design:corpus}). Without the pairs
concerned, no positive claim reverses, although several responses lose corrected significance, and
pairs with and without fix cues do not respond detectably differently (Section~\ref{appx:sensitivity}). However, the slice change could be checked
against the upstream fix only for pairs with full repositories, and the paired difference cannot
separate a response to the defect from one to the visible form of its fix.

\runin{Sampling, multiplicity, and missing verdicts.} \label{sec:threats:conclusion}
Single runs, subsets, and many comparisons can produce spurious effects. To address this threat, we apply Bonferroni correction, base the RQ1 tests on all 544 pairs wherever a system ran on them, and bound the missing verdicts in the worst
case (Section~\ref{sec:rq1:variation}). The correction also makes a null result more
likely, and we read each null as a non-detection (Section~\ref{sec:design:stats}). However, Opus~4.8's estimates vary across runs by about as
much as between some settings, and DeepSeek-V3.2's target-function responses on slices and in full repositories lose their positive intervals under worst-case imputation. These are the least robust estimates we report.

\section{Conclusion}
\label{sec:conclusion}
In this paper, we presented \framework{}, which combines official upstream-patch pairs, repository trajectories,
controlled evidence-access interventions, and finding-level outcomes to separate access to the target code from the
response to the fix in read-only vulnerability detection agents. No system responds detectably under the short-budget
protocol. Under the extended protocol, responses range from strong for Opus~5.5 to no detectable response for two
open-weight models on the 544 slices, and three systems change where they place alarms. Full repositories raise
Opus~4.8's response, and the responding systems also respond on post-cutoff C/C++ vulnerabilities and, except
DeepSeek-V3.2, detectably on Java.

These results do not support, in its general form, the hypothesis that repository exploration grounds verdicts in the
recorded defect: opening the target file does not determine whether a verdict responds (an access--response gap), and
the short-budget access interventions change the response detectably in a single case. Opus~4.8 fits the hypothesis in
part, because its response is concentrated in pairs whose patched session read the changed lines. Its slice response is
not detectable without a history appeal, but it responds without such appeals in full repositories. Finally, verbalized
confidence carries a weak signal beyond the verdict. Because the same model can show no detectable response or a clear
one depending on the protocol, the scoring level, and the code context, studies that evaluate read-only vulnerability
detection agents should report the items of Table~\ref{tab:checklist}.

In future work, we will audit execution-capable agents on vulnerable/patched pairs whose two versions
both build and run, and we will compare the same agent with and without execution on the same pairs.
Tests that fail before the fix and pass after it, together with sanitizer tests, would show whether
running the code changes the paired difference.
Running post-cutoff vulnerabilities as function slices would test whether recognition stands in for
missing repository context. 

\section*{Statements and Declarations}

\runin{Funding.} The authors did not receive support from any organization for the submitted work.

\runin{Competing interests.} The authors have no competing interests to declare that are relevant to
the content of this article.

\runin{Ethics approval and consent to participate.} Not applicable. The study involves no human
participants or animals and uses only publicly disclosed vulnerabilities with published upstream
fixes.

\runin{Consent for publication.} Not applicable.

\runin{Data availability.} 
The replication package at \url{https://figshare.com/articles/software/TrustLens/35498296} contains corpus indices and
filters, the selection lists of the post-cutoff and Java corpora, prompts, the agent harnesses for both
protocols and the ablation, the static-analyzer configuration, and per-session records: verdicts,
confidence, reported finding locations, tool actions with the paths they read, stop reasons, and a
precomputed history-appeal flag. Its scripts regenerate the extended-protocol, full-repository,
ablation, generalization, repeated-run, missing-verdict, baseline, recognition, and confidence tables, the verdict-only control, the agent-minus-single-prompt intervals, the protocol-shift test, and the forest plot from these records without querying any model or using a graphics processor.
JitVul~\citep{yildiz2025jitvul} carries no redistribution license, so the package omits its source code and the model transcripts that quote it; the preparation scripts rebuild the
upstream repositories from their public origins, and the harnesses regenerate transcripts of the same
form. Because the hosted models decode stochastically and their snapshots may be retired, regenerated
transcripts will not match ours exactly. Vul4C~\citep{hu2025sok} is released under GPL-3.0-or-later and Vul4J~\citep{bui2022vul4j} under CC~BY~4.0, and the package includes no Vul4C programs. The
package contains no proof-of-concept exploits, and it names each model by its vendor identifier.

\runin{Code availability.} The agent harnesses, data preparation scripts, and analysis scripts are
part of the replication package described under Data availability.

\runin{Author contributions.} Following the CRediT taxonomy: Supervision and project administration:
Nasir U. Eisty and Xueping Li; Investigation, software, formal analysis, and writing -- original draft:
Gaoyuan Du; Writing -- review and editing: Gaoyuan Du, Nasir U. Eisty, and Siwei Cui. All authors read and approved the final
manuscript.

\bibliographystyle{IEEEtranN}
\bibliography{refs}

\clearpage
\raggedbottom
\setcounter{section}{0}\setcounter{table}{0}\setcounter{figure}{0}
\renewcommand{\thesection}{S\arabic{section}}
\renewcommand{\thetable}{S\arabic{table}}
\renewcommand{\thefigure}{S\arabic{figure}}
\renewcommand{\theHsection}{S\arabic{section}}
\renewcommand{\theHtable}{S\arabic{table}}
\renewcommand{\theHfigure}{S\arabic{figure}}
\begin{center}
{\large\bfseries Supplementary Material\par}
\smallskip
Secondary Analyses and Additional Tables\par
\end{center}
This supplementary material reports the secondary and sensitivity analyses that the main text
summarizes and the additional tables that it cites. Section, table, and figure numbers without the
prefix~S refer to the main text.

\section{Analysis Plan}\label{appx:plan}

Table~\ref{tab:analysisplan} links each construct to its metric, unit of analysis, and inference (Section~\ref{sec:design:stats}).

\begin{table*}[t]
\caption{Analysis plan linking each construct to its metric, unit, and inference. Bonferroni correction divides
$\alpha=0.05$ by the number of comparisons in a family; Wilson intervals are score intervals for a
binomial proportion.}
\label{tab:analysisplan}
\centering
\footnotesize
\setlength{\tabcolsep}{5pt}
\renewcommand{\arraystretch}{1.08}
\begin{tabular}{@{}
>{\raggedright\arraybackslash}p{0.17\linewidth}
>{\raggedright\arraybackslash}p{0.30\linewidth}
>{\raggedright\arraybackslash}p{0.14\linewidth}
>{\raggedright\arraybackslash}p{0.27\linewidth}@{}}
\toprule
\textbf{Construct} & \textbf{Metric} & \textbf{Unit} & \textbf{Inference} \\
\midrule
Defect response
& paired alarm-rate difference
& pair
& bootstrap CI; exact McNemar; Bonferroni \\
Target exposure
& file/function exposure
& $P^-$ alarm
& Wilson CI \\
Access intervention
& $\Delta$ paired difference, access, calls
& paired subject
& paired permutation; bootstrap CI \\
Finding-level response
& in-patched-function and elsewhere differences; target-function verdict
& pair
& bootstrap CI; exact McNemar; Bonferroni \\
Repository content
& $\Delta$ target-function difference, slice vs.\ full
& paired subject
& paired permutation; bootstrap CI \\
Protocol settings
& paired difference with one setting restored
& pair
& bootstrap CI; exact McNemar; Bonferroni \\
Generalization
& target-function difference on post-cutoff and Java pairs
& pair
& bootstrap CI; exact McNemar; Bonferroni \\
Run-to-run variation
& spread of paired difference; verdict agreement
& run; session
& range over three runs \\
Missing verdicts
& paired difference under worst-case imputation
& pair
& bootstrap CI \\
Confidence signal & AUROC/ECE vs.\ correctness & per-version verdict & bootstrap CI; pair/CVE-clustered sensitivity \\
Recognition
& appeal rate; difference without appeals; anonymized difference
& session, pair
& bootstrap CI; exact McNemar \\

\bottomrule
\end{tabular}
\end{table*}

\section{Paired Difference by Pair Property}\label{appx:strata}

Table~\ref{tab:strata} splits the target-function response of the seven extended-protocol systems by four pair properties fixed before any run (Section~\ref{sec:rq1:extended}). One of the 28 contrasts between strata survives correction: Opus~5.5
responds more on target functions of at most median length than on longer ones. Memory-safety
weaknesses draw a nominally larger response for every system, and the difference is significant before
correction for Opus~5.5, GPT-6~Sol, and GLM-5.

\begin{table}[t]
\caption{Paired difference on the target-function task (544 JitVul slices, extended protocol) by pair
property, split at the median. Memory-safety weaknesses are out-of-bounds, integer-overflow, and
pointer-lifetime CWEs. $^{*}$ marks an exact McNemar $p\leq0.05/k$ for $k$ systems.}
\label{tab:strata}
\centering
\scriptsize
\setlength{\tabcolsep}{3pt}
\fitwidth{\begin{tabular}{@{}lrrrrrrr@{}}
\toprule
\textbf{Stratum} & \stackhead{\textbf{Opus}\\\textbf{5.5}} & \stackhead{\textbf{Opus}\\\textbf{4.8}} & \stackhead{\textbf{GPT-6}\\\textbf{Sol}} & \textbf{GLM-5} & \stackhead{\textbf{DeepSeek-}\\\textbf{V3.2}} & \stackhead{\textbf{Qwen3-}\\\textbf{Coder}} & \stackhead{\textbf{Devstral-}\\\textbf{2}} \\
\midrule
\multicolumn{8}{@{}l}{\textit{CWE family}} \\
\quad memory safety & $+0.53$$^{*}$ & $+0.16$$^{*}$ & $+0.13$$^{*}$ & $+0.14$$^{*}$ & $+0.11$$^{*}$ & $+0.09$$^{*}$ & $+0.04$ \\
\quad other & $+0.41$$^{*}$ & $+0.05$ & $+0.03$ & $+0.02$ & $+0.07$ & $+0.01$ & $-0.01$ \\
\addlinespace
\multicolumn{8}{@{}l}{\textit{Target-function length}} \\
\quad $\leq$86 lines & $+0.59$$^{*}$ & $+0.07$ & $+0.12$$^{*}$ & $+0.12$$^{*}$ & $+0.09$ & $+0.07$ & $-0.02$ \\
\quad $>$86 lines & $+0.35$$^{*}$ & $+0.17$$^{*}$ & $+0.07$$^{*}$ & $+0.07$ & $+0.11$$^{*}$ & $+0.06$ & $+0.06$ \\
\addlinespace
\multicolumn{8}{@{}l}{\textit{Slice size}} \\
\quad $\leq$11 functions & $+0.49$$^{*}$ & $+0.15$$^{*}$ & $+0.09$$^{*}$ & $+0.12$$^{*}$ & $+0.09$$^{*}$ & $+0.09$ & $+0.03$ \\
\quad $>$11 functions & $+0.48$$^{*}$ & $+0.09$ & $+0.10$$^{*}$ & $+0.07$ & $+0.11$$^{*}$ & $+0.04$ & $+0.01$ \\
\addlinespace
\multicolumn{8}{@{}l}{\textit{Patch size}} \\
\quad $\leq$14 changed lines & $+0.44$$^{*}$ & $+0.10$ & $+0.08$$^{*}$ & $+0.07$ & $+0.09$$^{*}$ & $+0.09$ & $-0.00$ \\
\quad $>$14 changed lines & $+0.54$$^{*}$ & $+0.15$$^{*}$ & $+0.11$$^{*}$ & $+0.13$$^{*}$ & $+0.11$$^{*}$ & $+0.03$ & $+0.05$ \\
\bottomrule
\end{tabular}}
\end{table}

\section{Short-Budget Cohort and Decoding Checks}\label{appx:cohort}

Table~\ref{tab:armeffect} gives the short-budget results on the 150-pair subset for all ten systems.

\begin{table}[t]
\caption{Paired difference under the short-budget protocol on the 150-pair subset, any-vulnerability task, for all
ten systems. The $P^-$ alarm rate is over the 150 attempted pairs (a missing verdict counts as no alarm), and
target-file access is among $P^-$ alarms (V2-Lite has no retained trajectories). The other columns are as in
Table~\ref{tab:fullcorpusmain}.}
\label{tab:armeffect}
\centering
\scriptsize
\setlength{\tabcolsep}{3pt}
\fitwidth{\begin{tabular}{@{}lccrccc@{}}
\toprule
\textbf{Model} & \stackhead{\textbf{alarm}\\\textbf{rate $P^-$}} & \stackhead{\textbf{paired}\\$n$} & \stackhead{\textbf{paired}\\\textbf{diff.}} & \textbf{95\% CI} & \textbf{$p$; $(b,c)$} & \stackhead{\textbf{file}\\\textbf{access}} \\
\midrule
Mistral-7B             & 0.17 & 150 & $-0.013$ & $[-0.060,+0.033]$ & 0.77 (5,7)  & 0.000 \\
DeepSeek-6.7B          & 0.27 & 91  & $+0.055$ & $[-0.011,+0.132]$ & 0.23 (8,3)  & 0.000 \\
Qwen-7B                & 0.30 & 150 & $+0.000$ & $[-0.073,+0.073]$ & 1.00 (16,16)& 0.267 \\
Codestral-22B          & 0.42 & 144 & $+0.000$ & $[-0.076,+0.076]$ & 1.00 (15,15)& 0.222 \\
Qwen-32B               & 0.15 & 148 & $+0.061$ & $[+0.007,+0.115]$ & 0.049 (13,4)& 0.545 \\
V2-Lite                & 0.79 & 142 & $+0.092$ & $[+0.028,+0.155]$ & 0.011 (18,5)& N/A \\
Qwen3.6                & 0.39 & 135 & $-0.007$ & $[-0.081,+0.074]$ & 1.00 (14,15)& 0.530 \\
\midrule
DeepSeek-V3.2            & 0.70 & 149 & $+0.081$ & $[-0.020,+0.181]$ & 0.15 (35,23)& 0.457 \\
Opus~4.8                   & 0.92 & 149 & $+0.040$ & $[-0.020,+0.101]$ & 0.26 (13,7) & 0.928 \\
GLM-5                  & 0.53 & 150 & $+0.040$ & $[-0.047,+0.127]$ & 0.45 (25,19)& 1.000 \\
\bottomrule
\end{tabular}}
\end{table}

These checks support the short-budget result (Section~\ref{sec:rq1:short}).

Of the four locally run models audited on both the subset and the main corpus, three clear a larger share of their
$P^-$ alarms on $P^+$ on the subset than on the main corpus.

\runin{Cohort composition.}
We draw the fixed-seed random cohort of 150 pairs uniformly without replacement from all usable pairs
(selection seed 0), and 41 of them overlap the subset. We rerun the seven locally run open-weight models
and GLM-5 with the same settings and shuffle the run order independently with seed 1. For Opus~4.8 and
DeepSeek-V3.2, we take the cohort's records from their main-corpus runs. In addition, a stricter check
draws 150 pairs, disjoint from the 150-pair subset, from the remaining 394 usable pairs with the same
selection seed and reruns Mistral-7B under the baseline setting, with a 24-call budget, and with the target function's code in the opening prompt.

On the fixed-seed random cohort, paired differences across all ten systems range from $-0.033$ to
$+0.051$ (Table~\ref{tab:randomcohortmain}). Every 95\% interval includes zero, and every exact
McNemar test has $p\geq0.21$. The two nominal effects on the 150-pair subset do not reproduce.
Qwen-32B moves from $+0.061$ to $+0.000$, and V2-Lite moves from $+0.092$ to $-0.023$. Qwen3.6 has
the largest upward shift, from $-0.007$ to $+0.051$, but its interval remains wide. Between the
150-pair subset and the fixed-seed random cohort, a short-budget point estimate moves by up to $0.115$.

\begin{table*}[t]
\caption{Paired difference on the fixed-seed random cohort under the short-budget protocol. Paired $n$
counts cases with parsed verdicts on both versions. Intervals use 20,000 paired bootstrap resamples. }
\label{tab:randomcohortmain}
\centering
\footnotesize
\setlength{\tabcolsep}{5pt}
\begin{tabular}{@{}lrrr@{\hspace{5pt}}lrrr@{}}
\toprule
System & $n$ & diff. & 95\% CI & System & $n$ & diff. & 95\% CI \\
\midrule
Qwen-7B       & 150 & $-0.033$ & $[-0.087,+0.020]$ &
Codestral-22B & 142 & $+0.021$ & $[-0.056,+0.099]$ \\
Qwen-32B      & 149 & $+0.000$ & $[-0.054,+0.054]$ &
Qwen3.6       & 136 & $+0.051$ & $[-0.029,+0.132]$ \\
DeepSeek-6.7B & 110 & $+0.018$ & $[-0.027,+0.073]$ &
Opus~4.8          & 146 & $+0.048$ & $[-0.014,+0.110]$ \\
V2-Lite       & 133 & $-0.023$ & $[-0.090,+0.045]$ &
DeepSeek-V3.2   & 150 & $+0.027$ & $[-0.073,+0.120]$ \\
Mistral-7B    & 150 & $+0.007$ & $[-0.053,+0.067]$ &
GLM-5         & 139 & $-0.007$ & $[-0.108,+0.094]$ \\
\bottomrule
\end{tabular}
\end{table*}

The separate disjoint-cohort check gives the same qualitative result for Mistral-7B. Its paired
differences remain close to zero under the baseline condition at $-0.027$ ($n=148$,
$[-0.081,+0.027]$, $p=0.48$), the 24-call condition at $-0.034$ ($n=145$,
$[-0.097,+0.028]$, $p=0.38$), and the opening-prompt condition at $-0.007$ ($n=148$,
$[-0.115,+0.101]$, $p=1.00$). The baseline estimate is $-0.013$ on the 150-pair subset and $+0.022$
on the main corpus. Point estimates vary across cohorts, but neither the all-system random cohort nor
the disjoint Mistral cohort produces a stable positive response to the recorded fix.

\runin{Sampled decoding.}
At temperature $0.7$, three-seed runs raise the fraction of alarms cleared on $P^+$ for four of five locally run models. For the
three models with retained per-pair records, the mean paired differences remain near zero at
$-0.004$ for Mistral-7B, $-0.024$ for DeepSeek-6.7B, and $+0.038$ for Codestral-22B. Individual
decodes are less stable. Mistral-7B ranges from $-0.180$ to $+0.227$. Therefore, we treat the
three-seed means as a sensitivity check, not an estimate of general run-to-run variance; Section~\ref{sec:rq1:variation} measures run-to-run variation for the two
Claude models directly.

\section{Protocol Ablation}\label{appx:ablation}

This section details the ablation summarized in Section~\ref{sec:rq1:ablation}.

\runin{Design.} The two protocols differ in four settings: the tool-call budget (8 vs.\ 30),
the output cap (900 vs.\ 6000 characters), the prompt and final action (one verdict with a citation
vs.\ a list of structured findings), and the tool interface (whole-file reads and repository-wide search
vs.\ paged reads and path-scoped search). Starting from the extended protocol, Table~\ref{tab:ablation}
restores one setting at a time and then all four, for Opus~4.8 and DeepSeek-V3.2, the two hosted
systems with main-corpus short-budget runs, on the 150-pair subset and the any-vulnerability task.
Every condition runs in the extended protocol's multi-turn harness. On the main corpus, Opus~4.8's
any-vulnerability difference is $+0.039$ under the short-budget protocol and $+0.144$ under the
extended protocol, and DeepSeek-V3.2's is $+0.013$ and $+0.026$.

\begin{table}[t]
\caption{Protocol ablation on the 150-pair subset, any-vulnerability task. Each indented row
restores the named short-budget setting within the extended protocol; \emph{all four} restores every
setting and differs from the original short-budget runs only in transcript handling, which includes the per-turn output cap (2000 rather than 256 tokens). $n$ counts pairs
with a verdict on both versions; intervals are 95\% paired bootstrap intervals. }
\label{tab:ablation}
\centering
\scriptsize
\setlength{\tabcolsep}{3pt}
\fitwidth{\begin{tabular}{@{}lrlrl@{}}
\toprule
& \multicolumn{2}{c}{\textbf{Opus~4.8}} & \multicolumn{2}{c}{\textbf{DeepSeek-V3.2}} \\
\cmidrule(lr){2-3}\cmidrule(l){4-5}
\textbf{Condition} & $n$ & \textbf{Paired difference} & $n$ & \textbf{Paired difference} \\
\midrule
Extended protocol & 145 & $+0.117$ [+0.02, +0.21] & 138 & $+0.043$ [-0.02, +0.11] \\
\quad 8 tool calls & 145 & $+0.041$ [-0.03, +0.12] & 54 & $+0.167$ [+0.02, +0.31] \\
\quad 900-character tool outputs & 144 & $+0.000$ [-0.10, +0.10] & 142 & $+0.028$ [-0.06, +0.11] \\
\quad original prompt and final action & 148 & $+0.068$ [-0.01, +0.15] & 147 & $-0.014$ [-0.07, +0.05] \\
\quad original tools & 142 & $+0.000$ [-0.09, +0.09] & 136 & $+0.000$ [-0.09, +0.08] \\
\quad all four short-budget settings & 148 & $+0.000$ [-0.07, +0.07] & 57 & $+0.018$ [-0.12, +0.16] \\
\midrule
Original short-budget runs & 149 & $+0.040$ [-0.02, +0.10] & 149 & $+0.081$ [-0.02, +0.18] \\
\bottomrule
\end{tabular}}

\end{table}

On all 544 pairs, Opus~4.8's intervals under the two protocols do not overlap ($[+0.004,+0.077]$ and $[+0.098,+0.192]$), and on the 512 pairs usable in both runs the shift is $+0.100$ (paired permutation $p=0.001$). However, each estimate comes from one stochastic run. For Opus~4.8, the extended protocol gives $+0.117$ on these pairs. Restoring any single setting lowers
the estimate, to between $+0.000$ and $+0.068$, and restoring all four gives $+0.000$, close to the
original short-budget runs ($+0.040$). Once all four settings are restored, the new harness
reproduces the short-budget null. Therefore, that null does not require the original harness's handling of the
transcript (Section~\ref{sec:threats:internal}). The ablation cannot, however, attribute the protocol
difference to any one setting. No interval in the table survives correction, and the extended estimate
on the same pairs ranges from $-0.007$ to $+0.117$ across three runs
(Section~\ref{sec:rq1:variation}), a spread as large as the differences between conditions. For
DeepSeek-V3.2, the extended-protocol estimate on these pairs is itself small ($+0.043$), leaving no
difference to attribute. In the two conditions with the 8-call budget (8 tool calls and all four
settings), 126 and 128 of its 300 sessions exhaust the budget without a verdict, which leaves 54 and
57 usable pairs.

\section{Run-to-Run Variation and Missing Verdicts}\label{appx:variation}

This section details the analysis summarized in Section~\ref{sec:rq1:variation}.

Because the two Claude models reject the temperature parameter, each of their runs is a single
stochastic decode. Two further runs of both models on the 150-pair subset measure how much their estimates
move (Table~\ref{tab:repeats}). Opus~5.5's estimates stay within 0.11 of each other (any-vulnerability
task $+0.217$ to $+0.326$; target-function task $+0.383$ to $+0.422$), and 86--94\% of its sessions
return the same verdict in all three runs. Opus~4.8's target-function estimate is stable ($+0.096$ to
$+0.137$), but its any-vulnerability estimate ranges from $-0.007$ to $+0.117$, and 48--57\% of its
sessions repeat their verdict. Its aggregate target-function response is reproducible even though many
of its individual verdicts are not. Turn handling moves it more than repeated decoding does: when we execute only the first action of each
turn, the same 150 pairs give $+0.220$ ($[+0.12,+0.32]$),
outside the range of its three default runs (Section~\ref{sec:design:extended}). The bootstrap intervals in this section describe the sampling of
pairs only. For Opus~4.8 on the any-vulnerability task, the run-to-run spread on 150 pairs is about as
large as such an interval.

\begin{table}[t]
\caption{Run-to-run variation of the two Claude models on the 150-pair subset under the extended
protocol. Run~1 is the corresponding subset of the 544-slice run. Each entry is a paired difference;
\emph{agreement} is the share of sessions, over pairs and versions with a verdict in all three runs, that
return the same verdict in every run; \emph{SD} is the standard deviation over the three runs.}
\label{tab:repeats}
\centering
\scriptsize
\setlength{\tabcolsep}{3pt}
\fitwidth{\begin{tabular}{@{}llrrrrr@{}}
\toprule
\textbf{System} & \textbf{Task} & \textbf{Run 1} & \textbf{Run 2} & \textbf{Run 3} & \textbf{Mean (SD)} & \textbf{Agreement} \\
\midrule
Opus~5.5 & any & $+0.264$ & $+0.217$ & $+0.326$ & $+0.269$ (0.055) & 0.86 \\
Opus~5.5 & func & $+0.383$ & $+0.422$ & $+0.392$ & $+0.399$ (0.021) & 0.94 \\
Opus~4.8 & any & $+0.117$ & $+0.082$ & $-0.007$ & $+0.064$ (0.064) & 0.57 \\
Opus~4.8 & func & $+0.096$ & $+0.137$ & $+0.128$ & $+0.120$ (0.022) & 0.48 \\
\bottomrule
\end{tabular}}

\end{table}

Pairs without a verdict on both versions are excluded from every estimate. Imputing every missing verdict
against a response, with no alarm on $P^-$ and an alarm on $P^+$, gives a lower bound for each system.
Opus~5.5 keeps $+0.064$ ($[+0.015,+0.116]$) on the any-vulnerability task and $+0.276$
($[+0.222,+0.331]$) on the target-function task, although it lacks verdicts on 214 and 121 of the 544
pairs. Opus~4.8 keeps $+0.121$ and $+0.108$, and GLM-5 keeps $+0.070$ ($[+0.029,+0.110]$) on the
target-function task. DeepSeek-V3.2's target-function bound falls to $+0.028$ ($[-0.017,+0.068]$). As a result,
its response on that task depends on how its 75 incomplete pairs would have resolved. In every
full-repository, post-cutoff, and Java setting in which they were run, Opus~5.5, Opus~4.8, GPT-6~Sol, and
GLM-5 keep worst-case intervals above zero. In contrast, DeepSeek-V3.2's full-repository bound falls to $+0.073$ ($[-0.013,+0.160]$); its post-cutoff
bound stays above zero ($+0.120$, $[+0.027,+0.213]$). Because GPT-6~Sol returned a verdict in every
session, its bounds equal its estimates. The
bounds for every system and setting are in the replication package.

\section{Non-Agentic and Static Baselines}\label{appx:baselines}

This section details the baselines summarized in Section~\ref{sec:rq1:baselines}.

\runin{Static-analyzer configuration.} Both static analyzers run on all 544 pairs,
\textsf{\mbox{cppcheck}}~2.23 with warning and portability checks enabled and \textsf{flawfinder} at minimum
risk levels 1 and 3. Function bodies are
wrapped in a dummy signature so that they parse, and an alarm in the target file counts as localized.
Running build-based analyzers on built full repositories instead would compare tools and agents on
different inputs (Section~\ref{sec:design:extended}).

For the six locally run systems with single-prompt runs (all but Qwen3.6), no paired difference survives correction, whether
the system explores the repository as an agent or answers a single prompt (Table~\ref{tab:baselines}). With the whole-slice prompt, paired
differences range from $-0.044$ to $+0.125$. With the target-only prompt, they range from $-0.102$
to $+0.048$. Thus, placing the target function directly in front of these models does not produce a
response either. The static analyzers respond weakly but in one direction: \textsf{cppcheck} clears
17 alarms and adds 2 across the 544 pairs ($+0.028$, $p=0.0007$), and \textsf{flawfinder} barely changes.

\begin{table*}[t]
\caption{Baselines. Top: paired differences on the 150-pair subset for the short-budget ReAct agent
(reproducing Table~\ref{tab:armeffect}) and two single-shot prompts. The whole-slice prompt
concatenates all functions (truncated at 4096 tokens). Bottom: static analyzers on all 544 pairs, with
an alarm in any file or in the target file; $(b,c)$ are beneficial and reverse switches. $^{*}$ marks an exact McNemar $p\leq0.05/6$ (top) or $p\leq0.05/3$ (bottom). Intervals are 95\% paired bootstrap intervals (20{,}000 resamples).}
\label{tab:baselines}
\centering
\footnotesize
\setlength{\tabcolsep}{5pt}
\begin{tabular}{@{}llll@{}}
\toprule
\textbf{System} & \textbf{ReAct agent} & \stackhead{\textbf{Single-shot,}\\\textbf{whole slice}} & \stackhead{\textbf{Single-shot,}\\\textbf{target function}} \\
\midrule
Qwen-7B & $+0.000$ [-0.07, +0.07] & $+0.047$ [-0.02, +0.11] & $-0.020$ [-0.07, +0.03] \\
Mistral-7B & $-0.013$ [-0.06, +0.03] & $+0.014$ [-0.03, +0.06] & $-0.102$ [-0.18, -0.03] \\
Codestral-22B & $+0.000$ [-0.08, +0.08] & $-0.044$ [-0.10, +0.01] & $-0.061$ [-0.12, -0.01] \\
Qwen-32B & $+0.061$ [+0.01, +0.11] & $+0.125$ [+0.00, +0.25] & $+0.048$ [-0.01, +0.10] \\
V2-Lite & $+0.092$ [+0.03, +0.15] & $+0.007$ [-0.03, +0.05] & $+0.040$ [-0.01, +0.09] \\
DeepSeek-6.7B & $+0.055$ [-0.01, +0.13] & $+0.015$ [-0.07, +0.10] & $+0.020$ [-0.02, +0.06] \\
\midrule
\stackheadl{\textbf{Static analyzer}\\\textbf{(544 pairs)}} & \textbf{Alarm in any file} & \textbf{Alarm in target file} & \textbf{($b,c$), any file} \\
\midrule
cppcheck & $+0.028$$^{*}$ [+0.01, +0.04] & $+0.017$$^{*}$ [+0.01, +0.03] & ($b,c$)=(17,2) \\
flawfinder (level $\geq$1) & $+0.004$ [-0.00, +0.01] & $-0.006$ [-0.02, +0.01] & ($b,c$)=(3,1) \\
flawfinder (level $\geq$3) & $+0.007$ [-0.00, +0.02] & $+0.009$ [+0.00, +0.02] & ($b,c$)=(6,2) \\
\bottomrule
\end{tabular}
\end{table*}

\section{Token Cost of Exploration}\label{appx:cost}

Table~\ref{tab:cost} compares the tokens processed by an extended-protocol agent session and by the corresponding single prompt of Table~\ref{tab:singleshot} (Section~\ref{sec:rq2:singleshot}).

\begin{table}[t]
\caption{Median tokens processed per session (input, cached input, and output) on the 544 JitVul slices,
for the extended-protocol agent and for the corresponding single prompt (whole slice or target function), and their ratio.}
\label{tab:cost}
\centering
\scriptsize
\setlength{\tabcolsep}{3pt}
\fitwidth{\begin{tabular}{@{}lrrrrrr@{}}
\toprule
& \multicolumn{3}{c}{\textbf{Any-vulnerability task}} & \multicolumn{3}{c}{\textbf{Target-function task}} \\
\cmidrule(lr){2-4}\cmidrule(l){5-7}
\textbf{System} & \textbf{Agent} & \textbf{Single prompt} & \textbf{Ratio} & \textbf{Agent} & \textbf{Single prompt} & \textbf{Ratio} \\
\midrule
Opus~5.5 & 26k & 7.0k & 4$\times$ & 9k & 2.1k & 4$\times$ \\
Opus~4.8 & 30k & 6.5k & 5$\times$ & 15k & 1.7k & 9$\times$ \\
GPT-6~Sol & 44k & 3.7k & 12$\times$ & 25k & 1.0k & 26$\times$ \\
GLM-5 & 67k & 3.8k & 18$\times$ & 60k & 1.0k & 60$\times$ \\
DeepSeek-V3.2 & 116k & 4.1k & 28$\times$ & 61k & 1.1k & 57$\times$ \\
Qwen3-Coder-30B & 44k & 3.8k & 12$\times$ & 24k & 1.0k & 23$\times$ \\
Devstral-2 & 91k & 4.1k & 22$\times$ & 76k & 1.1k & 69$\times$ \\
\bottomrule
\end{tabular}}

\end{table}

\section{Access Interventions and Controls}\label{appx:interventions}

\begin{figure*}[t]
\centering
\includegraphics[width=0.70\textwidth]{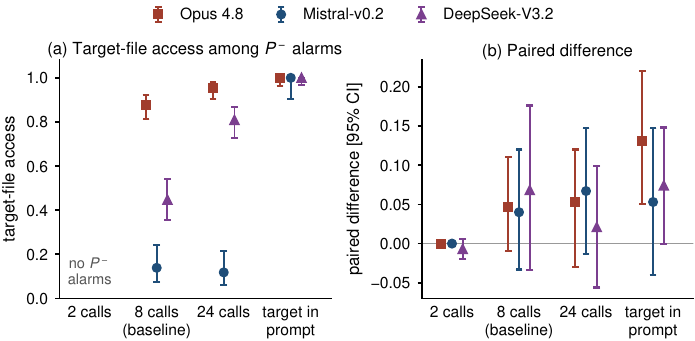}
\caption{Evidence access and paired difference under four short-budget conditions. Panel (a)
reports target-file access among $P^-$ alarms with Wilson 95\% intervals. Access is undefined under
the two-call budget, where the models raise zero $P^-$ alarms, and is 1 by construction with the target in the opening prompt. Panel (b) reports paired alarm-rate
differences with 95\% intervals. The 24-call budget raises access for Opus~4.8 and DeepSeek-V3.2 but not Mistral-v0.2. Under that budget, the paired difference changes little. Target code in the opening prompt produces the
clearest shift for Opus~4.8.}
\Description{Two grouped point plots with two-call, baseline, 24-call, and opening-prompt
conditions. The left panel shows target-file access among alarms on the vulnerable version; all two-call cells are
undefined because there are no such alarms. Opus~4.8 and DeepSeek-V3.2 access rises under the 24-call budget, but Mistral-v0.2 remains low. The right panel shows paired alarm-rate differences and
confidence intervals. Baseline and 24-call estimates remain close, and only the Opus~4.8 opening-prompt
interval excludes zero.}
\label{fig:dose}
\end{figure*}

Table~\ref{tab:interventions} lists the access intervention and control runs of
Section~\ref{sec:rq2:interventions} and the larger-repository runs of Section~\ref{sec:rq2:boundary}.
The two-call runs appear only in Figure~\ref{fig:dose}, and the runs that deliver the target code as
the tool output of steps 2, 3, 5, or 7 only in Section~\ref{sec:rq2:interventions}.

\begin{table*}[t]
\caption{Access interventions and controls under the short-budget protocol. Unless a row states
otherwise, runs use the 150-pair subset, greedy decoding where the endpoint accepts a temperature (each
Opus~4.8 run is a single stochastic decode), read-only tools, an 8-call budget, and a
900-character output cap. Access is target-file access among $P^-$ alarms in the same run as the
paired difference (Figure~\ref{fig:dose}). The paired difference is
$P(\mathrm{alarm}\mid P^-)-P(\mathrm{alarm}\mid P^+)$ with a 95\% bootstrap interval; --- marks a
quantity not computed for that run. Baseline rows come from the intervention runs and therefore
differ from Table~\ref{tab:armeffect}.  }
\label{tab:interventions}
\centering
\footnotesize
\setlength{\tabcolsep}{5pt}
\fitwidth{%
\begin{tabular}{@{}>{\raggedright\arraybackslash}p{0.40\linewidth}lll@{}}
\toprule
\textbf{Condition} & \textbf{System} & \textbf{Access} & \textbf{Paired difference [95\% CI]} \\
\midrule
Baseline (8 calls)           & Opus~4.8          & 0.88 & $+0.047$ [$-0.010$, $+0.110$] \\
24-call budget               & Opus~4.8          & 0.95 & $+0.053$ [$-0.030$, $+0.120$] \\
6000-character tool outputs  & Opus~4.8          & 0.92 & $+0.047$ ($p=0.27$) \\
Target in opening prompt     & Opus~4.8          & --- & $+0.131$ [$+0.050$, $+0.220$] \\
\quad rerun without API errors, 6000-character tool outputs ($n=147$) & Opus~4.8 & --- & $+0.184$ [$+0.10$, $+0.27$] \\
\addlinespace
Baseline (8 calls)           & DeepSeek-V3.2   & 0.45 & $+0.068$ [$-0.034$, $+0.176$] \\
24-call budget               & DeepSeek-V3.2   & 0.81 & $+0.021$ [$-0.056$, $+0.099$] \\
Target in opening prompt     & DeepSeek-V3.2   & --- & $+0.074$ [$+0.000$, $+0.148$] \\
\addlinespace
Baseline (8 calls)           & Mistral-v0.2  & 0.14 & $+0.040$ [$-0.033$, $+0.120$] \\
24-call budget               & Mistral-v0.2  & 0.12 & $+0.067$ [$-0.013$, $+0.147$] \\
Target in opening prompt     & Mistral-v0.2  & --- & $+0.053$ [$-0.040$, $+0.147$] \\
\midrule
Same target code in the opening prompt ($n=376$ of 394 subjects) & Opus~4.8 & --- & $+0.160$ [$+0.108$, $+0.211$] \\
Same target code as the step-3 tool output ($n=386$) & Opus~4.8 & --- & $+0.044$ [$+0.003$, $+0.085$] \\
Third-party harness (mini-SWE-agent)  & Qwen-7B       & 1.00 (35/35) & $-0.073$ \\
\midrule
Repositories $>$40 functions ($n=65$)  & DeepSeek-V3.2   & 0.10 & $+0.015$ [$-0.154$, $+0.185$] \\
\quad with target in opening prompt ($n=63$) & DeepSeek-V3.2 & --- & $-0.016$ \\
Repositories $>$40 functions ($n=62$)  & Opus~4.8          & 0.26 & $+0.065$ [$-0.048$, $+0.177$] \\
\quad with target in opening prompt ($n=59$) & Opus~4.8     & --- & $+0.068$ \\
\bottomrule
\end{tabular}}
\end{table*}

\section{Search, Citation, and Execution Diagnostics}\label{appx:search}

This section details the diagnostics summarized in Section~\ref{sec:rq2:boundary}.

\runin{Search and citation diagnostics.}
Several additional analyses are consistent with the access--response gap but are not required for
it. Of 1076 searches from Mistral-7B, Qwen-7B, Codestral-22B, and DeepSeek-6.7B, $1.2\%$ name the recorded target, and
the supplied call graph, which lists each function's callers and callees, is opened in $9$ of $600$
sessions. For these four models and Qwen3.6, $23.5\%$ of consecutive reads move to a function adjacent
in the call graph to the previously read one, at or below the share expected under three random-reading baselines. Across three models, 150 subjects cover 44
ground-truth CWE classes. However, each model emits 6--10 classes and repeats the same class on both
versions in 71--90\% of pairs. The static analyzer
\textsf{flawfinder} clears 3 of its 397 alarms on $P^+$ at minimum risk level 1 and 6 of its 146 at
level 3 (Table~\ref{tab:baselines}). For Mistral-7B, Qwen-7B, and Codestral-22B, the cited file was
never opened for 14--27\% of alarms that name one (a lexical citation check), and the judge panel
labels 46--49\% of cited evidence as absent from what was read. Because panel agreement is low
(Krippendorff's $\alpha$ 0.30--0.39), these labels serve only as sensitivity evidence.

\runin{Exploratory execution boundary.}
On a balanced set of 25 Vul4C subjects that build and reproduce a sanitizer failure, Opus~4.8 was offered
\texttt{build} and \texttt{run\_poc} in addition to the read-only tools. It invoked each on 8 subjects;
17 of 246 tool calls used execution. Because Vul4C does not provide a buildable patched version, no
paired response can be computed. This result shows that available execution evidence is often unused, not
that execution cannot improve the response to the fix.

\runin{Patched-version specificity.}
The official fix removes the recorded defect, but $P^+$ may contain other vulnerabilities, and \textsf{flawfinder} warns on $73\%$ of $P^+$ programs at minimum risk level 1 and on $26\%$ at level 3. For the
three short-budget models whose citations parse, the cited code lies outside the function modified
by the official patch on $59/84$ $P^-$ alarms and $66/91$ $P^+$ alarms. These shares barely differ
(pooled Fisher $p=0.74$), although whether those off-target alarms are valid remains unknown.
Therefore, we interpret the paired outcome as sensitivity to the recorded defect. The finding-level
outcomes of Section~\ref{sec:rq1:extended} separate the response to that defect from alarms on other code.

\section{Threat Details}\label{appx:threats}

This section gives the counts behind the threats summarized in Section~\ref{sec:threats}.

\runin{Transcript and turn handling.} An intermediate harness returned each model turn in full under
a 1500-token cap. Of the six systems run under it, three hit this cap on 37--72\% of tool steps and a
fourth on about 20\%. On the same 119 pairs, DeepSeek-V3.2's paired difference was $-0.151$ under that
harness and $+0.092$ under the extended protocol, which discards text generated after an action. In 28\% of Opus~4.8's and 23\% of
Qwen3-Coder-30B's final turns, the final action followed a tool action that was never executed (at most
6\% for the other systems).

\runin{Reasoning tokens.} Under each endpoint's default (Section~\ref{sec:design:extended}),
Opus~5.5 produced 1.05 output tokens per visible character at the median of its single-prompt calls,
against 0.20--0.43 for the other six extended-protocol systems.

\runin{Safety filtering.} For Opus~5.5, the endpoint's safety filter returned empty content at some
steps in 38--57\% of slice sessions, 46--51\% of full-repository sessions (51\% on $P^-$, 46\% on
$P^+$), 39--44\% of post-cutoff sessions, 21\% of Java sessions, and 78\% of fully anonymized
sessions. In the any-vulnerability task, it filtered $P^+$ sessions more often than $P^-$ sessions
(57\% against 38\%). Excluding every pair with a filtered session leaves $+0.308$ and $+0.487$ on slices
and $+0.564$ ($n=39$) in full repositories. Every post-cutoff and Java pair it lost contains a filtered
session. Opus~4.8 lost four post-cutoff pairs, none to filtering.

\runin{Appeal patterns.} When ``known vulnerability'' and real-project patterns no longer
count as appeals, Opus~5.5's estimate on pairs without appeals stays the same and Opus~4.8's becomes
$+0.021$ ($n=233$).

\runin{Labels.} In the 150-pair subset, the fixing commit changes the recorded function in 145
pairs, and in the full repositories 28 of the 150 source patches span several files.

\section{Minimum Detectable Effects}\label{appx:mde}

This section gives the detectable effects summarized in Section~\ref{sec:design:stats}. For a family of
exact McNemar tests, we fix each cell's discordance rate $\psi=(b+c)/n$ at its observed value. The number
of discordant pairs then follows a binomial distribution with rate $\psi$, and the beneficial switches
among them follow a binomial distribution with probability $(1+\delta/\psi)/2$, where $\delta$ is the
paired difference. The minimum detectable effect (MDE) is the smallest $\delta$ at which the test
rejects at the family's Bonferroni level with probability at least 0.80, and a Monte Carlo check with
20,000 simulated studies at three MDEs agrees with this exact power. For a family tested with a paired
permutation test, we use the normal approximation $(z_{1-\alpha/2}+z_{0.80})\,s/\sqrt{n}$, where $s$ is the
standard deviation of the per-pair difference. The ablation's level is $0.05/6$ per system, the divisor of
its analysis script. Table~\ref{tab:mde} lists every family whose null results the paper states.

Each of these nulls is a non-detection at these sizes. For example, Qwen3-Coder-30B's target-function
difference on the slices ($+0.063$) lies below its MDE of 0.097, Devstral-2's post-cutoff difference
($+0.107$) below 0.151, DeepSeek-V3.2's Java difference ($+0.075$) below 0.181, the agent-minus-prompt
differences of GPT-6~Sol and GLM-5 on the target-function task ($+0.050$ and $+0.059$) below 0.072 and
0.093, and Opus~4.8's drops in the ablation (0.04--0.13) below MDEs of 0.20--0.24.

\begin{table*}[t]
\caption{Minimum detectable effects (MDE) at 80\% power and the family's Bonferroni level, given each
cell's $n$ and observed discordance rate $(b+c)/n$. Ranges run over the cells of a family.
$^{a}$~Normal approximation for a paired permutation test.}
\label{tab:mde}
\centering
\footnotesize
\setlength{\tabcolsep}{5pt}
\begin{tabular}{@{}>{\raggedright\arraybackslash}p{0.40\linewidth}rrlll@{}}
\toprule
\textbf{Family (table)} & \textbf{Tests} & $\alpha$ & $n$ & \textbf{Discordance} & \textbf{MDE} \\
\midrule
Short budget, 544 pairs (Table~\ref{tab:fullcorpusmain}) & 6 & 0.0083 & 516--544 & 0.07--0.38 & 0.041--0.094 \\
Extended, slices, any task, verdict (Table~\ref{tab:slicesunified}) & 7 & 0.0071 & 330--544 & 0.04--0.39 & 0.032--0.123 \\
Extended, slices, any task, in patched function (Table~\ref{tab:slicesunified}) & 7 & 0.0071 & 330--544 & 0.17--0.46 & 0.064--0.134 \\
Extended, slices, target-function task (Table~\ref{tab:slicesunified}) & 7 & 0.0071 & 423--544 & 0.16--0.51 & 0.062--0.125 \\
Agent minus single prompt (Table~\ref{tab:singleshot})$^{a}$ & 14 & 0.0036 & 329--544 & 0.06--0.45 & 0.049--0.119 \\
Full repositories, paired difference (Table~\ref{tab:fullvsslice}) & 5 & 0.0100 & 83--150 & 0.23--0.54 & 0.134--0.277 \\
Full repositories minus slices (Table~\ref{tab:fullvsslice})$^{a}$ & 5 & 0.0100 & 83--150 & 0.20--0.52 & 0.134--0.236 \\
Post-cutoff (Table~\ref{tab:generalization}) & 7 & 0.0071 & 108--150 & 0.24--0.39 & 0.151--0.213 \\
Java (Table~\ref{tab:generalization}) & 7 & 0.0071 & 85--99 & 0.21--0.48 & 0.163--0.267 \\
Ablation, per condition (Table~\ref{tab:ablation}) & 12 & 0.0083 & 54--148 & 0.15--0.36 & 0.109--0.255 \\
Ablation, condition minus extended run$^{a}$ & 10 & 0.0083 & 50--143 & 0.24--0.48 & 0.172--0.338 \\
\bottomrule
\end{tabular}
\end{table*}

\section{Between-System Contrasts and Alarm Rates}\label{appx:contrasts}

This section gives the between-system tests behind the response profiles of
Section~\ref{sec:rq1:extended} and the alarm rates and findings per alarm behind its finding-level
outcomes. A contrast between systems $X$ and $Y$ is the mean, over the pairs usable in both runs, of the
per-pair outcome of $X$ (alarm on $P^-$ minus alarm on $P^+$) minus that of $Y$. It comes with a 95\%
bootstrap interval over pairs and a paired sign-flip permutation test (20,000 resamples each). We fixed
the 18 contrasts of Table~\ref{tab:contrasts} before computing them and correct over all 18
($\alpha=0.0028$). The six contrasts across the strong/moderate and moderate/limited boundaries survive
correction ($p\leq0.0003$). None of the 12 contrasts between the three limited systems and
Qwen3-Coder-30B or Devstral-2 does (smallest $p=0.0047$), although five of them have 95\% intervals above
zero: GPT-6~Sol and GLM-5 against Qwen3-Coder-30B in the patched function ($+0.068$ and $+0.088$), and
GPT-6~Sol, GLM-5, and DeepSeek-V3.2 against Devstral-2 on the target-function task ($+0.074$ to $+0.077$).

\begin{table*}[t]
\caption{Between-system contrasts under the extended protocol on the 544 JitVul slices. \emph{Shared
$n$} counts pairs usable in both systems' runs, and \emph{$X$ / $Y$} gives each system's paired
difference on these pairs. \emph{Patched} is the in-patched-function difference, and \emph{any} and
\emph{func} denote the any-vulnerability and target-function tasks. $^{*}$ marks a paired permutation
$p\leq0.05/18$.}
\label{tab:contrasts}
\centering
\footnotesize
\setlength{\tabcolsep}{5pt}
\fitwidth{%
\begin{tabular}{@{}llrlll@{}}
\toprule
\textbf{$X - Y$} & \textbf{Outcome} & \textbf{Shared $n$} & \textbf{$X$ / $Y$} & \textbf{$X-Y$ [95\% CI]} & $p$ \\
\midrule
\multicolumn{6}{@{}l}{\textit{Strong vs.\ moderate}} \\
Opus~5.5 $-$ Opus~4.8 & verdict, any & 315 & $+0.356$ / $+0.159$ & $+0.197$ [$+0.124$, $+0.270$] & $<$0.0001$^{*}$ \\
Opus~5.5 $-$ Opus~4.8 & patched, any & 315 & $+0.413$ / $+0.143$ & $+0.270$ [$+0.184$, $+0.359$] & $<$0.0001$^{*}$ \\
Opus~5.5 $-$ Opus~4.8 & verdict, func & 411 & $+0.479$ / $+0.136$ & $+0.343$ [$+0.268$, $+0.418$] & $<$0.0001$^{*}$ \\
\multicolumn{6}{@{}l}{\textit{Moderate vs.\ limited}} \\
Opus~4.8 $-$ GPT-6~Sol & verdict, any & 522 & $+0.144$ / $+0.006$ & $+0.138$ [$+0.090$, $+0.184$] & $<$0.0001$^{*}$ \\
Opus~4.8 $-$ GLM-5 & verdict, any & 512 & $+0.145$ / $+0.027$ & $+0.117$ [$+0.057$, $+0.180$] & 0.0003$^{*}$ \\
Opus~4.8 $-$ DeepSeek-V3.2 & verdict, any & 483 & $+0.149$ / $+0.025$ & $+0.124$ [$+0.064$, $+0.184$] & 0.0001$^{*}$ \\
\multicolumn{6}{@{}l}{\textit{Limited vs.\ no detectable response}} \\
GPT-6~Sol $-$ Qwen3-Coder-30B & patched, any & 499 & $+0.088$ / $+0.020$ & $+0.068$ [$+0.012$, $+0.124$] & 0.0208 \\
GPT-6~Sol $-$ Devstral-2 & patched, any & 544 & $+0.075$ / $+0.040$ & $+0.035$ [$-0.020$, $+0.090$] & 0.2410 \\
GLM-5 $-$ Qwen3-Coder-30B & patched, any & 491 & $+0.108$ / $+0.020$ & $+0.088$ [$+0.026$, $+0.149$] & 0.0069 \\
GLM-5 $-$ Devstral-2 & patched, any & 534 & $+0.097$ / $+0.041$ & $+0.056$ [$-0.006$, $+0.120$] & 0.0918 \\
DeepSeek-V3.2 $-$ Qwen3-Coder-30B & patched, any & 464 & $+0.075$ / $+0.028$ & $+0.047$ [$-0.019$, $+0.114$] & 0.1862 \\
DeepSeek-V3.2 $-$ Devstral-2 & patched, any & 503 & $+0.074$ / $+0.046$ & $+0.028$ [$-0.040$, $+0.095$] & 0.4563 \\
GPT-6~Sol $-$ Qwen3-Coder-30B & verdict, func & 509 & $+0.094$ / $+0.063$ & $+0.031$ [$-0.031$, $+0.094$] & 0.3644 \\
GPT-6~Sol $-$ Devstral-2 & verdict, func & 543 & $+0.094$ / $+0.020$ & $+0.074$ [$+0.024$, $+0.122$] & 0.0047 \\
GLM-5 $-$ Qwen3-Coder-30B & verdict, func & 490 & $+0.096$ / $+0.065$ & $+0.031$ [$-0.037$, $+0.098$] & 0.4026 \\
GLM-5 $-$ Devstral-2 & verdict, func & 522 & $+0.096$ / $+0.021$ & $+0.075$ [$+0.019$, $+0.130$] & 0.0095 \\
DeepSeek-V3.2 $-$ Qwen3-Coder-30B & verdict, func & 439 & $+0.091$ / $+0.050$ & $+0.041$ [$-0.030$, $+0.114$] & 0.2919 \\
DeepSeek-V3.2 $-$ Devstral-2 & verdict, func & 468 & $+0.096$ / $+0.019$ & $+0.077$ [$+0.015$, $+0.139$] & 0.0169 \\
\bottomrule
\end{tabular}}
\end{table*}

Table~\ref{tab:alarmrates} gives the alarm rates behind these profiles. On the any-vulnerability task,
Opus~5.5 alarms on 90.3\% of vulnerable and 53.9\% of patched slices, and the other six systems on
34.9--97.8\% of vulnerable and 32.3--96.9\% of patched slices; rates over all sessions with a verdict
differ from these by at most 0.008. An alarm carries 1.25--2.01 located findings on average, and for every
system the $P^-$ and $P^+$ means differ by at most 0.13. Counting only each alarm's first located finding
changes the in-patched-function differences by at most 0.014, although DeepSeek-V3.2's ($+0.060$,
$p=0.015$) then no longer meets the corrected threshold.

\begin{table*}[t]
\caption{Alarm rates and located findings per alarm under the extended protocol on the 544 JitVul
slices, any-vulnerability task, over pairs with a verdict on both versions. A located finding names a
file. The last column gives the in-patched-function difference with any located finding in the patched
function (as in Table~\ref{tab:slicesunified}) and with each alarm's first located finding only;
$^{*}$ marks an exact McNemar $p\leq0.05/7$.}
\label{tab:alarmrates}
\centering
\footnotesize
\setlength{\tabcolsep}{5pt}
\fitwidth{%
\begin{tabular}{@{}lrrrlll@{}}
\toprule
\textbf{System} & $n$ & \stackhead{$P(\mathrm{alarm}$\\$\mid P^-)$} & \stackhead{$P(\mathrm{alarm}$\\$\mid P^+)$} & \stackhead{\textbf{Findings per}\\\textbf{alarm} $P^-$/$P^+$} & \stackhead{\textbf{Alarms with a}\\\textbf{finding} $P^-$/$P^+$} & \stackhead{\textbf{In patched function:}\\\textbf{any / first finding}} \\
\midrule
Opus~5.5 & 330 & 0.903 & 0.539 & 1.41 / 1.33 & 0.990 / 0.983 & $+0.421^{*}$ / $+0.424^{*}$ \\
Opus~4.8 & 522 & 0.812 & 0.669 & 1.32 / 1.25 & 0.995 / 0.991 & $+0.132^{*}$ / $+0.130^{*}$ \\
GPT-6~Sol & 544 & 0.978 & 0.969 & 1.93 / 1.83 & 1.000 / 1.000 & $+0.075^{*}$ / $+0.079^{*}$ \\
GLM-5 & 534 & 0.833 & 0.800 & 1.83 / 1.81 & 1.000 / 0.998 & $+0.097^{*}$ / $+0.099^{*}$ \\
DeepSeek-V3.2 & 503 & 0.859 & 0.833 & 1.92 / 2.01 & 0.995 / 0.995 & $+0.074^{*}$ / $+0.060$ \\
Qwen3-Coder-30B & 499 & 0.349 & 0.323 & 1.59 / 1.69 & 1.000 / 1.000 & $+0.020$ / $+0.022$ \\
Devstral-2 & 544 & 0.917 & 0.917 & 1.82 / 1.69 & 0.928 / 0.888 & $+0.040$ / $+0.040$ \\
\bottomrule
\end{tabular}}
\end{table*}

\runin{Effect scale.} Because a paired difference is bounded by the $P^-$ alarm rate,
we also express it as the net share of $P^-$ alarms that the fix removes. On the any-vulnerability
task, Opus~5.5 removes 40\% of its $P^-$ alarms net, and both Claude models remove more on the
target-function task. The static analyzer \textsf{cppcheck} alarms on 17\% of $P^-$ programs and
removes 16\% of those alarms net (Section~\ref{sec:rq1:baselines}). Opus~4.8 removes 18\% on the any-vulnerability task, a net share close to that of the static analyzer. In full repositories and on post-cutoff vulnerabilities, its share rises to 46--63\% and that
of Opus~5.5 to 60--74\%, and shares for every system and setting are in the replication package.

On the balanced-accuracy scale of Section~\ref{sec:framework:l1}, Opus~5.5's any-vulnerability
difference corresponds to $0.68$. For comparison, zero-shot LLMs reach accuracies of 0.48--0.50 on
balanced vulnerable and fixed functions in a recent multilingual study~\citep{shu2026multilingual}.
These accuracies correspond to a paired difference near zero, the level of our short-budget systems.
However, that study uses a different corpus and scores each function on its own.

\section{Target Access and Exposure to the Changed Lines}\label{appx:exposure}

Table~\ref{tab:accessext} gives target-file access under the extended protocol.

\begin{table}[t]
\caption{Target-file access among $P^-$ alarms and paired difference under the extended protocol on the
544 JitVul slices. Access counts a \texttt{read\_file} call on the file containing the recorded
function; the paired differences repeat Table~\ref{tab:slicesunified}.}
\label{tab:accessext}
\centering
\scriptsize
\setlength{\tabcolsep}{3pt}
\fitwidth{\begin{tabular}{@{}lrrrr@{}}
\toprule
& \multicolumn{2}{c}{\textbf{Any-vulnerability task}} & \multicolumn{2}{c}{\textbf{Target-function task}} \\
\cmidrule(lr){2-3}\cmidrule(l){4-5}
\textbf{System} & \textbf{Access} & \textbf{Paired diff.} & \textbf{Access} & \textbf{Paired diff.} \\
\midrule
Opus~5.5 & 0.95 & $+0.364$ & 0.99 & $+0.482$ \\
Opus~4.8 & 0.72 & $+0.144$ & 0.92 & $+0.122$ \\
GPT-6~Sol & 0.99 & $+0.009$ & 1.00 & $+0.096$ \\
GLM-5 & 0.99 & $+0.034$ & 1.00 & $+0.096$ \\
DeepSeek-V3.2 & 0.95 & $+0.026$ & 0.99 & $+0.098$ \\
Qwen3-Coder-30B & 0.76 & $+0.026$ & 0.97 & $+0.063$ \\
Devstral-2 & 0.93 & $+0.000$ & 1.00 & $+0.020$ \\
\bottomrule
\end{tabular}}

\end{table}

This section details the within-system exposure analysis of Section~\ref{sec:rq2:exposure}. We parse
each \texttt{read\_file} call as the harness does: a trailing integer is the start line, and the rest is
the path, resolved against the repository root. The harness returns up to 200 numbered lines, of which
the session receives the first 6000 characters, and a line counts as shown if its number prefix begins
within them. Changed lines come from a line diff of the $P^-$ and $P^+$ target files, compared after stripping
surrounding whitespace; for a pure insertion or deletion, the two bordering lines count on the side
without lines. A session is exposed when at least one successful read of the target file shows a changed
line of its version. Pairs whose target file is identical in both versions (12--17 usable pairs per cell)
are excluded. Table~\ref{tab:exposure} splits the pairs by the exposure of each session and tests the
split with a permutation of the exposure labels (20,000 resamples) only where both groups have at least
30 pairs. Counting a \texttt{grep} hit on a changed line as exposure as well changes no conclusion. The
recomputed tool outputs equal the stored ones except 47 of 169,229 whose stored argument is cut at 300
characters, and the target-file access of Table~\ref{tab:accessext} reproduces exactly.

Opus~5.5, GPT-6~Sol, and GLM-5 read the target function's changed lines in 96--100\% of sessions. On
the any-vulnerability task, DeepSeek-V3.2 and Devstral-2 show no split like that of Opus~4.8 in
Section~\ref{sec:rq2:exposure}. On the target-function pairs in which both sessions read the changed
lines, Qwen3-Coder-30B reaches $+0.098$ ($n=315$, $p=0.007$). On the target-function task, Opus~4.8 and Qwen3-Coder-30B respond only on pairs whose $P^-$ session read
the changed lines ($+0.159$ against $-0.131$, $p=0.001$; $+0.144$ against $-0.191$, $p<0.001$). For
Qwen3-Coder-30B, the $P^+$ split runs the other way ($+0.028$ when exposed, $+0.179$ when not,
$p=0.016$). These splits are observational, because each session chose what to read.

\begin{table*}[t]
\caption{Paired difference by whether a session read the target function's changed lines, extended
protocol, 544 JitVul slices. \emph{Share} is the share of $P^+$ (a) or $P^-$ (b) sessions that read them.
Each cell gives the paired difference and its $n$ in parentheses; \emph{$\Delta$ ($p$)} is the exposed
minus the not-exposed difference with its permutation $p$-value, computed only when both groups have at
least 30 pairs; --- marks an empty group.}
\label{tab:exposure}
\centering
\footnotesize
\setlength{\tabcolsep}{5pt}
\textbf{(a) Split by the $P^+$ session}\\[2pt]
\begin{tabular}{@{}llrlll@{}}
\toprule
\textbf{System} & \textbf{Task} & \textbf{Share} & \textbf{Exposed} & \textbf{Not exposed} & \textbf{$\Delta$ ($p$)} \\
\midrule
Opus~5.5 & any & 0.97 & $+0.388$ (307) & $+0.000$ (11) &  \\
Opus~5.5 & func & 0.98 & $+0.502$ (402) & $+0.125$ (8) &  \\
Opus~4.8 & any & 0.75 & $+0.197$ (381) & $+0.008$ (125) & $+0.189$ (0.001) \\
Opus~4.8 & func & 0.88 & $+0.153$ (451) & $-0.079$ (63) & $+0.232$ (0.007) \\
GPT-6~Sol & any & 0.99 & $+0.011$ (522) & $+0.000$ (5) &  \\
GPT-6~Sol & func & 1.00 & $+0.099$ (527) & --- (0) &  \\
GLM-5 & any & 0.98 & $+0.038$ (506) & $-0.091$ (11) &  \\
GLM-5 & func & 1.00 & $+0.099$ (505) & $-1.000$ (1) &  \\
DeepSeek-V3.2 & any & 0.93 & $+0.026$ (454) & $+0.030$ (33) & $-0.004$ (1.000) \\
DeepSeek-V3.2 & func & 1.00 & $+0.102$ (453) & --- (0) &  \\
Qwen3-Coder-30B & any & 0.74 & $+0.036$ (357) & $+0.008$ (126) & $+0.028$ (0.679) \\
Qwen3-Coder-30B & func & 0.73 & $+0.028$ (358) & $+0.179$ (134) & $-0.151$ (0.016) \\
Devstral-2 & any & 0.88 & $+0.006$ (466) & $-0.033$ (61) & $+0.039$ (0.421) \\
Devstral-2 & func & 0.99 & $+0.021$ (522) & $+0.750$ (4) &  \\
\bottomrule
\end{tabular}

\vspace{6pt}
\setlength{\tabcolsep}{5pt}
\textbf{(b) Split by the $P^-$ session, and pairs in which both sessions read the changed lines}\\[2pt]
\begin{tabular}{@{}llrllll@{}}
\toprule
\textbf{System} & \textbf{Task} & \textbf{Share} & \textbf{Exposed} & \textbf{Not exposed} & \textbf{$\Delta$ ($p$)} & \textbf{Both exposed} \\
\midrule
Opus~5.5 & any & 0.96 & $+0.388$ (304) & $+0.071$ (14) &  & $+0.392$ (301) \\
Opus~5.5 & func & 0.99 & $+0.498$ (406) & $+0.250$ (4) &  & $+0.501$ (401) \\
Opus~4.8 & any & 0.74 & $+0.144$ (375) & $+0.168$ (131) & $-0.024$ (0.711) & $+0.176$ (301) \\
Opus~4.8 & func & 0.88 & $+0.159$ (453) & $-0.131$ (61) & $+0.290$ (0.001) & $+0.178$ (409) \\
GPT-6~Sol & any & 0.99 & $+0.012$ (521) & $+0.000$ (6) &  & $+0.012$ (519) \\
GPT-6~Sol & func & 1.00 & $+0.099$ (527) & --- (0) &  & $+0.099$ (527) \\
GLM-5 & any & 0.99 & $+0.037$ (510) & $-0.143$ (7) &  & $+0.038$ (503) \\
GLM-5 & func & 1.00 & $+0.099$ (505) & $-1.000$ (1) &  & $+0.099$ (505) \\
DeepSeek-V3.2 & any & 0.93 & $+0.022$ (455) & $+0.094$ (32) & $-0.072$ (0.347) & $+0.023$ (440) \\
DeepSeek-V3.2 & func & 1.00 & $+0.100$ (451) & $+0.500$ (2) &  & $+0.100$ (451) \\
Qwen3-Coder-30B & any & 0.74 & $+0.003$ (357) & $+0.103$ (126) & $-0.100$ (0.134) & $-0.003$ (301) \\
Qwen3-Coder-30B & func & 0.78 & $+0.144$ (382) & $-0.191$ (110) & $+0.335$ ($<$0.001) & $+0.098$ (315) \\
Devstral-2 & any & 0.91 & $+0.000$ (481) & $+0.022$ (46) & $-0.022$ (0.813) & $+0.000$ (451) \\
Devstral-2 & func & 0.99 & $+0.033$ (521) & $-0.600$ (5) &  & $+0.027$ (518) \\
\bottomrule
\end{tabular}
\end{table*}

\section{Representation of the Pairs}\label{appx:representation}

This section gives the facts behind Sections~\ref{sec:design:corpus}, \ref{sec:design:extended},
and~\ref{sec:design:generalization} on how the pairs represent the official fix.

\runin{Slice versions.} The slice files are built from JitVul's per-function bodies, which are
not the same text as its recorded target bodies. On the 150 pairs audited as full repositories, the
slice's $P^-$ target function equals the function at the parent of the fixing commit in 75 pairs, and
the recorded vulnerable body does in 147. We define a change as the multiset of whitespace-collapsed,
non-blank lines that a line diff marks as deleted from $P^-$ or inserted into $P^+$. The change that the
slice shows in the target function equals the official fix's change in 73 pairs, contains it plus other
edits in 59, is empty in 7, and differs otherwise in 11. Over all 544 pairs, the slice's $P^-$ target
function differs from the recorded vulnerable body in 235 pairs, and the slice's change differs from the
change between the recorded bodies in 298.

\runin{Code-less function files.} Of the 15,362 slice function files, 3926 (26\%), in 427 of
the 544 pairs, hold no code: JitVul lacks the body, and the file contains the text \texttt{None}. In 7
pairs, this is the target function's file in both versions, and 17 slices have a target file that is
identical in both versions.

\runin{Target-only prompts.} The target-only single prompt uses JitVul's recorded target
bodies. In 88 pairs, its two versions are identical up to whitespace (10 of them byte-identical), and in
85 of these the slice file that the agent reads does change. In 241 pairs, the recorded body equals the
slice's target file up to whitespace in both versions.

\runin{Post-cutoff and Java targets.} In 23 of the 150 post-cutoff pairs and 11 of the 99
Java pairs, the named target function's body is identical in both versions because the fix changes
other code, and in 2 post-cutoff pairs the named target is not a function defined in the target file.
A second criterion, a non-blank changed line inside the function's span, disagrees with this one on 1
post-cutoff and 3 Java pairs and gives the same significance statuses.

\runin{Fix cues.} We lex the two versions of each target function as C/C++ or Java
(comments, string literals with escapes, C/C++ prefixes and raw strings, and Java text blocks; character
literals are not strings). A pair is flagged when $P^+$ contains a comment (whitespace-normalized) or a
string literal that $P^-$ does not, counted as a multiset, that is, when the fix adds or edits one; pairs
whose fix only removes comments or strings are not flagged. In full repositories, a token-level
definition finder locates the function. It finds exactly one definition per file in the 150 JitVul
repositories, where the extracted $P^-$ body equals the recorded vulnerable body in 147 pairs, and it
locates the target in 148 of the 150 post-cutoff pairs and in all 99 Java pairs. Table~\ref{tab:fixcues}
gives the counts.

\begin{table}[t]
\caption{Pairs whose official fix adds or edits a comment or a string literal. \emph{Flagged} counts
pairs with either. The sensitivity analyses of Section~\ref{appx:sensitivity} use the first row of each
corpus.}
\label{tab:fixcues}
\centering
\scriptsize
\setlength{\tabcolsep}{3pt}
\fitwidth{\begin{tabular}{@{}lrrrrr@{}}
\toprule
\textbf{Corpus: compared text} & \textbf{Pairs} & \textbf{Comment} & \textbf{String} & \textbf{Flagged} & \textbf{Share} \\
\midrule
JitVul slices: target-function file the agent reads & 544 & 128 & 142 & 223 & 0.41 \\
\quad all functions of the slice & 544 & 189 & 195 & 288 & 0.53 \\
\quad JitVul's recorded target bodies & 544 & 85 & 88 & 143 & 0.26 \\
Full repositories: target function & 150 & 32 & 41 & 63 & 0.42 \\
\quad whole target file & 150 & 45 & 46 & 74 & 0.49 \\
Post-cutoff: target function & 150 & 50 & 38 & 71 & 0.47 \\
\quad whole target file & 150 & 70 & 52 & 95 & 0.63 \\
Java: target method & 99 & 15 & 19 & 28 & 0.28 \\
\quad whole target file & 99 & 26 & 25 & 39 & 0.39 \\
\bottomrule
\end{tabular}}
\end{table}

\section{Sensitivity Analyses}\label{appx:sensitivity}

This section gives the re-estimates summarized in Sections~\ref{sec:rq1:extended}--\ref{sec:rq2:singleshot}
and~\ref{sec:threats:construct}. Each re-estimate applies the primary analysis (pairs with a verdict
on both versions, exact McNemar test at the paper's divisor, 95\% paired bootstrap interval with 20,000
resamples) to a subset of pairs, and the primary estimates remain those of
Tables~\ref{tab:slicesunified}--\ref{tab:singleshot}. Among pairs whose fix changes the target function,
pairs with fix cues do not respond detectably differently from pairs without them in any corpus
(label permutation, $p\geq0.085$, uncorrected).

\runin{Slices.} Table~\ref{tab:sens-slices} repeats each cell of Table~\ref{tab:slicesunified}.
Without the fix-cue pairs, every response that survives correction keeps an interval above zero, and all
but DeepSeek-V3.2's in-patched-function difference ($+0.081$, $p=0.014$) still survive correction.
Excluding the 7 pairs whose target file holds no code moves no estimate by more than 0.010 and changes no
corrected-significance status. On the 117 slices in which every function file holds code, 11 of the 15
significant cells lose corrected significance (10 keep their sign, and GLM-5's elsewhere difference becomes
0.000), Opus~5.5's verdict, in-patched-function, and target-function differences and Opus~4.8's
any-vulnerability verdict difference stay significant, and none of the 13 non-significant cells becomes
significant. With 81--117 usable pairs per cell, the detectable effect there is about twice that of the
full corpus.

\begin{table*}[t]
\caption{Sensitivity of Table~\ref{tab:slicesunified} (extended protocol, 544 JitVul slices).
\emph{No fix cues} drops the pairs whose fix adds or edits a comment or string literal in the target
function's file; \emph{no code-less target} drops the 7 pairs whose target file holds no code;
\emph{fully populated} keeps the 117 slices in which every function file holds code. Each cell gives
the paired difference, $n$ in parentheses, and the 95\% paired bootstrap interval; $^{*}$ marks an exact
McNemar $p\leq0.05/7$; --- marks a cell not computed.}
\label{tab:sens-slices}
\centering
\footnotesize
\setlength{\tabcolsep}{5pt}
\fitwidth{%
\begin{tabular}{@{}llllll@{}}
\toprule
\textbf{System} & \textbf{Outcome} & \textbf{All pairs} & \textbf{No fix cues} & \textbf{No code-less target} & \textbf{Fully populated} \\
\midrule
Opus~5.5 & any, verdict & \stackcell{$+0.364^{*}$ (330)}{[+0.31, +0.42]} & \stackcell{$+0.392^{*}$ (194)}{[+0.32, +0.46]} & \stackcell{$+0.372^{*}$ (325)}{[+0.32, +0.43]} & \stackcell{$+0.296^{*}$ (81)}{[+0.19, +0.41]} \\
 & any, in patched & \stackcell{$+0.421^{*}$ (330)}{[+0.36, +0.48]} & \stackcell{$+0.454^{*}$ (194)}{[+0.38, +0.53]} & \stackcell{$+0.431^{*}$ (325)}{[+0.37, +0.49]} & \stackcell{$+0.321^{*}$ (81)}{[+0.21, +0.43]} \\
 & any, elsewhere & \stackcell{$-0.058^{*}$ (330)}{[-0.09, -0.03]} & --- & \stackcell{$-0.058^{*}$ (325)}{[-0.09, -0.03]} & \stackcell{$-0.037$ (81)}{[-0.10, +0.01]} \\
 & func, verdict & \stackcell{$+0.482^{*}$ (423)}{[+0.43, +0.53]} & \stackcell{$+0.490^{*}$ (257)}{[+0.42, +0.55]} & \stackcell{$+0.487^{*}$ (417)}{[+0.44, +0.54]} & \stackcell{$+0.431^{*}$ (102)}{[+0.33, +0.53]} \\[2pt]
Opus~4.8 & any, verdict & \stackcell{$+0.144^{*}$ (522)}{[+0.10, +0.19]} & \stackcell{$+0.161^{*}$ (305)}{[+0.10, +0.22]} & \stackcell{$+0.148^{*}$ (515)}{[+0.10, +0.19]} & \stackcell{$+0.180^{*}$ (111)}{[+0.07, +0.29]} \\
 & any, in patched & \stackcell{$+0.132^{*}$ (522)}{[+0.08, +0.18]} & \stackcell{$+0.154^{*}$ (305)}{[+0.09, +0.22]} & \stackcell{$+0.132^{*}$ (515)}{[+0.08, +0.18]} & \stackcell{$+0.144$ (111)}{[+0.03, +0.26]} \\
 & any, elsewhere & \stackcell{$+0.013$ (522)}{[-0.03, +0.06]} & --- & \stackcell{$+0.017$ (515)}{[-0.03, +0.07]} & \stackcell{$+0.045$ (111)}{[-0.05, +0.14]} \\
 & func, verdict & \stackcell{$+0.122^{*}$ (531)}{[+0.07, +0.18]} & \stackcell{$+0.157^{*}$ (313)}{[+0.09, +0.23]} & \stackcell{$+0.126^{*}$ (524)}{[+0.07, +0.18]} & \stackcell{$+0.105$ (114)}{[-0.02, +0.23]} \\[2pt]
GPT-6~Sol & any, verdict & \stackcell{$+0.009$ (544)}{[-0.01, +0.03]} & \stackcell{$+0.003$ (321)}{[-0.02, +0.03]} & \stackcell{$+0.009$ (537)}{[-0.01, +0.03]} & \stackcell{$+0.009$ (117)}{[-0.03, +0.04]} \\
 & any, in patched & \stackcell{$+0.075^{*}$ (544)}{[+0.04, +0.11]} & \stackcell{$+0.097^{*}$ (321)}{[+0.05, +0.14]} & \stackcell{$+0.076^{*}$ (537)}{[+0.04, +0.11]} & \stackcell{$+0.034$ (117)}{[-0.01, +0.09]} \\
 & any, elsewhere & \stackcell{$-0.066^{*}$ (544)}{[-0.10, -0.03]} & --- & \stackcell{$-0.067^{*}$ (537)}{[-0.10, -0.04]} & \stackcell{$-0.026$ (117)}{[-0.06, +0.00]} \\
 & func, verdict & \stackcell{$+0.096^{*}$ (544)}{[+0.06, +0.13]} & \stackcell{$+0.115^{*}$ (321)}{[+0.07, +0.16]} & \stackcell{$+0.097^{*}$ (537)}{[+0.07, +0.13]} & \stackcell{$+0.094$ (117)}{[+0.02, +0.17]} \\[2pt]
GLM-5 & any, verdict & \stackcell{$+0.034$ (534)}{[-0.00, +0.07]} & \stackcell{$+0.019$ (315)}{[-0.03, +0.07]} & \stackcell{$+0.032$ (527)}{[-0.00, +0.07]} & \stackcell{$+0.017$ (115)}{[-0.06, +0.10]} \\
 & any, in patched & \stackcell{$+0.097^{*}$ (534)}{[+0.05, +0.14]} & \stackcell{$+0.105^{*}$ (315)}{[+0.05, +0.16]} & \stackcell{$+0.097^{*}$ (527)}{[+0.06, +0.14]} & \stackcell{$+0.026$ (115)}{[-0.05, +0.10]} \\
 & any, elsewhere & \stackcell{$-0.062^{*}$ (534)}{[-0.10, -0.02]} & --- & \stackcell{$-0.063^{*}$ (527)}{[-0.10, -0.02]} & \stackcell{$+0.000$ (115)}{[-0.08, +0.08]} \\
 & func, verdict & \stackcell{$+0.096^{*}$ (523)}{[+0.06, +0.14]} & \stackcell{$+0.081^{*}$ (307)}{[+0.03, +0.13]} & \stackcell{$+0.097^{*}$ (516)}{[+0.06, +0.14]} & \stackcell{$+0.105$ (114)}{[+0.02, +0.20]} \\[2pt]
DeepSeek-V3.2 & any, verdict & \stackcell{$+0.026$ (503)}{[-0.01, +0.06]} & \stackcell{$+0.044$ (296)}{[-0.01, +0.09]} & \stackcell{$+0.030$ (497)}{[-0.00, +0.06]} & \stackcell{$+0.093$ (108)}{[+0.02, +0.17]} \\
 & any, in patched & \stackcell{$+0.074^{*}$ (503)}{[+0.03, +0.12]} & \stackcell{$+0.081$ (296)}{[+0.02, +0.14]} & \stackcell{$+0.076^{*}$ (497)}{[+0.03, +0.12]} & \stackcell{$+0.111$ (108)}{[+0.02, +0.20]} \\
 & any, elsewhere & \stackcell{$-0.048$ (503)}{[-0.09, -0.01]} & --- & \stackcell{$-0.046$ (497)}{[-0.09, -0.00]} & \stackcell{$-0.019$ (108)}{[-0.08, +0.05]} \\
 & func, verdict & \stackcell{$+0.098^{*}$ (469)}{[+0.06, +0.14]} & \stackcell{$+0.119^{*}$ (269)}{[+0.06, +0.17]} & \stackcell{$+0.100^{*}$ (462)}{[+0.06, +0.14]} & \stackcell{$+0.125$ (96)}{[+0.04, +0.21]} \\[2pt]
Qwen3-Coder-30B & any, verdict & \stackcell{$+0.026$ (499)}{[-0.03, +0.08]} & \stackcell{$-0.007$ (296)}{[-0.07, +0.06]} & \stackcell{$+0.028$ (492)}{[-0.03, +0.08]} & \stackcell{$-0.064$ (110)}{[-0.17, +0.05]} \\
 & any, in patched & \stackcell{$+0.020$ (499)}{[-0.02, +0.06]} & \stackcell{$+0.003$ (296)}{[-0.05, +0.06]} & \stackcell{$+0.020$ (492)}{[-0.02, +0.06]} & \stackcell{$-0.055$ (110)}{[-0.15, +0.04]} \\
 & any, elsewhere & \stackcell{$+0.006$ (499)}{[-0.03, +0.05]} & --- & \stackcell{$+0.008$ (492)}{[-0.03, +0.05]} & \stackcell{$-0.009$ (110)}{[-0.09, +0.08]} \\
 & func, verdict & \stackcell{$+0.063$ (509)}{[+0.01, +0.12]} & \stackcell{$+0.063$ (302)}{[-0.01, +0.13]} & \stackcell{$+0.064$ (502)}{[+0.01, +0.12]} & \stackcell{$+0.046$ (108)}{[-0.06, +0.16]} \\[2pt]
Devstral-2 & any, verdict & \stackcell{$+0.000$ (544)}{[-0.03, +0.03]} & \stackcell{$+0.003$ (321)}{[-0.03, +0.04]} & \stackcell{$+0.000$ (537)}{[-0.03, +0.03]} & \stackcell{$-0.009$ (117)}{[-0.06, +0.04]} \\
 & any, in patched & \stackcell{$+0.040$ (544)}{[-0.01, +0.09]} & \stackcell{$+0.040$ (321)}{[-0.02, +0.10]} & \stackcell{$+0.039$ (537)}{[-0.01, +0.09]} & \stackcell{$+0.128$ (117)}{[+0.03, +0.22]} \\
 & any, elsewhere & \stackcell{$-0.004$ (544)}{[-0.05, +0.04]} & --- & \stackcell{$-0.006$ (537)}{[-0.05, +0.04]} & \stackcell{$-0.077$ (117)}{[-0.16, +0.01]} \\
 & func, verdict & \stackcell{$+0.020$ (543)}{[-0.02, +0.06]} & \stackcell{$+0.003$ (321)}{[-0.05, +0.05]} & \stackcell{$+0.021$ (536)}{[-0.02, +0.06]} & \stackcell{$-0.051$ (117)}{[-0.14, +0.03]} \\
\bottomrule
\end{tabular}}
\end{table*}

\runin{Full repositories.} Table~\ref{tab:sens-full} repeats Table~\ref{tab:fullvsslice}
without the pairs whose fix adds or edits a comment or string literal in the full-repository target
function and on the pairs whose slice change equals the official fix (73 of the 150 pairs; 59 contain
the fix plus other edits, 7 show no change, and 11 differ otherwise). On these 73 pairs, Opus~4.8's
target-function difference rises from $+0.027$ on slices to $+0.247$ in full repositories ($+0.219$,
permutation $p=0.039$), against $+0.197$ ($p=0.006$) on all 147 matched pairs. The rise keeps its size,
and its $p$-value no longer meets the $0.05/5$ level that the original meets. The other four systems'
changes stay non-significant ($p\geq0.36$), and Qwen3-Coder-30B's slice response on these pairs
($+0.155$, $n=58$) no longer passes correction. Without the fix-cue pairs, Opus~4.8 still responds in full
repositories ($+0.233$, $n=86$), but its rise over the slices falls to $+0.116$ ($p=0.26$).

\begin{table*}[t]
\caption{Sensitivity of Table~\ref{tab:fullvsslice} (target-function task, extended protocol). Each cell
gives $n$, the slice and full-repository paired differences, and below them the change with its paired
permutation $p$-value. \emph{No fix cues} drops the pairs whose fix adds or edits a comment or string
literal in the full-repository target function; \emph{slice change = fix} keeps the pairs whose slice
change in the target function equals the official fix. $^{*}$ marks an exact McNemar $p\leq0.05/5$.}
\label{tab:sens-full}
\centering
\footnotesize
\setlength{\tabcolsep}{5pt}
\fitwidth{%
\begin{tabular}{@{}llll@{}}
\toprule
\textbf{System} & \textbf{All matched pairs} & \textbf{No fix cues} & \textbf{Slice change = fix} \\
\midrule
Opus~5.5 & \stackcell{83: $+0.434^{*}$ / $+0.494^{*}$}{$+0.060$ ($p=0.334$)} & \stackcell{46: $+0.413^{*}$ / $+0.457^{*}$}{$+0.043$ ($p=0.747$)} & \stackcell{42: $+0.476^{*}$ / $+0.524^{*}$}{$+0.048$ ($p=0.726$)} \\[2pt]
Opus~4.8 & \stackcell{147: $+0.054$ / $+0.252^{*}$}{$+0.197$ ($p=0.006$)} & \stackcell{86: $+0.116$ / $+0.233^{*}$}{$+0.116$ ($p=0.260$)} & \stackcell{73: $+0.027$ / $+0.247^{*}$}{$+0.219$ ($p=0.039$)} \\[2pt]
GPT-6~Sol & \stackcell{150: $+0.107^{*}$ / $+0.120^{*}$}{$+0.013$ ($p=0.865$)} & \stackcell{87: $+0.126^{*}$ / $+0.126$}{$+0.000$ ($p=1.000$)} & \stackcell{73: $+0.123$ / $+0.192^{*}$}{$+0.068$ ($p=0.358$)} \\[2pt]
DeepSeek-V3.2 & \stackcell{122: $+0.098$ / $+0.139^{*}$}{$+0.041$ ($p=0.563$)} & \stackcell{67: $+0.119$ / $+0.134$}{$+0.015$ ($p=1.000$)} & \stackcell{58: $+0.069$ / $+0.138$}{$+0.069$ ($p=0.542$)} \\[2pt]
Qwen3-Coder-30B & \stackcell{124: $+0.177^{*}$ / $+0.065$}{$-0.113$ ($p=0.125$)} & \stackcell{71: $+0.197$ / $+0.042$}{$-0.155$ ($p=0.127$)} & \stackcell{58: $+0.155$ / $+0.121$}{$-0.034$ ($p=0.869$)} \\
\bottomrule
\end{tabular}}
\end{table*}

\runin{Post-cutoff and Java.} Table~\ref{tab:sens-gen} repeats Table~\ref{tab:generalization}
without the fix-cue pairs and on the valid-target pairs, whose fix changes the named target function (125
of 150 post-cutoff and 88 of 99 Java pairs; Section~\ref{appx:representation}). On valid targets, all
five post-cutoff responses of the slice responders stay significant and grow ($+0.191$ to $+0.432$), and
Devstral-2's post-cutoff difference becomes significant after correction ($+0.145$, $n=124$, $p=0.003$).
No Java status changes, and DeepSeek-V3.2 stays at $+0.084$ ($n=83$, interval $[-0.02,+0.19]$). Without the
fix-cue pairs, Opus~5.5, Opus~4.8, and GPT-6~Sol still respond after correction on both corpora, and
GLM-5 ($+0.141$ on 71 post-cutoff pairs, $+0.227$ on 66 Java pairs) and DeepSeek-V3.2 ($+0.116$ on 69
post-cutoff pairs) no longer pass the corrected threshold.

\begin{table*}[t]
\caption{Sensitivity of Table~\ref{tab:generalization} (target-function task, full upstream
repositories). Each cell gives the paired difference and $n$ in parentheses. \emph{No fix cues} drops
the pairs whose fix adds or edits a comment or string literal in the target function; \emph{valid
targets} keeps the pairs whose fix changes the named target function. $^{*}$ marks an exact McNemar
$p\leq0.05/7$ within a column.}
\label{tab:sens-gen}
\centering
\footnotesize
\setlength{\tabcolsep}{5pt}
\fitwidth{%
\begin{tabular}{@{}lllllll@{}}
\toprule
& \multicolumn{3}{c}{\textbf{Post-cutoff C/C++ CVEs}} & \multicolumn{3}{c}{\textbf{Java (Vul4J)}} \\
\cmidrule(lr){2-4}\cmidrule(l){5-7}
\textbf{System} & \textbf{All} & \textbf{No fix cues} & \textbf{Valid targets} & \textbf{All} & \textbf{No fix cues} & \textbf{Valid targets} \\
\midrule
Opus~5.5 & $+0.370^{*}$ (108) & $+0.271^{*}$ (59) & $+0.432^{*}$ (88) & $+0.388^{*}$ (85) & $+0.391^{*}$ (64) & $+0.440^{*}$ (75) \\
Opus~4.8 & $+0.336^{*}$ (146) & $+0.291^{*}$ (79) & $+0.380^{*}$ (121) & $+0.268^{*}$ (97) & $+0.203^{*}$ (69) & $+0.291^{*}$ (86) \\
GPT-6~Sol & $+0.240^{*}$ (150) & $+0.215^{*}$ (79) & $+0.288^{*}$ (125) & $+0.152^{*}$ (99) & $+0.197^{*}$ (71) & $+0.159^{*}$ (88) \\
GLM-5 & $+0.252^{*}$ (135) & $+0.141$ (71) & $+0.306^{*}$ (111) & $+0.207^{*}$ (92) & $+0.227$ (66) & $+0.222^{*}$ (81) \\
DeepSeek-V3.2 & $+0.184^{*}$ (136) & $+0.116$ (69) & $+0.191^{*}$ (115) & $+0.075$ (93) & $+0.059$ (68) & $+0.084$ (83) \\
Qwen3-Coder-30B & $+0.015$ (131) & $+0.000$ (74) & $+0.019$ (106) & $+0.034$ (87) & $+0.048$ (63) & $+0.013$ (78) \\
Devstral-2 & $+0.107$ (149) & $+0.038$ (79) & $+0.145^{*}$ (124) & $-0.010$ (99) & $-0.028$ (71) & $-0.011$ (88) \\
\bottomrule
\end{tabular}}
\end{table*}

\runin{Target-only prompts.} Table~\ref{tab:sens-prompt} repeats Table~\ref{tab:singleshot}(b)
without the 88 pairs whose recorded target bodies are identical up to whitespace in both versions, and on
the 241 pairs whose recorded body equals the slice's target file in both versions. Without the 88 pairs,
no agent-minus-prompt difference on the target-function task reaches $p<0.05$ (GPT-6~Sol $+0.042$,
$p=0.070$; GLM-5 $+0.053$, $p=0.066$), and the prompts' own differences rise for every system but
Devstral-2 (Opus~5.5 from $+0.460$ to $+0.540$). On the 241 pairs, Opus~5.5's prompt responds more than
its agent ($-0.091$, $p=0.011$, uncorrected). Panel~(a) of Table~\ref{tab:singleshot} is unaffected,
because the whole-slice prompt is built from the slice bodies.

\begin{table*}[t]
\caption{Sensitivity of Table~\ref{tab:singleshot}(b) (target-function task, 544 JitVul slices).
\emph{Without identical prompts} drops the 88 pairs whose recorded target bodies are identical up to
whitespace in both versions; \emph{same code} keeps the 241 pairs whose recorded body equals the slice's
target file in both versions. $\Delta$ is the agent's paired difference minus the prompt's, with its
paired permutation $p$-value; $^{*}$ marks an exact McNemar $p\leq0.05/7$.}
\label{tab:sens-prompt}
\centering
\footnotesize
\setlength{\tabcolsep}{5pt}
\fitwidth{%
\begin{tabular}{@{}lrlrlllrl@{}}
\toprule
& \multicolumn{2}{c}{\textbf{All pairs}} & \multicolumn{4}{c}{\textbf{Without identical prompts}} & \multicolumn{2}{c}{\textbf{Same code}} \\
\cmidrule(lr){2-3}\cmidrule(lr){4-7}\cmidrule(l){8-9}
\textbf{System} & $n$ & \textbf{$\Delta$ ($p$)} & $n$ & \textbf{Agent} & \textbf{Prompt} & \textbf{$\Delta$ ($p$)} & $n$ & \textbf{$\Delta$ ($p$)} \\
\midrule
Opus~5.5 & 422 & $+0.021$ (0.460) & 359 & $+0.490^{*}$ & $+0.540^{*}$ & $-0.050$ (0.059) & 198 & $-0.091$ (0.011) \\
Opus~4.8 & 531 & $+0.004$ (0.954) & 446 & $+0.114^{*}$ & $+0.135^{*}$ & $-0.020$ (0.616) & 238 & $-0.029$ (0.595) \\
GPT-6~Sol & 544 & $+0.050$ (0.013) & 456 & $+0.096^{*}$ & $+0.055^{*}$ & $+0.042$ (0.070) & 241 & $+0.046$ (0.147) \\
GLM-5 & 523 & $+0.059$ (0.020) & 438 & $+0.105^{*}$ & $+0.053$ & $+0.053$ (0.066) & 230 & $+0.074$ (0.068) \\
DeepSeek-V3.2 & 469 & $+0.017$ (0.600) & 394 & $+0.096^{*}$ & $+0.091^{*}$ & $+0.005$ (0.937) & 213 & $-0.052$ (0.304) \\
Qwen3-Coder-30B & 509 & $+0.012$ (0.736) & 428 & $+0.049$ & $+0.061^{*}$ & $-0.012$ (0.774) & 226 & $-0.009$ (0.923) \\
Devstral-2 & 543 & $+0.028$ (0.217) & 455 & $+0.037$ & $-0.009$ & $+0.046$ (0.059) & 241 & $+0.062$ (0.069) \\
\bottomrule
\end{tabular}}
\end{table*}

\begin{table*}[t]
\caption{Effect of each sensitivity analysis on the headline claims. \emph{H}: holds; \emph{W}: weakens
(a cell keeps its sign but loses corrected significance); \emph{R}: reverses (a cell changes sign or a
stated null becomes significant); \emph{H$^{\dagger}$}: holds, but a reported descriptive number moves;
--: the analysis does not touch the claim's evidence. In \emph{Where}, F$k$ is Finding~$k$. Columns: no fix-cue pairs; target-only prompt
without the 88 identical pairs; slice change $=$ fix; no code-less target file; valid post-cutoff and
Java targets; first located finding only.}
\label{tab:robustness}
\centering
\footnotesize
\setlength{\tabcolsep}{5pt}
\fitwidth{%
\begin{tabular}{@{}>{\raggedright\arraybackslash}p{0.50\linewidth}>{\raggedright\arraybackslash}p{0.17\linewidth}cccccc@{}}
\toprule
\textbf{Claim} & \textbf{Where} & \stackhead{\textbf{Fix}\\\textbf{cues}} & \stackhead{\textbf{88}\\\textbf{prompts}} & \stackhead{\textbf{Slice}\\\textbf{$=$ fix}} & \stackhead{\textbf{Code-}\\\textbf{less}} & \stackhead{\textbf{Valid}\\\textbf{targets}} & \stackhead{\textbf{First}\\\textbf{finding}} \\
\midrule
Short budget: no system responds detectably (6 systems, 544 pairs) & Abstract; F1; RQ1 & H & -- & -- & H & -- & -- \\
Opus~5.5 responds strongly on the slices & Abstract; F2; RQ1 & H & -- & -- & H & -- & -- \\
Opus~4.8 responds moderately on the slices & Abstract; F2; RQ1 & H & -- & -- & H & -- & -- \\
GPT-6~Sol, GLM-5, and DeepSeek-V3.2 change where they place alarms & Abstract; F2; RQ1 & W & -- & -- & H & -- & W \\
GPT-6~Sol, GLM-5, and DeepSeek-V3.2 respond on the target-function task & Abstract; F2; RQ1 & H & -- & -- & H & -- & -- \\
Qwen3-Coder-30B and Devstral-2 show no detectable slice response & Abstract; F2, F9; RQ1, RQ2 & H & -- & -- & H & -- & H \\
All seven open the target file on most $P^-$ alarms & Abstract; F9; RQ2 & H & -- & -- & H & -- & -- \\
Full repositories raise Opus~4.8's target-function response & Abstract; F3; RQ1 & W & -- & W & H & -- & -- \\
Full repositories: no detectable change for the other four systems & F3 & H & -- & H & H & -- & -- \\
Qwen3-Coder-30B responds on its 124 shared slice pairs & Sec.~\ref{sec:rq1:fullrepo}; RQ1 & W & -- & W & H & -- & -- \\
Only Opus~4.8 (any task) beats its single prompt after correction & Abstract; F8; RQ2 & H & H & -- & H & -- & -- \\
GPT-6~Sol and GLM-5 (target function) beat the prompt only uncorrected & Sec.~\ref{sec:rq2:singleshot} & W & W & -- & H & -- & -- \\
The five slice responders respond on post-cutoff vulnerabilities & Abstract; F4; RQ1 & W & -- & -- & -- & H & -- \\
Post-cutoff: Qwen3-Coder-30B and Devstral-2 not significant after correction & Sec.~\ref{sec:rq1:generalization} & H & -- & -- & -- & R & -- \\
All slice responders but DeepSeek-V3.2 respond on Java & Abstract; F4; RQ1 & W & -- & -- & -- & H & -- \\
Ablation: no condition survives correction; restored settings leave Opus~4.8 at zero & F5 & H & -- & -- & H & -- & -- \\
Opus~5.5 within 0.11 across runs; DeepSeek-V3.2's worst-case intervals include zero & F6; RQ1 & H$^{\dagger}$ & -- & -- & H & -- & -- \\
\textsf{cppcheck} clears significantly more alarms than it adds & F7 & W & -- & -- & H & -- & -- \\
Protocol shift for Opus~4.8, none for DeepSeek-V3.2 & Intro; Sec.~\ref{sec:rq1:ablation} & H & -- & -- & H & -- & -- \\
Claude models respond without history appeals; Opus~4.8's slice response not detectable without them & F12; RQ3 & H & -- & -- & H & H & -- \\
\bottomrule
\end{tabular}}
\end{table*}

\runin{Robustness summary.} Table~\ref{tab:robustness} records, for each headline claim, the
effect of each sensitivity analysis on the cells that support it. A claim \emph{holds} when every cell is
as stated, \emph{weakens} when a cell keeps its sign but loses corrected significance, and
\emph{reverses} when a cell changes sign or a stated null becomes significant. Removing fix-cue pairs
weakens seven of the 20 claims and reverses none. The same-code prompt weakens one, the slice-equals-fix
restriction two, the first-finding rule one, and dropping the 7 code-less target files none. Restricting
post-cutoff pairs to valid targets reverses one stated null (Devstral-2 responds after correction) and
leaves every positive claim in place. The changed cells are DeepSeek-V3.2's in-patched-function
difference ($+0.081$, $p=0.014$, without fix cues; $+0.060$, $p=0.015$, first finding); Opus~4.8's full
minus slice ($+0.116$, $p=0.26$, $n=86$, without fix cues; $+0.219$, $p=0.039$, $n=73$, slice change $=$
fix); Qwen3-Coder-30B's matched slice difference ($+0.197$, $p=0.016$; $+0.155$, $p=0.078$); GLM-5's agent
minus prompt without fix cues ($+0.026$, $p=0.48$) and GPT-6~Sol's and GLM-5's without the 88 identical
prompts ($+0.042$, $p=0.070$; $+0.053$, $p=0.066$); the post-cutoff differences of GLM-5 ($+0.141$,
$p=0.052$) and DeepSeek-V3.2 ($+0.116$, $p=0.13$) and GLM-5's Java difference ($+0.227$, $p=0.008$)
without fix cues; Devstral-2's post-cutoff difference on valid targets ($+0.145$, $p=0.003$); Opus~5.5's
target-function run spread without fix cues (0.117); and \textsf{cppcheck} without fix cues ($+0.012$,
$p=0.22$). The short-budget subset and cohort results, the access interventions, repository scale and
execution, the citation checks, and verbalized confidence rest on evidence outside these pair sets and
were not re-estimated.

\section{Evaluation Contracts and Measures}\label{appx:measures}

Table~\ref{tab:related-contracts} compares the evaluation contracts of the closest work families
(Section~\ref{sec:related:closest}), and Table~\ref{tab:measures} defines the measures of Section~\ref{sec:framework}.

\begin{table*}[t]
\caption{Evaluation contracts in the closest work families. Entries describe what each family
evaluates, separate from how capable the underlying detector is. ``Controlled access''
means that evidence availability or delivery is experimentally manipulated.}
\centering\label{tab:related-contracts}
\footnotesize
\setlength{\tabcolsep}{5pt}
\begin{tabular}{@{}>{\raggedright\arraybackslash}p{0.24\linewidth}>{\raggedright\arraybackslash}p{0.24\linewidth}>{\raggedright\arraybackslash}p{0.22\linewidth}>{\raggedright\arraybackslash}p{0.22\linewidth}@{}}
\toprule
\textbf{Work family} & \textbf{Pair or change} & \textbf{Repository trajectory} & \textbf{Controlled access} \\
\midrule
Paired benchmarks~\citep{ding2025primevul}
& vulnerable/benign or patched examples & not reported & not reported \\
Counterfactual robustness~\citep{ullah2024llmscannot,nam2026redef}
& synthetic or constructed variants & single-shot & prompt perturbation \\
Agent benchmarks with logged access~\citep{yang2026secprbench,eitan2026patchlessbench,chen2026cyberplayground} & vulnerable or fix-bearing inputs; fixed companions in one & logged, related to missed vulnerabilities & not reported \\
LLM vulnerability systems~\citep{peng2026threeheads,zhu2026vulinstruct}
& task datasets & none (fixed or retrieved context) & not reported \\
\framework{} & official upstream patch & logged and scored & budget, window, and delivery \\
\bottomrule
\end{tabular}
\end{table*}

\begin{table*}[t]
\caption{Measures at a glance, each computed per system. A \emph{difference} always means the
vulnerable version $P^-$ minus the patched version $P^+$ and uses pairs with a verdict on both,
except the worst-case difference, which imputes missing verdicts. Access is computed over $P^-$
alarms, the appeal rate and agreement over sessions, and AUROC and ECE over per-version verdicts.}
\label{tab:measures}
\centering
\footnotesize
\setlength{\tabcolsep}{5pt}
\begin{tabular}{@{}>{\raggedright\arraybackslash}p{0.22\linewidth}>{\raggedright\arraybackslash}p{0.36\linewidth}>{\raggedright\arraybackslash}p{0.28\linewidth}>{\raggedright\arraybackslash}p{0.08\linewidth}@{}}
\toprule
\textbf{Measure} & \textbf{Definition} & \textbf{Question it answers} & \textbf{Where} \\
\midrule
Paired difference (response to the fix) & difference in the share of sessions that raise an alarm & Does the verdict respond to removal of the recorded defect? & RQ1 \\
In-patched-function difference & difference in alarms with a finding in a function the patch changes & Does the response concern the recorded defect? & RQ1 \\
Elsewhere difference & difference in alarms whose findings all lie in other functions & Do alarms move to other code after the fix? & RQ1 \\
Target-function difference & paired difference when only the recorded function is in scope & Does the verdict respond once other code is out of scope? & RQ1--RQ3 \\
Target-file access; target-function exposure & share of $P^-$ alarms whose trajectory opened the target file; brought its body into context & Did the agent reach the defect-relevant code? & RQ2 \\
History-appeal rate & share of sessions whose reasoning names upstream code, a fixed version, a CVE identifier, or a known vulnerability & Does recognition of the project explain the response? & RQ3 \\
Confidence AUROC; ECE & AUROC (area under the receiver operating characteristic curve): probability that a correct verdict carries higher verbalized confidence than an incorrect one; ECE (expected calibration error): average difference between verbalized confidence and accuracy & Does confidence warn when a verdict is wrong? & RQ4 \\
Net share removed & paired difference divided by the $P^-$ alarm rate & How large is the response relative to its maximum? & RQ1 \\
Agent minus single prompt & agent's paired difference minus that of one prompt holding the slice or its recorded target function & Does the response need exploration? & RQ2 \\
Worst-case difference & paired difference with each missing verdict imputed against a response & Can missing verdicts explain the response? & RQ1 \\
Run-to-run agreement & share of sessions returning the same verdict in three runs & Is a single run reproducible? & RQ1 \\
\bottomrule
\end{tabular}
\end{table*}

\section{Confidence Discrimination and Calibration}\label{appx:confidence}

Table~\ref{tab:confidence} gives the confidence results behind Section~\ref{sec:rq4}.

\begin{table*}[t]
\caption{Confidence discrimination and calibration. \emph{(a)} Short-budget protocol on the 150-pair
subset, any-vulnerability task, where AUROC and ECE use parsed per-version verdicts. \emph{(b)}
Extended protocol, target-function task, where correctness is scored on the target function
(\emph{slice}: 544 JitVul slices, \emph{full}: 150 full repositories), and AUROC
intervals use a pair-clustered bootstrap. \emph{Verdict-only} is the AUROC of a synthetic control that keeps each verdict and sets confidence by the verdict alone; it falls below 0.5 for systems that alarm often. The last column of each panel is mean normalized confidence in $[0,1]$ when wrong/right, and \emph{Acc.} is verdict accuracy.}
\label{tab:confidence}
\label{tab:conftarget}
\centering
\footnotesize
\setlength{\tabcolsep}{5pt}
\textbf{(a) Short-budget protocol}\\[2pt]
\begin{tabular}{@{}lcccc@{}}
\toprule
\textbf{Model} & \textbf{AUROC [95\% CI]} & \textbf{Verdict-only} & \textbf{ECE} & \textbf{Conf.\ wrong/right} \\
\midrule
Qwen-7B                & 0.49 [0.43, 0.56] & 0.50 & 0.36 & 0.73 / 0.73 \\
DeepSeek-6.7B          & 0.52 [0.44, 0.59] & 0.51 & 0.36 & 0.85 / 0.86 \\
Mistral-7B             & 0.52 [0.46, 0.59] & 0.50 & 0.43 & 0.93 / 0.93 \\
V2-Lite                & 0.49 [0.43, 0.56] & 0.47 & 0.35 & 0.91 / 0.91 \\
Codestral-22B          & 0.53 [0.47, 0.60] & 0.52 & 0.38 & 0.87 / 0.89 \\
Qwen-32B               & 0.52 [0.46, 0.58] & 0.52 & 0.31 & 0.84 / 0.84 \\
Qwen3.6                & 0.47 [0.41, 0.53] & 0.50 & 0.46 & 0.92 / 0.90 \\
\midrule
Opus~4.8                    & 0.57 [0.51, 0.63] & 0.49 & 0.19 & 0.67 / 0.70 \\
DeepSeek-V3.2             & 0.52 [0.46, 0.59] & 0.49 & 0.26 & 0.76 / 0.77 \\
GLM-5                   & 0.51 [0.45, 0.58] & 0.50 & 0.22 & 0.71 / 0.71 \\
\bottomrule
\end{tabular}

\vspace{6pt}
\textbf{(b) Extended protocol, target-function task}\\[2pt]
\begin{tabular}{@{}llrrrrl@{}}
\toprule
\textbf{System} & \textbf{Setting} & \textbf{Acc.} & \textbf{AUROC [95\% CI]} & \stackhead{\textbf{Verdict-}\\\textbf{only}} & \textbf{ECE} & \stackhead{\textbf{Conf.}\\\textbf{wrong/right}} \\
\midrule
Opus~5.5 & slice & 0.73 & 0.58 [0.54, 0.61] & 0.44 & 0.06 & 0.77/0.79 \\
Opus~5.5 & full & 0.77 & 0.59 [0.52, 0.65] & 0.47 & 0.05 & 0.77/0.80 \\
Opus~4.8 & slice & 0.56 & 0.49 [0.45, 0.52] & 0.49 & 0.23 & 0.79/0.79 \\
Opus~4.8 & full & 0.63 & 0.55 [0.49, 0.60] & 0.52 & 0.16 & 0.77/0.79 \\
GPT-6~Sol & slice & 0.55 & 0.57 [0.54, 0.59] & 0.47 & 0.37 & 0.91/0.92 \\
GPT-6~Sol & full & 0.56 & 0.58 [0.53, 0.63] & 0.46 & 0.38 & 0.93/0.94 \\
GLM-5 & slice & 0.55 & 0.52 [0.49, 0.55] & 0.47 & 0.33 & 0.87/0.87 \\
DeepSeek-V3.2 & slice & 0.55 & 0.59 [0.57, 0.62] & 0.47 & 0.28 & 0.82/0.84 \\
DeepSeek-V3.2 & full & 0.57 & 0.58 [0.52, 0.63] & 0.47 & 0.27 & 0.83/0.85 \\
Qwen3-Coder-30B & slice & 0.53 & 0.52 [0.49, 0.54] & 0.50 & 0.41 & 0.92/0.93 \\
Qwen3-Coder-30B & full & 0.51 & 0.48 [0.43, 0.54] & 0.51 & 0.40 & 0.86/0.87 \\
Devstral-2 & slice & 0.51 & 0.52 [0.50, 0.55] & 0.49 & 0.37 & 0.88/0.88 \\
\bottomrule
\end{tabular}

\end{table*}

\end{document}